\documentclass[twocolumn]{aa}

\usepackage{graphicx}
\usepackage{mathtools}
\usepackage[separate-uncertainty=true,detect-weight,retain-explicit-plus,multi-part-units=single]{siunitx}
\usepackage{hyperref}
\usepackage{cleveref}
\usepackage{caption}
\usepackage{enumitem}
\usepackage{microtype}
\usepackage{booktabs}
\usepackage{threeparttable}
\usepackage{enumerate}
\usepackage{multicol}
\usepackage{multirow}
\usepackage[dvipsnames]{xcolor}
\usepackage{comment}
\usepackage{newtxtext}
\usepackage{newtxmath}

\newcommand{\lgalaxies}{\textit{L-Galaxies}}
\newcommand{\emosaics}{\textit{E-MOSAICS}}
\newcommand{\jwst}{\textit{JWST}}
\newcommand{\hst}{\textit{HST}}

\newcommand{\msi}{MS-I}
\newcommand{\msii}{MS-II}
\newcommand{\emcee}{\texttt{emcee}}

\bibpunct{(}{)}{;}{a}{}{,}

\providecommand{\noopsort}[1]{}

\DeclareSIUnit \pc {pc}
\DeclareSIUnit \Msun {M_{\odot}}
\DeclareSIUnit \mag {mag}
\DeclareSIUnit \yr {yr}
\DeclareSIUnit \hubble {\mathit{h}}
\DeclareSIUnit \dex {dex}

\creflabelformat{equation}{#2#1#3}

\graphicspath{{/home/nils/projects/lgalaxies/fig/high-z/},{/home/nils/projects/lgalaxies/fig/mass-fractions/}}

\hypersetup{
  draft=false,
  colorlinks=true,
  allcolors=blue,
  pagebackref=true,
  bookmarks=true,
}

\begin{document} 

\title{Star cluster initial mass functions and mass fractions above $z \approx 1$}

\author{
  \href{https://www.orcid.org/0000-0001-8040-4088}{Nils~Hoyer}\inst{1}\thanks{Corresponding author: \href{mailto:nils.hoyer@obspm.fr}{nils.hoyer@obspm.fr}.} \and
  \href{https://www.orcid.org/0000-0003-3922-7336}{Chervin~F.~P.~Laporte}\inst{1,2,3,4}
}
\institute{
  LIRA, Observatoire de Paris, Université PSL, Sorbonne Université, Université Paris Cité, CY Cergy Paris Université, CNRS, 92190 Meudon, France\and
  Institut de Ci{\'{e}}ncies del Cosmos (ICCUB), Universitat de Barcelona, Mart{\'{i}} i Franqu{\'{e}}s 1, E-08028 Barcelona, Spain\and
  Institut d'Estudis Espacials de Catalunya (IEEC), E-08034 Barcelona, Spain\and
  Kavli IPMU (WPI), UTIAS, The University of Tokyo, Kashiwa, Chiba 277-8583, Japan
}
\date{Received 2026-12-XX; Accepted 2027-YY-ZZ}

% ABSTRACT
\abstract{
Motivated by a growing set of star cluster masses at high-$z$ from {\jwst} observations, we investigate the interpretability of the low-mass slope and upper truncation mass of the Schechter-type initial star cluster mass function, as well as the mass- and redshift dependence of the star cluster mass fraction.
For the analysis, we employ a custom version of the semi-analytic galaxy formation model {\lgalaxies}, which tracks the formation and evolution of massive star clusters in a cosmological volume.
Star clusters initially form with a Schechter-like initial mass function with a fiducial low-mass slope $\alpha_{\xi} = -2$ and an upper truncation $m_{\mathrm{t}}$ that depends on the physical state of the local interstellar medium.
Markov Chain Monte Carlo fits to young cluster populations in disc-dominated galaxies recover $\alpha_{\xi}$ with a scatter of $\sim \num{0.3}$ at all redshifts.
The characteristics of the interstellar medium vary both within and between galaxies, causing $m_{\mathrm{t}}$ to vary by up to $\mathcal{O}(\num{e5})$, which cluster fits cannot recover.
Both fit parameters are highly degenerate; stacking cluster masses from galaxies of the same stellar mass may improve the accuracy of $\alpha_{\xi}$ but constraints on $m_{\mathrm{t}}$ remain uninformative.
Similar to previous numerical work, the star cluster mass fraction as a function of halo mass has a redshift-independent peak around \qty{e12}{\Msun} while the peak location shifts as a function of stellar mass due to an evolving galaxy stellar-to-halo mass function.
As a function of stellar mass, the star cluster mass fraction agrees with observations at $z \lesssim \num{2}$ and significantly underpredicts them at higher redshifts.
This discrepancy likely results both from observational uncertainties and a lacking implementation of a clumpy disc structure in {\lgalaxies}, whose implementation would increase both the star formation efficiency and bound fraction of star formation, possibly alleviating the tension.
Consequentially, the observed star cluster mass fraction favour a fraction of clumpiness in low-mass galaxies at high-$z$ that exceeds current estimates.\looseness=-1
}

\keywords{Galaxies: star clusters: general -- Methods: numerical}

\maketitle

% INTODUCTION
\section{Introduction}
\label{sec:introduction}

Recent {\jwst} observations uncovered high-$z$ lensed galaxies that show a ``clumpy'' structure \citep[][]{vanzella2017c,mestric2022a,vanzella2022b,claeyssens2026a}.
The compactness and dynamical age of several individual ``clumps'', such as the ones in the ``Cosmic Gems Arc'' \citep[][]{adamo2024a,bradley2025a}, are comparable to those of nearby young star clusters, suggesting that they may be massive star clusters in the early universe \citep[][]{kruijssen2012b}.
Such systems may provide the long-sought for formation sites of star clusters that we observe as globular clusters today.

Massive star clusters directly impact galaxy evolution as they are contributors to cosmic reionization \citep[e.g.][]{rivera-thorsen2019a}, provide ideal environments for the initial seeding and rapid growth of massive black holes \citep[e.g.][]{devecchi2009a,volonteri2010b,greene2020a}, may partly be responsible for elevated nitrogen abundances ratios \citep[e.g.][]{krumholz2019c,senchyna2024a,cataldi2026a}, and could possibly account for some of the enigmatic ``Little Red Dots'' \citep[][]{chisholm2026a}.
Likewise, the formation and initial properties of these clusters couple to the their birth environments, reflecting the combined action of the turbulence, gravity, and magnetic fields within the interstellar medium (ISM), as well as molecular cloud substructure and collapse \citep[e.g.][]{elmegreen2010c,fujii2013a,reina-campos2017a,calura2025a,williams2025a}.
Young star clusters, therefore, trace for the underlying state of a galaxy's cold gas phase.\looseness=-1

How strongly star clusters impact their host galaxies and how well they trace the ISM depends on two quantities.
First, the importance of the above effects scales with a galaxy's mass fraction contained within bound star clusters \citep[rather than their abundance; e.g.][]{bastian2020c,moura2026a}.
In nearby galaxies, this fraction is usually defined in terms of halo ($\eta \equiv M_{\mathrm{c}} / M_{\mathrm{vir}}$) or stellar mass ($S_{\mathrm{M}} \equiv \num{100} \, M_{\mathrm{c}} / M_{\star}$) and has a roughly constant value of the order of $\eta \approx \num{5e-5}$ \citep[e.g.][]{georgiev2010a,hudson2014a} or $S_{\mathrm{M}} \approx \num{0.3}$ \citep[][]{peng2008a} over a large galaxy mass range.
Second, the cluster initial mass function (CIMF) depends on the properties of the ISM.
Its slope at the low-mass end depends on whether gas fragmentation is scale-free and gravity dominated \citep[e.g.][]{guszejnov2018b} while the upper-mass scale is related to molecular cloud properties: high gas surface densities allow massive and dense gas reservoirs to collapse against shear forces, favouring the formation of massive star clusters \citep[][]{kruijssen2014c}.
The form of the CIMF is usually characterised with a Schechter-function with a low-mass slope $\alpha_{\xi}$ and upper truncation mass $m_{\mathrm{t}}$, i.e.
\begin{equation}
  \xi(m) \propto m^{\alpha_{\xi}} \, \exp(-m / m_{\mathrm{t}}) \;.
  \label{equ:cimf}
\end{equation}
Observations of nearby galaxies and the Milky Way yield $\alpha_{\xi} \sim \num{-2}$ \citep[e.g.][]{zhang1999a,bik2003a,de-grijs2003d,lada2003a,elmegreen2006e,gieles2009a,vansevicius2009a} with a variance of the order of \num{0.3} \citep[][]{adamo2020b}.
This value is consistent with scale-free gas fragmentation within a turbulent ISM \citep[e.g.][]{parmentier2012a,fujii2015a,renaud2018b,guszejnov2018b,mok2020a} and roughly matches the mass function of molecular clouds \citep[][]{rosolowsky2021a}.
Hydrodynamical simulations paint a more complex picture in that $\alpha_{\xi}$ depends on the coupling efficiency between different energy injection channels, such as supernovae, photoionization, and stellar winds, and the overall star formation efficiency, resulting in possible low-mass slopes ranging between \numrange{-1.5}{-3} \citep[][]{lahen2020a,hislop2022a,andersson2024a,deng2024b,pascale2025a,sike2026a,thompson2026a}.
In contrast, $m_{\mathrm{t}}$ ranges from \qtyrange{e3}{e7}{\Msun} \citep[][]{larsen2009a,adamo2015b,johnson2017a,adamo2020b} between dwarves and massive galaxies, and may, in some galaxies, remain poorly constrained \citep[][]{mok2019a}.
The value of the upper truncation mass is directly related to the local physical state of the ISM \citep[e.g.][]{gieles2009a,larsen2009a,portegies-zwart2010b} and constraining its temporal and spatial variations may provide insightful information into the properties of the cold gas phase at different redshifts.\looseness=-1

The characteristics of the ISM change with cosmic time \citep[e.g.][]{walter2020d}, which is expected to lead to a redshift dependence of $\alpha_{\xi}$ and $m_{\mathrm{t}}$.
Gas fractions are elevated in the early universe compared to low-$z$, which results in a ``clumpy'' galaxy structure \citep[][]{renaud2021c}, increasing gas densities and resulting in higher fractions of stars contained in star clusters \citep[traced through the ``bound fraction of star formation'' $f_{\mathrm{bound}}$;][]{bastian2008b,goddard2010a}.
Consequently, the star cluster mass fractions $\eta$ and $S_{\mathrm{M}}$ are high in the early universe and are expected to drop towards $z = \num{0}$ due to both less efficient star cluster formation and mass-loss, as found in numerical approaches \citep[][]{choksi2019c,bastian2020c}.

Predictions for the redshift evolution of $\alpha_{\xi}$ and $m_{\mathrm{t}}$ in a cosmological context are still lacking due to the demanding spatial-, temporal-, and mass-resolution requirements.
Observationally, $\alpha_{\xi} \approx \num{-1.8}$ at high-$z$ \citep[][]{dessauges-zavadsky2018a,claeyssens2026a} while $m_{\mathrm{t}}$ remains unconstrained.
These works combined star cluster mass distributions from several high-$z$ galaxies to overcome the limitations imposed by the small number of galaxies and cluster candidates but, thus, neglect any potential redshift-dependence, variations within galaxies, and galaxy-galaxy variance.
Likewise, uncertainties on galaxy and star cluster candidate masses as well as observational biases restrict constraints on the star cluster mass fraction $S_{\mathrm{M}}$ to typically a few tens of per cent.

To better guide observational studies, we investigate in this work the upper truncation mass of the CIMF as well as the star cluster mass fractions at $z \gtrsim \num{1}$ by running a modified version of the semi-analytic galaxy formation model {\lgalaxies} \citep[][]{henriques2015a,henriques2020a,hoyer2026a} on Millennium \citep[][]{springel2005c} and Millennium-II \citep[][]{boylan-kolchin2009a} $N$-body dark matter-only merger trees.
In \Cref{sec:methods}, we introduce the semi-analytic framework and detail the principal physical prescriptions for the formation and evolution of star clusters.
The results, as presented in \Cref{sec:results}, focus on the disc parameters that govern the star cluster formation efficiency as a function of galaxy mass, different regions within galaxies, and redshift, and how it translates into star cluster mass distributions.
We aim to uncover possible biases in recovering the CIMF parameters by fitting these mass distributions and presented the predicted range of star cluster mass fractions, both as a function of redshift and galaxy mass.
We discuss our results in the context of previous simulations and recent {\jwst}-based observations in \Cref{sec:discussion} and conclude in \Cref{sec:conclusions}.

% METHODS
\section{Methods}
\label{sec:methods}

\subsection{The {\lgalaxies} model}
\label{subsec:the_lgalaxies_model}

We use a modified version of the semi-analytic galaxy formation model {\lgalaxies} that evolves gaseous and stellar galaxy components across cosmic time relying on sets of partial differential equations.
It takes as input halo information from merger trees that were identified in outputs of pure $N$-body dark matter-only simulations.
Here, we briefly introduce the relevant components of the model; a full description is provided in other works \citep[][]{guo2011b,henriques2015a}.

{\lgalaxies} populates dark matter haloes with shock-heated gas at the virial temperature, whose mass depends both on redshift and the virial mass of the halo \citep[][]{gnedin2000c}.
The gas cooling rate depends on the halo's virial temperature, ion density, and metallicity \citep[Equation~\num{1} of][]{springel2001c} and results in the formation of a razor-thin exponential cold gas disc at the centre of the dark matter halo.
Atomic hydrogen clumps, produces molecular hydrogen \citep[see details in][]{krumholz2009b} and results in star formation that leads to the emergence of a stellar disc.
Star formation is regulated by the combined effect of gas cooling and production of molecular hydrogen as well as heating from supernovae, stellar winds, and radio-mode feedback from AGN \citep[][]{croton2006a,henriques2013a}.
The growth of the gaseous and stellar discs is limited by self-gravitational instability \citep[][]{efstathiou1982a,de-lucia2007b,guo2011b}; marginal stability is recovered by either secular build-up of a bulge or gas migration towards the centre followed by a starburst event and black hole activity.
Re-incorporation of previously ejected gas, accretion from cosmic filaments, and galaxy mergers provide new (hot) gas where the latter process results in a global galaxy starburst \citep[][]{somerville2001b}.
The complex interplay of these mechanisms determine the conditions for star cluster formation and evolution, which directly impact the mass fractions and CIMFs.

We use the \num{2020} version of the {\lgalaxies} model \citep[][]{henriques2020a,yates2021a} that introduced a set of twelve concentric annuli, which act as the simulation's ``resolution elements''.
Following the initial idea of \citet[][]{fu2013a}, the annuli radii grow exponentially as a geometric series from $r_{1} \approx \qty{29.7}{\pc}$ to $r_{12} \approx \qty{60.8}{\kilo\pc}$.
Our analysis uses this radial structure to allow for spatial variations in the properties of gaseous and stellar disc components, which are highly relevant for star cluster formation.
Note that {\lgalaxies} assumes a radially exponential profile and azimuthal smoothness of the disc material in each ring; the overall radial shape of gas and stars in discs may deviate from this assumption through a combination of merger events, radial mixing, and feedback-induced outflows.

\subsection{Star clusters formation and evolution}
\label{subsec:star_cluster_formation_and_evolution}

We briefly review our approach for star cluster formation and evolution and point to \citet[][]{hoyer2026a} for full details.
Star formation occurs hierarchical and star clusters form in the densest regions of the ISM \citep[][]{elmegreen2011a}.
The local conditions for star formation set boundary conditions for the abundance and mass- and size distribution of star clusters \citep[e.g.][]{bastian2012a,kruijssen2014c,adamo2015b,fujii2015a,renaud2018b}.
We follow the model of \citet[][]{kruijssen2012d} to determine the bound fraction of star formation, which depends on the surface density of cold gas in the disc, the epicyclic frequency, and the Toomre stability parameter.
We determine the three quantities for each annuli as they are sensitive to the local gas properties, which vary with distance from the galaxy's centre.

The time-variable epicyclic frequency is set through radial derivatives of the combined gravitational potentials of the profiles of the dark matter, gaseous and stellar haloes, gaseous and stellar discs, the bulge, and the central black hole.
We compute the Toomre stability parameter separately for both discs and combine them to an ``effective'' value with a weighting factor\footnote{The weighting factor does not include a disc's thickness due to the assumption of razor-thin discs.} that depends on the velocity dispersions of each component \citep[][]{romeo2011a}.
Note that, although we calculate the disc stability for each annulus, our simulation retains the instability criteria of \citet{guo2011b} for galaxy components.

We randomly sample the CIMF with a fiducial low-mass slope $\alpha_{\xi} = \num{-2}$ and a variable upper truncation mass that depends on the Toomre mass, which itself depends on the cold gas surface density, the epicyclic frequency, and the effective Toomre parameter.
Our simulation approach lacks resolution to predict spatial and temporal variations of $\alpha_{\xi}$, motivating the fixed-value approach.
We discuss the choice of our fiducial value in \Cref{sec:discussion}.
For the star cluster initial half-mass radius, we assume a constant value of $r_{\mathrm{h}} = \qty{1}{\pc}$, whose choice does not impact the CIMF results of young star clusters in \Cref{sec:results}.

% Evolution
After formation, star clusters evolve through several channels.
Besides stellar evolution, mass-loss occurs through two-body relaxation, where we assume a Plummer sphere \citep[][]{plummer1911a} for a star cluster's density profile, and tidal shocks through repeated encounters with giant molecular clouds in gaseous discs.
The mass-loss rate of the last two mechanisms depend on a star cluster's half-mass radius, resulting in an expansion / contraction in weak / strong tidal fields.
Star clusters migrate inwards due to dynamical interaction with stars and dark matter particles as well as a drag force exerted by the hot gas halo.
During galaxy mergers, accreted star clusters populate the halo of the successor galaxy whereas disc star clusters of the more massive progenitor galaxy get scattered into the halo only during major galaxy mergers, thus, neglecting contributions from vertical disc heating and interactions with giant molecular clouds.

% RESULTS
\section{Results}
\label{sec:results}

We run the modified {\lgalaxies} model on the merger trees of the Millennium \citep[hereafter {\msi};][]{springel2005c} and Millennium-II \citep[hereafter {\msii};][]{boylan-kolchin2009a} $N$-body dark matter-only simulations.
After rescaling the original simulations from a \textit{WMAP} to a \textit{Planck} cosmology \citep[with the recipe outlined in][]{angulo2010b}, the simulations have box sizes of \num{480.3} and \qty{96.06}{\per\hubble\mega\pc}, and particle masses of \num{9.61e8} and \qty{7.69e6}{\per\hubble\Msun}, respectively.
Accordingly, we set $\Omega_{\Lambda ,\, 0} = 0.685$, $\Omega_{\mathrm{M} ,\, 0} = 0.315$, $\sigma_{8} = 0.826$, $n_{\mathrm{s}} = 0.96$, and $h = 0.673$ \citep[][]{planck2014a}.

Given the better spatial and mass resolution of the {\msii} simulation, we use its merger trees to analyse the results of galaxies below a stellar mass threshold of $M_{\star} = \qty{e9}{\Msun}$.
Above this value, we use the output of {\msi} for its larger box size, yielding improved number statistics at a given halo mass.
We show in Appendix~\ref{sec:convergence_tests} the level of agreement between both simulations for galaxies with $\num{e9} \leq M_{star} \,/\, \unit{\Msun} < \num{e10}$.

We restrict the analysis to star forming and nearly-bulgeless (bulge-to-total stellar mass ratio $B/T \leq \num{0.1}$) galaxies.
The simulation evolves the \num{1024} most massive star clusters per galaxy, evenly split into disc and halo populations for technical reasons.
While somewhat arbitrary, this number marks a compromise between the computational efficiency as well as disc and memory requirements, and the accuracy of tracking the most relevant star cluster population that may be observed at different redshifts.

In \Cref{subsec:galaxy_properties}, we first analyse the redshift evolution of the parameters that govern the formation and subsequent evolution of clusters.
Afterwards, in \Cref{subsec:mass_functions}, we fit the CIMF of the star cluster sample and interpret the results with respect to the local conditions of the interstellar medium.
Finally, in \Cref{subsec:mass_fraction}, we analyse the fractional mass contained in clusters.
We compare the results to other simulations and recent observations where appropriate.

\subsection{Galaxy properties}
\label{subsec:galaxy_properties}

\subsubsection{Gas density and dynamics}
\label{subsubsec:gas_density_and_dynamics}

The properties of cold molecular gas in discs play a key role in the physics governing clusters.
The relevant parameters are the total molecular gas mass, which is a product of the cold gas mass and the $H_{2}$ conversion factor, the resulting surface density, the epicyclic frequency for radial oscillations, and the Toomre stability parameter.
As mentioned in \Cref{subsec:the_lgalaxies_model}, the {\lgalaxies} model splits galaxy components into twelve concentric annuli that act as resolution elements.
We combine different annuli into three different regions (called ``central'', ``intermediate'', and ``outer'') to quantify the qualitative behaviour of the evolution of gas properties with redshift.
The intraregional variability in the properties is of the same order as the variability within a galaxy sample of similar stellar mass, i.e.\ we do not artificially introduce a bias in the presentation of the data.

\begin{figure*}
  \centering
  \includegraphics[width=0.9\textwidth]{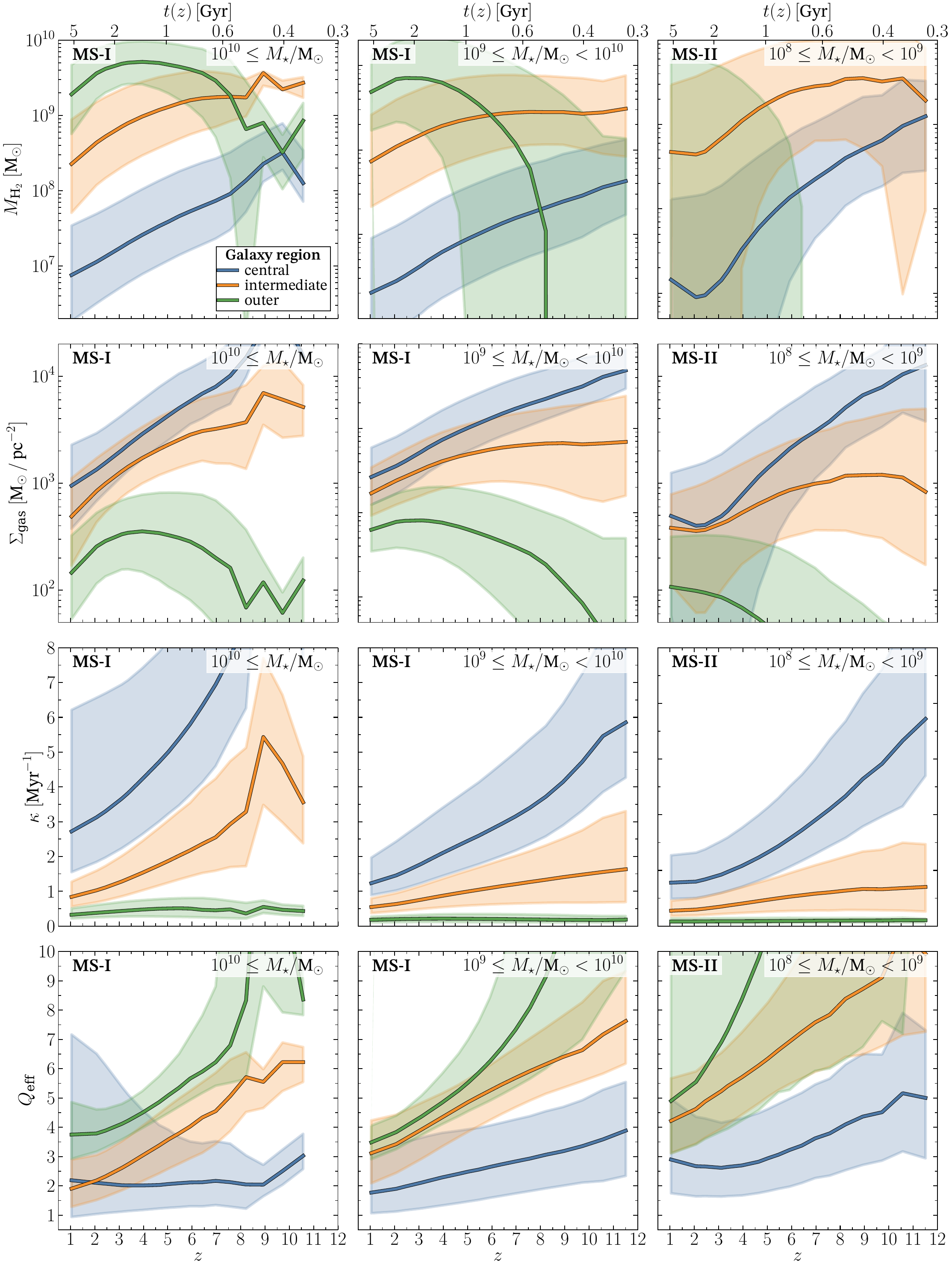}
  \caption[]{%
    Redshift evolution of the disc properties, separated into three regions that combine values from equally-weighted annuli $\{0, 1, 2\}$ (``central'', $d \lesssim \qty{100}{\pc}$), $\{3, 4, 5\}$ (``intermediate'', $\qty{100}{\pc} \lesssim d \lesssim \qty{1}{\kilo\pc}$), and $\{6, 7\}$ (``outer'', $\qty{1}{\kilo\pc} \lesssim d \lesssim \qty{4}{\kilo\pc}$).
    From top to bottom, we show the distributions of total molecular gas mass $M_{\mathrm{H}_{2}}$, the gas' surface density $\Sigma_{\mathrm{gas}}$, the epicyclic frequency $\kappa$, and the effective Toomre stability parameter $Q_{\mathrm{eff}}$.
    Columns separate galaxies by stellar mass.
    Solid lines give median values and shaded regions the corresponding $\num{1}\sigma$ interval of at least ten galaxies per redshift and mass bin.
    All galaxies contain a low bulge-to-total stellar mass fraction ($B/T \leq \num{0.1}$).
  }
  \label{fig:annuli_disc_properties_regions}
\end{figure*}

% Total gas mass
We plot the redshift evolution of the cold molecular gas in discs of different galaxy masses in \Cref{fig:annuli_disc_properties_regions}.
The total molecular gas mass (first row) decreases with redshift in the central and intermediate regions whereas it first increases and later on decreases in the outermost regions.
This behaviour is naturally explained by both the cosmic evolution of gas density as well as the interplay of radial gas migration, accretion from filaments and (minor) galaxy mergers with star formation, heating from supernovae, and energy injection from accretion on the central black hole.
Molecular gas forms at larger distances only when the discs grow in size, resulting in a delayed increase in $M_{\mathrm{H}_{2}}$.
The redshift trends are the same in galaxies of different mass but the total molecular gas mass naturally decreases towards the dwarf galaxy regime with the outer galaxy regions being the most affected.

% Cold gas surface density
The redshift evolution of the cold gas surface density (second row) directly follows from the evolution of the total gas mass: the static annulus and galaxy region definitions result in the same redshift and mass trends.
In the outer regions, the growing gaseous discs distribute an increasing molecular gas mass over exponentially growing annuli areas, which strongly diluted the rapid changes in total cold gas mass visible in the top row.

% Epicyclic frequency + Toomre stability parameter
The epicyclic frequency (third row) decreases with decreasing redshift for all galaxy masses and regions, which is a direct consequence of the mass growth of galaxy components, with changes being strongest in central regions.
Likewise, for the effective Toomre stability parameter (fourth row) the increase in mass (and, therefore, surface density) decreases the stability, especially at large galactocentric distances.
In the inner regions, the interplay between the two discs result in (marginal) stability.

Overall, there exists a significant variability of the cold molecular gas phase in galaxy discs with respect to galactocentric distance, redshift, and galaxy mass.
These trends directly translate to a variability in the conditions for star cluster physics.
We also stress the necessity of the annuli structure of {\lgalaxies} to reveal these effects.

\subsubsection{Initial cluster masses}
\label{subsubsec:initial_cluster_masses}

\begin{figure*}
  \centering
  \includegraphics[width=0.9\textwidth]{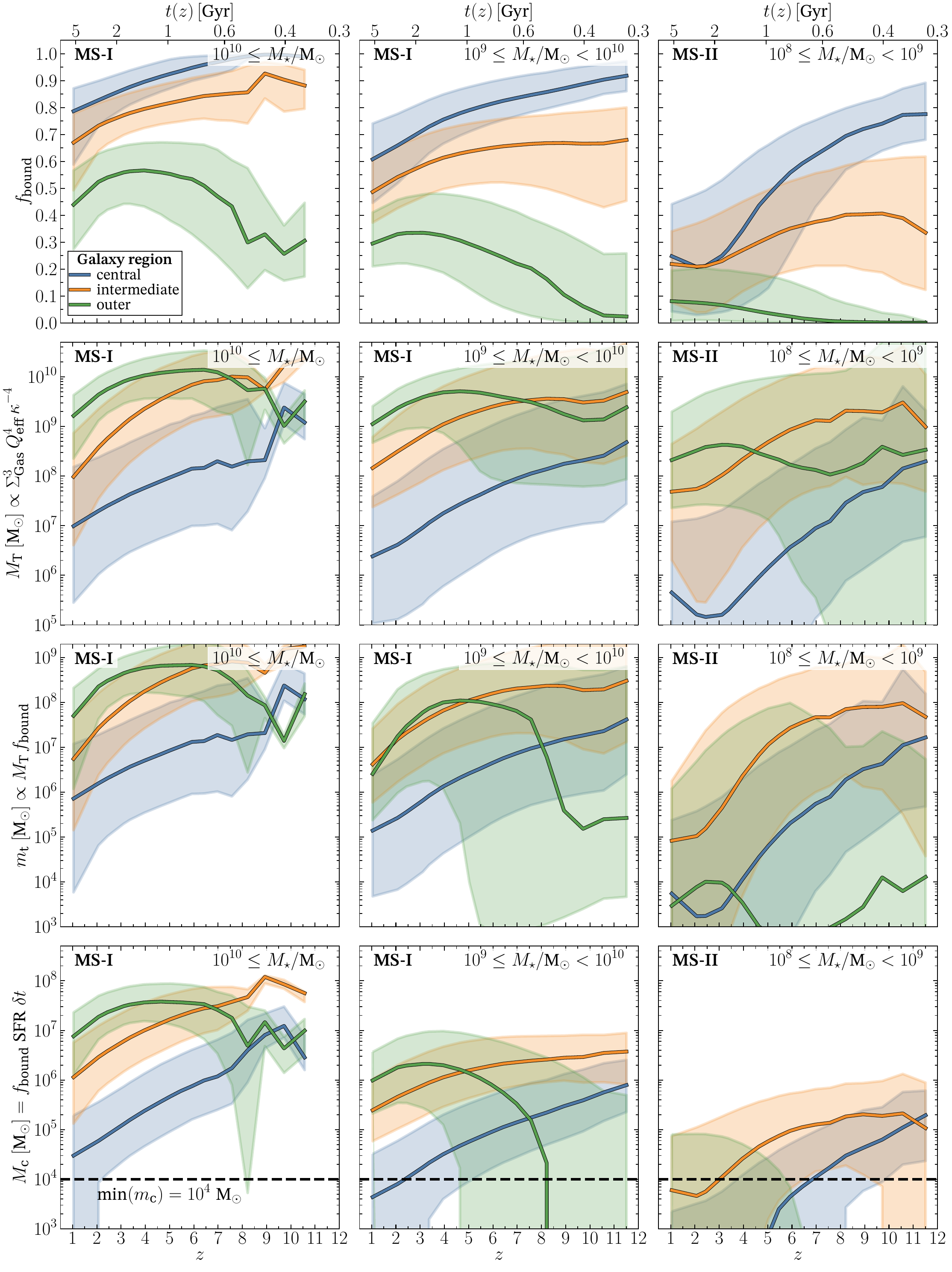}
  \caption[]{%
    Redshift evolution of the bound fraction of star formation $f_{\mathrm{bound}}$, the Toomre mass $M_{\mathrm{T}}$, the upper truncation mass of the cluster initial mass function $m_{\mathrm{t}}$, and the total new mass in star clusters per time-step $M_{\mathrm{c}}$.
    The black dashed line in the bottom row highlights the minimum star cluster mass of the simulation (\qty{e4}{\Msun}): annuli below this value do not form new clusters.
    See \Cref{fig:annuli_disc_properties_regions} for details.
  }
  \label{fig:annuli_cluster_formation_regions}
\end{figure*}

% Bound fraction
In the first row of \Cref{fig:annuli_cluster_formation_regions}, we plot the redshift dependence of the bound fraction of star formation.
It depends on the molecular gas mass surface density, the epicyclic frequency, and the Toomre stability parameter \citep[for details, see][]{kruijssen2012d}.
The fraction correlates most strongly with the surface density, which results in a close connection between their redshift evolutions.
The secondary dependence with galaxy stellar mass comes from the static annuli (and region) size and a positive correlation between gas and stellar mass.\looseness=-1

% Toomre mass
The Toomre mass represents the most massive self-gravitating gas clump that resist collapses due shear effects in galaxy discs.
Its strong redshift evolution mirrors the trends of the cold gas mass while the epicyclic frequency and Toomre stability parameter compete against each other.
The Toomre mass' dependence on these parameters results in its maximisation in the outer regions of galaxies.
Towards lower-mass galaxies, the variations of the Toomre mass increases both in intergalactic regions and between galaxies, which stems from the variations of the cold gas mass and Toomre stability parameter.

% Upper truncation mass
The upper truncation mass of the star cluster initial mass function is a product of the Toomre mass and the bound fraction of star formation and decreases towards low-$z$.
It maximises at intermediate distances, highlighting the competing effects of gas density and shear.
Especially in dwarf galaxies, the upper truncation mass can reach, in some galaxies, low-enough values to prevent the formation of massive star clusters entirely:
in galaxy centres the Toomre mass is low, corresponding to ``harsh'' environments that result in rapid mass-loss and short cluster (and cloud) destruction times \citep[e.g.][]{portegies-zwart2002a} while at large distances the bound fraction of star formation is low.

% Total mass in new star clusters
Finally, the total mass contained in new star clusters equals the product of the bound fraction, the star formation rate, and the simulation's time-step, and decreases with redshift.\footnote{{\lgalaxies} recovers the Kennicutt-Schmidt law and the redshift evolution of the star formation rate follows the one of the gas density in \Cref{fig:annuli_disc_properties_regions}.}
To form new star clusters, its value must exceed \qty{e4}{\Msun}, which we take as the minimum star cluster mass in the simulation.
Dwarf galaxies, thus, do not form new massive star clusters, especially towards low-$z$.
The large scatter in the bound fraction translates in a large scatter in the expected total mass in star clusters, resulting in a variation of the star cluster abundance in dwarves.

Overall, we find a significant redshift evolution of the total mass in star clusters and the upper truncation mass of the CIMF, which come from changing gas properties.
At each redshift, these properties further split by galaxy mass and region with an increased variability towards dwarf galaxies.
These results already point towards a significant evolution of the CIMF parameters and total mass fraction with redshift and mass.

\subsection{CIMF analysis} % Recovery of CIMF parameters?
\label{subsec:mass_functions}

In this work, we assume that the CIMF follows a Schechter function with a constant low-mass slope of $\alpha_{\xi} = \num{-2}$ and a variable upper truncation mass $m_{\mathrm{t}}$, which depends on the natal cluster environment.
We test here whether post-simulation analysis can recover the fiducial value of $\alpha_{\xi}$ and if the values of $m_{\mathrm{t}}$ reflect the gas properties of the galaxy.
Furthermore, we test whether the analysis can recover the redshift and galaxy mass dependencies, which will be informative for observational studies.
To test this approach, we limit the analysis to star clusters younger than $\tau_{\mathrm{lim}} = \qty{30}{\mega\yr}$, avoiding deviations from the CIMF due to cluster evolution.
This choice is similar to age constraints in observational studies but limits the abundance of star clusters per galaxy, resulting in greater uncertainty on the recovered CIMF parameters, especially in dwarf galaxies.

To fit a star cluster mass distribution, we employ a maximum likelihood approach.
We introduce a coordinate transformation $x = \log_{10} (m \,/\, \unit{\Msun})$ to improve the numerical stability and determine the probability density function as
\begin{equation}
  p(x | \alpha_{\xi} , x_{\mathrm{t}}) \propto 10^{x (\alpha_{\xi} + 1)} \exp (-10^{x - x_{\mathrm{t}}}) \; ,
  \label{equ:pdf}
\end{equation}
with the normalisation $C(x | \alpha_{\xi} , x_{\mathrm{t}}) = \int_{x_{\mathrm{min}}}^{x_{\mathrm{max}}} \mathrm{d}x \; p(x | \alpha_{\xi} , x_{\mathrm{t}})$.
The lower integration limit is $x_{\mathrm{min}} = \min (\num{4}, \, x_{1}, \, \dotso, x_{N})$ for the minimum star cluster mass in a galaxy while the upper limit equals $x_{\mathrm{max}} = \num{8}$ for the highest possible mass value within {\lgalaxies}.
We evaluate the resulting likelihood as the product of probability functions of $N$ cluster masses and, after applying the logarithm, deduce the best set of CIMF parameters by minimising
\begin{equation}
  -\ln \mathcal{L} (\alpha_{\xi} , x_{\mathrm{t}} | \{x_{i}\}) = N \ln (C) - \sum_{i=1}^{N} [ \ln(10) x_{i} (\alpha_{\xi} + 1) - 10^{x_{i} - x_{\mathrm{t}}} ] \; .
  \label{equ:neg_log_likelihood}
\end{equation}

We perform the Markov Chain Monte Carlo sampling with the code package {\emcee} \citep[][]{foreman-mackey2013a,foreman-mackey2019a} with flat priors on both parameters, taking $\alpha_{\xi} \in [\num{-3} ,\, \num{-1}]$ and $x_{\mathrm{t}} \in [\num{4} ,\, \num{10}]$.
Each Markov Chain contains \num{10} walkers with \num{2000} steps each and use a burn-in phase of \num{200} steps.

\begin{figure*}
  \centering
  \includegraphics[width=\textwidth]{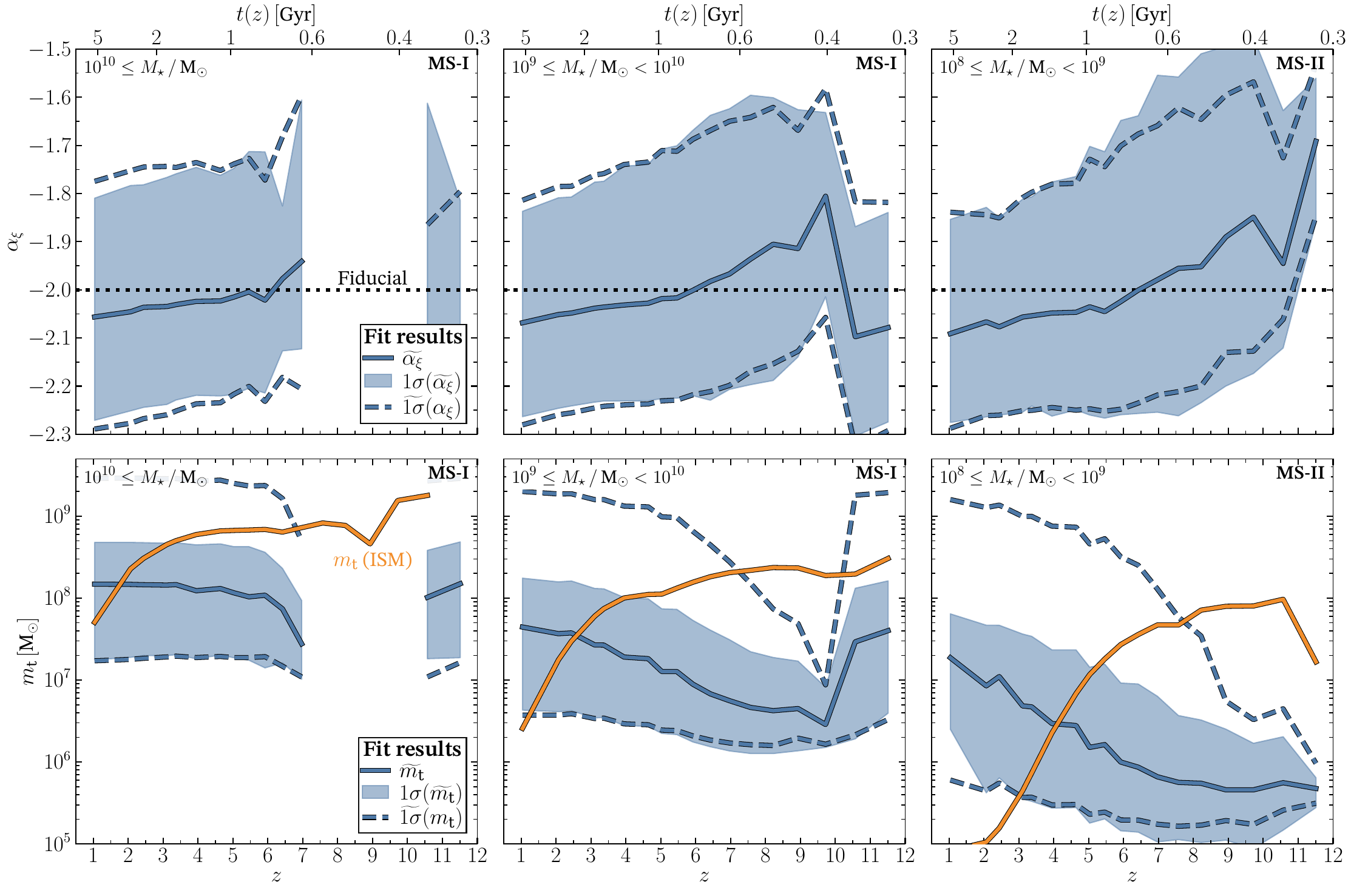}
  \caption[]{%
    Redshift evolution of the recovered low-mass slope $\alpha_{\xi}$ (top row) and the upper truncation mass $m_{\mathrm{t}}$ (bottom row) of the Schechter-like CIMF in different galaxy masses (columns).
    Blue solid lines give the medians of the distribution of medians from likelihood fits to each galaxy.
    The shaded region give the $\num{1}\sigma$ quantile of the distribution of medians.
    The blue dashed line gives the medians of distribution of $\num{1}\sigma$ quantiles of each likelihood fit.
    We assume a fiducial value of $\alpha_{\xi} = \num{-2}$ and a variable $m_{\mathrm{t}}$, whose values are set by ISM physics and which we show as a mass-weighted average with an orange line.
    All star clusters are younger than $\tau_{\mathrm{c}} = \qty{30}{\mega\yr}$ to avoid any significant of mass-loss on the recovered CIMF parameters.
  }
  \label{fig:cimf_fit_redshift}
\end{figure*}

From each galaxy fit, we sample the median and $\num{1}\sigma$ values and plot their distributions for different redshifts and galaxy masses in \Cref{fig:cimf_fit_redshift}.
The solid blue line and shaded region gives the median value and $1\sigma$ interval of the distribution of medians whereas the blue dashed lines give the medians of the distribution of $1\sigma$ values.\looseness=-1

% Medians + shaded regions
With decreasing redshift, $\alpha_{\xi}$ decreases and $m_{\mathrm{t}}$ increases at all galaxy masses.
This combined evolution is a directly consequence of a decreasing number of new star clusters towards low-$z$, which results in poorer number statistics for the fit.
Fitting a Schechter function to cluster mass distributions introduces a well-known degeneracy between both parameters where a steeper $\alpha_{\xi}$ compensates for higher values of $m_{\mathrm{t}}$ \citep[e.g.][]{adamo2015b,johnson2017a,messa2018b,pfeffer2019b,adamo2020b,wainer2022a}.
This effect is strongest in the lowest-mass galaxies that feature the fewest star cluster.

% Discussion of \alpha_{\xi}
Overall, the MCMC approach recovers the fiducial value (\num{-2}) of the low-mass slope with a scatter of the order of \num{0.3}, independent of galaxy mass.
The galaxy's mass enters as a secondary dependence on the median value of $\alpha_{\xi}$ mainly through the previously mentioned star cluster number statistics: higher star cluster number counts produce more robust fits that are more resilient towards the CIMF parameter degeneracy.
The median of the $1\sigma$ distributions generally matches the $1\sigma$ distribution of the medians, indicating that the recovered variation of $\alpha_{\xi}$ from a single galaxy fit matches the overall statistics.

% Discussion of m_{\mathrm{t}}
The upper truncation mass has a similar redshift evolution as the low-mass slope due to their degeneracy.
Its value vary significantly, depending both on galaxy mass and redshift.
Overall, in massive galaxies, $m_{\mathrm{t}}$ is higher than in low-mass galaxies, which reflects the evolution of the upper truncation mass set by the ISM.
However, the recovered value of $m_{\mathrm{t}}$ never reliably match the one set by the ISM, which we add to the figure as a mass-weighted combination of the medians of the three galaxy regions: at high-$z$, $m_{\mathrm{t}}$ is underpredicted by the fit whereas the opposite trend appears at low-$z$.
This trend occurs for two reasons: (1) poor number statistics, especially in low-mass galaxies, reduces the recovered value of $m_{\mathrm{t}}$ due to poor sampling of the high mass cluster mass distribution, and (2) star clusters originate from different galaxy regions where $m_{\mathrm{t}}$ varies, especially towards low-mass galaxies.
Individual CIMF fits also yield an incomplete picture on the variation of $m_{\mathrm{t}}$ since the upper mass end remains poorly constrained, caused by poor number sampling.
Generally speaking, these findings raise doubts about the interpretability of the results from fitting star cluster mass distributions, both when considering only a single galaxy but also when stacking data.

% Fit without upper truncation mass
We also test the scenario where one fits a pure power-law function to the resulting star cluster mass distribution, i.e.\ $\xi(m) \propto m^{\alpha_{\xi}}$.
With the same fitting approach, we find that there is practically no redshift evolution at all galaxy masses, which is the expected outcome without the degeneracy with the upper truncation mass.
While the overall precision of the recovered $\alpha_{\xi}$ increases, the accuracy is significantly worse, being biased to steeper slopes, and approximately matches the variance of the fitting result.
\begin{figure*}
  \centering
  \includegraphics[width=\textwidth]{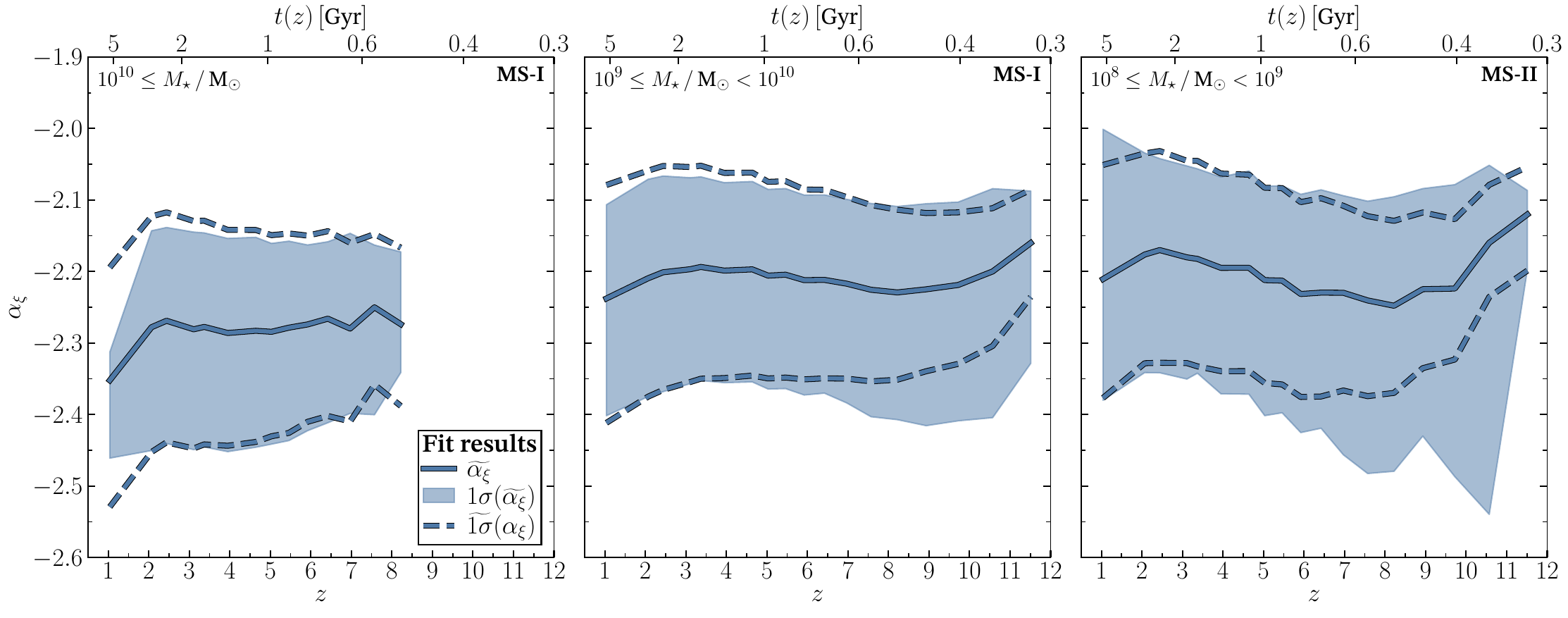}
  \caption[]{%
    Redshift evolution of $\alpha_{\xi}$ when fitting a power-law CIMF [$\xi(m) \propto m^{\alpha_{\xi}}$] to cluster masses drawn from a Schechter function.
    See \Cref{fig:cimf_fit_redshift} for details.
  }
  \label{fig:cimf_fit_redshift_power_law}
\end{figure*}

\subsection{Cluster mass fraction analysis} % Cluster mass fraction
\label{subsec:mass_fraction}

\begin{figure*}
  \centering
  \includegraphics[width=\textwidth]{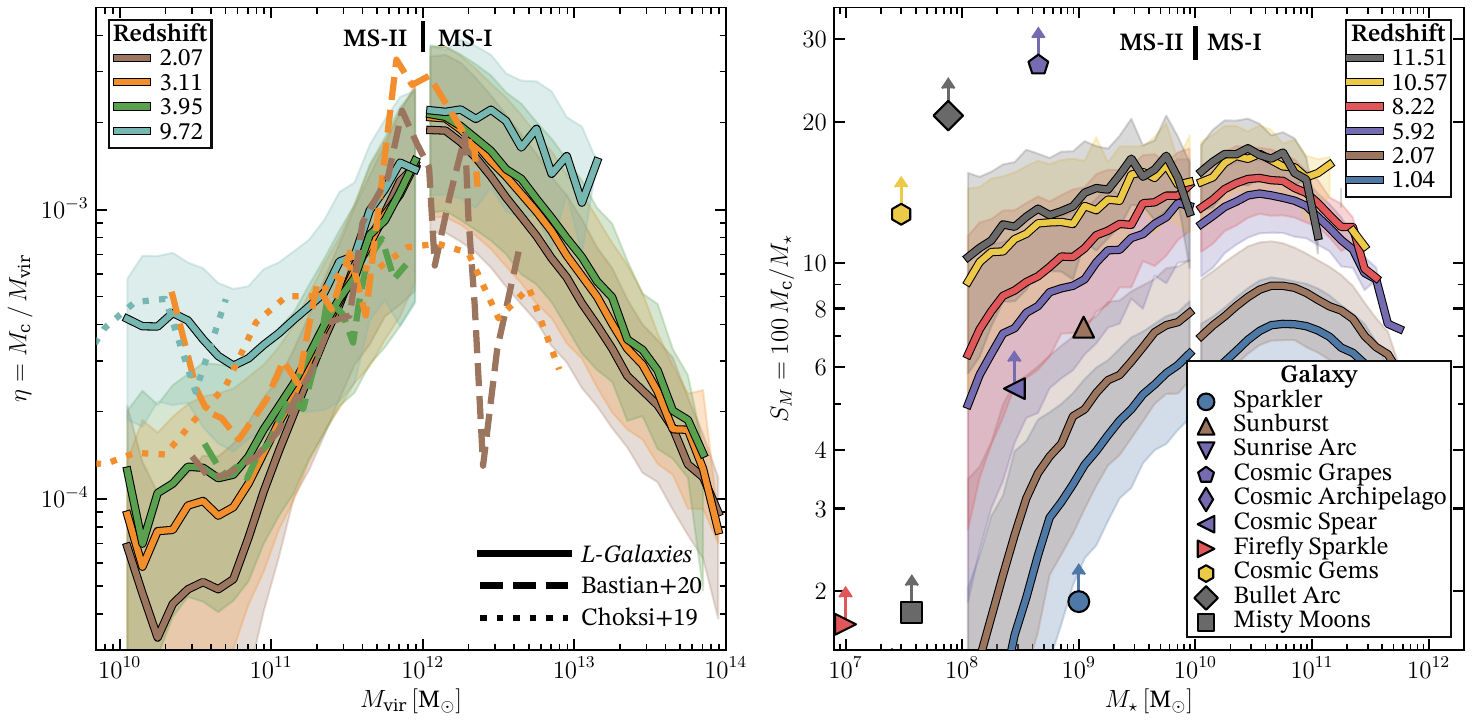}
  \caption[]{%
    Star cluster mass fractions $\eta = M_{\mathrm{c}} / M_{\mathrm{vir}}$ (left panel) and $S_{\mathrm{M}} = \num{100} \, M_{\mathrm{c}} / M_{\star}$ (right panel) at different redshifts.
    Solid curves and shaded regions give the median and $\num{1}\sigma$ interval of {\lgalaxies}.
    At $M_{\mathrm{vir}} = \qty{e12}{\Msun}$ and $M_{\star} = \qty{e10}{\Msun}$, we split the results from running the model on the Millennium (high-mass) and Millennium-II (low-mass) dark matter-only simulations to improve statistical significance.
    For comparison, we add simulation results for the virial mass plot by \citet[dotted lines][]{choksi2019b} who run their galaxy formation model on Millennium-II halo trees as well, and \citet[dashed lines][]{bastian2020c} for the \textit{E-MOSAICS} simulation.
    For the stellar mass plot, we add lower limits, where available, of analyses of recently observed high-$z$ galaxies.
  }
  \label{fig:mass_fractions_comparison}
\end{figure*}

\Cref{fig:mass_fractions_comparison} shows the redshift evolution cluster mass fraction as a function of galaxy virial mass (left panel) and stellar mass (right panel).\footnote{We match the redshift values to the results of other simulations and observations. \Cref{fig:full_set_mass_fractions} in Appendix~\ref{sec:full_set_of_mass_fractions} provides the full set of redshifts between $z \sim \num{1}$ and \num{12}.}
As previously mentioned, {\lgalaxies} assumes a lower mass limit for forming individual star clusters and considers the evolution of the most massive \num{1024} star clusters per galaxy.
We correct for the missing star cluster mass fraction down to \qty{e2}{\Msun} by integrating the mass function, which we discuss further in Appendix~\ref{sec:interpolation_to_lower_cluster_masses}.

Both mass fractions ($\eta$, $S_{\mathrm{M}}$) are related through the stellar-to-halo mass function via $S_{\mathrm{M}} = \num{100} \eta M_{\mathrm{vir}} / M_{\star}$, which {\lgalaxies} recovers well \citep[][]{henriques2020a,pei2024a}.
Naturally, we identify three regimes in both parameters, that occur at all redshifts:
with an increasing galaxy mass, the mass fractions rise, reach a maximum value, and decrease at the high mass end.
The initial rise in the mass fractions correlates with an increasing density of the ISM (see the first two rows of \Cref{fig:annuli_disc_properties_regions}), which increases both the star formation rate through the Kennicutt-Schmidt law and the bound fraction of star formation.
The redshift-dependence at the lowest virial masses follows directly from the same argument: towards lower redshifts, the molecular gas densities and, thus, the star formation rates and bound fraction of star formation decline.

At the opposite galaxy mass end, the star cluster mass fractions decline from a central peak, which is primarily driven by a decreasing efficiency in gas cooling, in turn caused by higher energy injections from supernovae and AGN.
The slight decrease of the mass fraction below $z \approx \num{3}$ is caused by a decline in molecular gas mass (see the first row of \Cref{fig:annuli_disc_properties_regions}).
Star cluster disruption in galaxy discs do not significantly contribute to these trends because they continue to efficiently form new star clusters, albeit at different galactocentric distances.
Likewise, because we focus here on nearly-bulgeless systems, accreted star cluster populations play a minor role.

At an intermediate mass, the two cluster mass fractions peak: for $\eta$, it peaks around $M_{\mathrm{vir}} \approx \qty{e12}{\Msun}$ whereas the peak for $S_{\mathrm{M}}$ shifts from $M_{\star} \approx \qty{2e10}{\Msun}$ at $z \sim \num{12}$ towards \qty{8e10}{\Msun} at $z \sim \num{1}$, caused by the redshift evolution of the galaxy stellar-to-halo mass function.
The peak's location is related to the interplay of the previously mentioned effects of (1) low gas pressure, gas masses, and efficient gas cooling in dwarf galaxies and (2) high gas pressure, gas masses, and inefficient gas cooling in massive galaxies.
The static location of the peak in $M_{\mathrm{vir}}$ is caused by a combination these gas physics and the redshift evolution of the stellar-to-halo mass: towards higher redshift, $M_{\star} / M_{\mathrm{vir}}$ decreases most rapidly for $M_{\mathrm{vir}} \sim \qty{e12}{\Msun}$ and has a shallower mass-dependence for more and less massive galaxies \citep[see e.g.][]{behroozi2010a,reddick2013a,moster2018a,legrand2019a,shuntov2025a}.

% DISCUSSION 
\section{Discussion}
\label{sec:discussion}

\subsection{Initial mass function}
\label{subsec:initial_mass_function}

The MCMC fitting approach for the CIMF in \Cref{subsec:mass_functions} results in an approximate recovery of the low-mass slope $\alpha_{\xi} = \num{-2}$ while the recovered values for the upper truncation mass $m_{\mathrm{t}}$ deviate from the values set by the ISM.
There are several implications for fits to star cluster mass functions.

\subsubsection{Low-mass slope}
\label{subsubsec:low-mass_slope}

Above $z \approx \num{6}$, $\alpha_{\xi}$ shows a stronger deviation from its fiducial value than at lower redshifts, which is caused by poor sampling of the underlying CIMF at the high-mass end and the degeneracy between both fit parameters.
With increasing galaxy mass, better sampling of the CIMF, especially at the high-mass end, shrinks the deviation from the fiducial value and minimises the degeneracy.
Each per-galaxy fit provides an unbiased estimate of $\alpha_{\xi}$ with an uncertainty of \num{\approx 0.3} when compared to the global fit statistics.
While this sensitivity of \num{0.3} approximately matches the range of values recovered from observations \citep[][]{adamo2020b}, it might not be sufficient to separate between different stellar feedback mechanisms, star formation efficiencies, or the importance of external pressure from galaxy-galaxy interactions and mergers \citep[][]{li2017a,hislop2022a,andersson2024a,thompson2026a}.
In massive galaxies, where the CIMF is reasonably well sampled and minimised the degeneracy between $\alpha_{\xi}$ and $m_{\mathrm{t}}$, the distribution of the low-mass slope from the MCMC approach approximately follows the central limit theorem.
Consequentially, if the low-mass slope remains similar both between intergalactic regions and galaxy samples, stacking star cluster mass distributions may decrease the variance of the recovered $\alpha_{\xi}$ and provide meaningful constraints on the ISM physics that set its value.

We tested the performance of a pure power-law CIMF fit to star cluster mass distributions that were sampled from a Schechter-like function and found a decreased variance at all galaxy masses and redshifts.
However, the fit results induced a systematic bias towards steeper slopes of the order of \numrange{0.2}{0.3} in order to compensate for the high-mass tail of the mass distribution.
As per our derivation of $m_{\mathrm{t}}$ with the Toomre mass, unless the ISM is extremely dense and stable with respect to shear, this approach yields no physically meaningful information on the value of $\alpha_{\xi}$.

\subsubsection{Upper truncation mass}
\label{subsubsec:upper_truncation_mass}

Intergalactic and galaxy-galaxy variations in the characteristics of the ISM translate to a great variety in CIMF upper truncation masses.
This observation, combined with the aforementioned improper sampling of the high-mass end of the CIMF, results in (strong) deviations of the recovered CIMF upper truncation mass when compared to the one set by the ISM.
This issue can be minimized in massive galaxies that host a greater abundance and more massive star clusters but this approach is observationally challenging due to sensitivity and completion biases (see \Cref{subsubsec:comparison_to_observations_high-z_fitting_results} below).
Stacking star cluster masses from different galaxies, as often employed in the literature for dwarves \citep[for high-$z$, ][]{dessauges-zavadsky2018a,claeyssens2026a} improves the overall fit statistic but further mixes star cluster populations with different CIMF parameters at different redshifts.

Using the {\emosaics} simulations, \citet[][]{hughes2022a} make a similar observation.
They fit star cluster mass distributions with a Schechter-like function and vary the lower-mass limit of the fit (their Appendix~A), finding the same effect: increasing the lower-mass limit boosts $\alpha_{\xi}$ towards steeper values and diminishes $m_{\mathrm{t}}$, i.e.\ enhancing the parameter degeneracy.
In their analysis, this effect is most dramatic in dwarf galaxies that contain both fewer and lower-mass star clusters.
Given that their simulation and our approach have similarities (i.e.\ the model for calculating the bound fraction of star formation) and significant differences \citep[e.g.\ galaxy assembly through {\lgalaxies} and the \textit{EAGLE} simulation; see][]{pfeffer2018a,hoyer2026a}, this comparison shows that the issues regarding the recovery of the CIMF parameters persists across simulations and is independent of the assumed star cluster formation and evolution prescriptions.

Given these issues, any recovered estimate for the upper truncation mass from fits to the star cluster mass distribution remains uninformative to constrain the physical nature of the underlying ISM, which is especially true when stacking star cluster masses from different galaxies, which effectively averages over various galaxy regions, mass ranges, and redshifts.
The fitting results may become more informative when paired with other constraints on the ISM properties through other data sets, which could limit e.g.\ the prior on the fit parameters.

\subsubsection{Comparison to observations: high-$z$ fitting results}
\label{subsubsec:comparison_to_observations_high-z_fitting_results}

Extracting informative CIMF estimates from fits to star cluster mass distributions at high-$z$ is challenging due to selection biases and limited star cluster number statistics.
Based on a sample of UV-selected clumps and {\hst} imaging, \citet[][]{dessauges-zavadsky2018a} fit a power-law CIMF to find $\alpha_{\xi} \approx \num{-2}$ and a shallower slope of $\alpha_{\xi} \approx \num{-1.6}$ when imposing a detection limit.
Most recently, \citet[][]{claeyssens2026a} combined results from several {\jwst} data sets, selected clumps above $M_{\mathrm{cl}}  = \qty{2e6}{\Msun}$, and obtained $\alpha_{\xi} = \num{-1.89}^{\num{+0.13}}_{\num{-0.12}}$ for a power-law CIMF and $\alpha_{\xi} = \num{-1.70}^{\num{+0.17}}_{\num{-0.20}}$ and $\log_{10} (m_{\mathrm{t}} \,/\, \unit{\Msun}) = \num{8.14}^{\num{+0.40}}_{\num{-0.50}}$ for a Schechter function, noting that the results for the upper truncation mass are unreliable.

If we assume that their selection of star cluster candidates yields a genuine star cluster sample, we find that their low-mass slopes are shallower compared to our results.
There are several possible reasons that could produce such a disagreement.
Most importantly, the authors stack star cluster mass distributions from galaxies of different masses and redshifts, which will affect the interpretability of the recovered upper truncation mass.
More critically, this approach also influences the resulting low-mass slope in two ways.
First, as mentioned before, the low number statistics at the high-mass end drive the fit into the parameter degeneracy and can lead to deviations of the order of \num{0.4} in dwarf galaxies (see \Cref{fig:cimf_fit_redshift}).
Second, selection effects due to e.g.\ strong lensing models or variable dust obscuration (both internal and in the line-of-sight) limit the detection of low-mass star clusters.
Likewise, the star cluster mass distribution may contain a second exponential truncation at the low-mass end \citep[][]{trujillo-gomez2019a}, which leads to the same effect:
the per-galaxy star cluster mass limit is variable and results in a flattening of star cluster abundance in the low-mass end of the stacked mass distribution.
In turn, when assigning equal-mass weights to star clusters for fitting, the flattening in the abundances will produce shallower estimates for $\alpha_{\xi}$.

Indeed, \citet{claeyssens2026a} argue that the results are unreliable and that, if $m_{\mathrm{t}} \rightarrow \qty{e9}{\Msun}$, $\alpha_{\xi} \rightarrow \num{-1.8}$ (their Figure~A1).
As we argued, this deviation from \num{-2} must not be physically motivated and remains in agreement with the fiducial value.
Physically-motivated deviations from $\alpha_{\xi} = \num{-2}$ are certainly possible, as observed in the local universe (see \Cref{sec:introduction} for references) but require a more careful treatment of selection biases and larger number statistics at high-$z$.
We investigate potential biases due to various sample selection effects by repeating the CIMF analysis with the star cluster candidate sample of \citet[][]{claeyssens2026a} in Appendix~\ref{subsec:re-analysis_of_claeyssens2026a}.

\subsubsection{Radial dependence of $m_{\mathrm{t}}$}
\label{subsubsec:comparison_to_observations_radial_dependence_of_m_t}

Analyses of star cluster initial mass functions revealed a complex radial dependency of $m_{\mathrm{t}}$.
For instance, \citet[][]{pflamm-altenburg2013a,adamo2015b,randriamanakoto2019a,tang2026a} find a decreasing upper truncation mass with galactocentric distance in observations and \citet[][]{li2017a} finds a similar behaviour in their $z \sim \num{3.3}$ simulated dwarf galaxy.
As further outlined by \citet[][]{lieberz2017a}, based on the results of \citet[][]{pflamm-altenburg2013a}, the main argument for this behaviour is a decreasing gas density with galactocentric radius.

In {\lgalaxies}, this behaviour does not materialise at high-$z$ because $m_{\mathrm{t}}$ depends on the Toomre mass and bound fraction, which take into consideration the Toomre stability parameter and the epicyclic frequency.
For instance, at large galactocentric distances, $\kappa$ naturally decreases in a dark matter-dominated halo and contains a small ``bump''/flattening due to the presence of a gaseous (and stellar) disk.
In turn, this causes a rapid increase of $M{\mathrm{T}}$ and, in turn, $m_{\mathrm{t}}$.
As we show in Appendix~\ref{sec:relationship_between_sigma_sfr_and_mt}, the relationship between the star formation rate surface density and $m_{\mathrm{t}}$ is complex as well and shows no obvious radial dependence, especially in dwarf galaxies where the variations in ISM physics peak.
We briefly tested the radial dependence further by dividing star cluster masses into inner ($d \leq \num{0.5} R_{\star}$) and outer ($d > \num{0.5} R_{\star}$) regions, relative to the half-mass radius $R_{\star}$.
The resulting $m_{\mathrm{t}}$ parameter showed a great variability and we could not detect any statistically significant differences with radius.

Similar to our work, \citet[][]{reina-campos2017a} take the same approach to model from \citet[][]{kruijssen2012d} and find a complex radial behaviour of $m_{\mathrm{t}}$ as well.
Given observational constraints, this model allows for more complex radial trends of $m_{\mathrm{t}}$, which may be increasing as is the case for the Milky Way (see \citealp[][]{reina-campos2017a} and \citealp[][]{heyer2009a,portegies-zwart2010b,longmore2012a}) or flat in the case of NGC{\,}628 \citep[][]{adamo2017a} and NGC{\,}5457 \citep[][]{tang2026a}.
Thus, although we investigate higher-$z$ systems, we find similar results to \citet[][]{reina-campos2017a} and perhaps an agreement with observational studies at $z=0$ given the rapid decrease of $m_{\mathrm{t}}$ in galaxy outskirts for galaxies with $M_{\star} < \qty{e10}{\Msun}$ in \Cref{fig:annuli_cluster_formation_regions}.
Finally, we investigate in Appendix~\ref{sec:lack_of_nuclear_clusters} the importance of nuclear star clusters on the fit result.

\subsection{Cluster mass fraction}
\label{subsec:cluster_mass_fraction}

For the cluster mass fractions, we identified three regions for both $\eta$ and $S_{\mathrm{M}}$: with increasing galaxy mass, the cluster mass fractions rise, peak around $M_{\mathrm{vir}} \sim \qty{e12}{\Msun}$ (or a few times \qty{e10}{\Msun} for galaxy stellar mass) and decline at the high-mass end.

\subsubsection{Virial mass}
\label{subsubsec:virial_mass}

In \Cref{fig:mass_fractions_comparison} we add the results from \citet[][]{choksi2019c} and \citet[][]{bastian2020c} for $\eta$.
At $z \sim \num{10}$ we find good agreement with \citet[][]{choksi2019c} who used the same {\msii} dark matter halos but a different approach to both cluster formation and evolution.
Their work assumes linear relationship between total star cluster and galaxy gas mass, a constant $m_{\mathrm{t}} = \qty{e7}{\Msun}$, and a simple mass-dependent disruption time-scale \citep[for details, see][]{choksi2018a,choksi2019b}.
At $z \sim \num{3}$, the agreement persists in dwarf galaxies but worsens around $M_{\mathrm{vir}} \approx \qty{5e11}{\Msun}$ where their results fall about a factor two below our estimates.
In \citet[][]{choksi2018a}, they relate the total star cluster mass to the available gas mass as $M_{\mathrm{c}} / M_{\mathrm{Gas}} \approx \num{1.2e-3}$ (assuming their fiducial $p_{2} = \num{6.75}$) and derive the fraction in gas as a function of stellar mass and redshift (their Equation~\num{4}).
Assuming the same \citet[][]{behroozi2013d} stellar-to-halo mass relationship, $M_{\mathrm{vir}} = \qty{5e11}{\Msun}$ translates to $M_{\star} \sim \qty{5e9}{\Msun}$ at $z = \num{3}$, and $M_{\mathrm{Gas}} / M_{\star} \sim \num{1.4}$.
The expected value would then be $\eta \sim \num{1.72e-3}$, which agrees with our results.
Therefore, we attribute the deviations to different assumptions on cluster disruption.

We find good agreement with \citet[][]{bastian2020c} at $\num{2} \lesssim z \lesssim \num{4}$.
This is a consequence of similar assumptions on star cluster formation \citep[][]{pfeffer2018a} that remain effective at these redshifts, except at the lowest masses.
\citet[][]{bastian2020c} argues that the redshift evolution of $\eta$ is primarily driven by a reduction in $M_{\mathrm{c}}$, which we find here as well (see also \Cref{fig:annuli_cluster_formation_regions}).
Given the decent agreement with \citet[][]{choksi2019c}, a poorer agreement at low-$z$, and good agreement with \citet[][]{bastian2020c}, we conclude that the formation of massive star clusters at high-$z$ may be insensitive to the precise details of the model approach as long as the formation efficiency is high.
Physical effects concerning star cluster assembly may become more important towards lower-$z$.

\subsubsection{Stellar mass}
\label{subsubsec:stellar_mass}

When compared to the {\emosaics} results of \citet[][]{bastian2020c}, we find lower values of $S_{\mathrm{M}}$.\footnote{We omit their results in the right panel of \Cref{fig:mass_fractions_comparison} to improve clarity for a comparison with observational data sets.}
For example, at $z \approx \num{2}$ and $M_{\star} \approx \qty{5e9}{\Msun}$, they estimate $S_{\mathrm{M}} \approx \num{3}$ whereas {\lgalaxies} gives $S_{\mathrm{M}} \approx \num{7}$ and an overall stronger mass dependence.
Given the good agreement in $\eta$ and an improved agreement when taking their $S_{\mathrm{M}}$ values from initial cluster masses (their Figure~\num{5}), we attribute this disagreement to different assumptions of cluster mass-loss prescriptions and efficiencies of cluster formation in low-mass galaxies.

We now focus on a comparison to observational constraints from recent {\jwst} data analyses.
We present the full details concerning the determination of $S_{\mathrm{M}}$ from literature samples in \Cref{sec:observational_data}.
With the exception of the ``Sunburst'' and ``Cosmic Archipelago'' systems, all data points mark lower limits.

Our results agree with parts of the data set at low-$z$ (Sparkler, Sunburst, Cosmic Spear) but fail to account for values $S_{\mathrm{M}} \geq \num{20}$ at high-$z$ (Cosmic Grapes, Bullet Arc-z11).
This discrepancy may have two explanations.
First, to derive the estimates of $S_{\mathrm{M}}$, we assumed that clumps will form star clusters with $f_{\mathrm{bound}} = \num{0.3}$, which approximately matches the estimated value in low-mass galaxies in \Cref{fig:annuli_cluster_formation_regions}, and $\epsilon_{\mathrm{cl}} = \num{0.2}$, which is higher than the fiducial star formation efficiency in discs.
Modifying these values may shift data points where clumps significantly contribute to the overall cluster candidate mass budget.
The half-mass radii of all star cluster candidates in the ``Cosmic Grapes'' and ``Bullet Arc-z11'' galaxies are compact \citep[][]{bradac2025a,fujimoto2025a}, such that this explanation is likely insufficient.

A second explanation concerns a lack of ``clumpiness'' of discs in {\lgalaxies}.
Recent results strengthen the notion that high-$z$ galaxies frequently \citep[e.g.][]{delavega2026a,puskas2026a,sok2026a} contain massive ($M_{\mathrm{cl}} \gtrsim \qty{e6}{\Msun}$) and large ($R_{\mathrm{cl}} \gtrsim \qty{100}{\pc}$) clumpy substructures \citep[e.g.][]{elmegreen2008a,livermore2015a,mestric2022a}.
This structure may already be present in the very early phases of galaxy formation where star formation feedback is absent \citep[e.g.][]{li2005a,renaud2021c,andersson2024a} and no clear disc structure forms.
Within these clumps, the star formation efficiency is increased, resulting in elevated star formation rates of up to \qty{5}{\Msun\per\yr} \citep[][]{messa2025a}.
At the same time, given the increase in gas density, the bound fraction of star formation increases and clumps (or fragments thereof) likely form star clusters \citep[e.g.][]{li2005a,mayer2025a,vandonkelaar2026a}.

In their hydrodynamical simulations, \citet[][]{lahen2023a} find a large range of star cluster formation efficiencies in various star forming environments, highlighting the difference between taking a global star formation rate surface density and a local one.
In contrast, {\lgalaxies} assumes a smooth azimuthal distribution of gas in annuli and does not account for such deviations, including the formation of clumps.
The lack of clumpiness will then reduce the star formation efficiency and bound fraction at high-$z$ and could explain the possible difference with the observational results.
Indeed, the clumpiness of the ``Cosmic Grapes'' system is estimated to be high \citep[][]{fujimoto2025a}, which possibly explains the discrepancy with our results.

Recent observational results indicate that the ``clumpiness'' of galaxies is estimated to be of the order of $\lesssim \qty{30}{\percent}$ \citep[e.g.][]{huertas-company2020a,delavega2026a,puskas2026a,sok2026a}.
Unless the lensed galaxies that contain star cluster candidates are outliers with respect to the whole galaxy population, our results predict that a much larger fraction of galaxies are ``clumpy''.
The observational results may, indeed, be biased to large and luminous clumps to due sensitivity and resolution issues, naturally reducing the degree of ``clumpiness''.

It is also relevant to point out that the implementation of \citet[][]{hoyer2026a} combines the Toomre parameters of the gaseous and stellar disks for an effective value.
While both values are derived from rather simplistic functions, the stability parameter of the gaseous disc typically exceeds the one of the stellar disc, such that $Q_{\mathrm{eff}} \sim Q_{\star}$.
The weighting function, that takes into account the velocity dispersion of the components, is insensitive to the total mass in gas or stars, which results in disc stability even in gas dominated systems.
This approach leads to an overestimation of $Q$, which then underpredicts $f_{\mathrm{bound}}$ and $S_{\mathrm{M}}$.

% CONCLUSIONS
\section{Conclusions}
\label{sec:conclusions}

In this work, we investigate the evolution of the star cluster mass fraction and the two free parameters of the Schechter-like cluster initial mass function (CIMF) and the star cluster mass fraction as a function of virial and stellar mass as a function of galaxy mass and intergalactic regions between $\num{1} \lesssim z \lesssim \num{12}$.
We use a modified version of the semi-analytic galaxy formation model {\lgalaxies} \citep[][]{yates2021a}, which includes physical recipes for the formation and evolution of up to \num{1024} massive star clusters per galaxy \citep[][]{hoyer2026a}, that runs on halo merger trees from Millennium and Millennium-II $N$-body dark matter-only simulations.
The simulations provide the following results for galaxies above $M_{\star} \geq \qty{e8}{\Msun}$:
\begin{itemize}
  \item The parameters governing the bound fraction of star formation and upper truncation mass of the CIMF significantly vary on spatial-, mass-, and temporal scales.
  Overall, both parameters are initially high and significantly decrease with redshift with greater variance and steeper decreases in low-mass galaxies.
  \item Markov Chain Monte Carlo fits to the populations of young ($\tau_{\mathrm{c}} \leq \qty{30}{\mega\yr}$) and massive ($m_{\mathrm{c}} \geq \qty{e4}{\Msun}$) star clusters recover the fiducial value of the fiducial low-mass slope of the CIMF ($\alpha_{\xi} = \num{-2}$) albeit with significant scatter of the order of \num{0.3} at all galaxy masses and redshifts.
  A combination of low number statistics, variations of $m_{\mathrm{t}}$ within and between galaxies, and a degeneracy between both fit parameters result in a poor recovery of the upper truncation mass with respect to the value set by the interstellar medium.
  \item Our results indicate that, after properly accounting for selection and sensitivity biases, the low-mass slope may be recovered from star cluster mass distribution fits.
  Given the mixing of different galaxy regions and characteristics of the interstellar medium, fit estimates on the upper truncation mass may remain uninformative, unless coupled with other constraints.
  \item The star cluster mass fractions peak around $M_{\mathrm{vir}} \approx \qty{e12}{\Msun}$ and $M_{\star} \sim \qtyrange{3e10}{8e10}{\Msun}$, depending on redshift due to the evolution of the stellar-to-halo mass function.
  The fraction decreases towards both mass ends due to a lack of dense gas and inefficient cooling in low- and high-mass galaxies, respectively.
  \item Our mass fractions are in good agreement with previous simulations and reproduce the stellar mass fraction of a few percent at $z \lesssim 2$ from observations.
  At higher redshifts, the simulation underpredicts the observational results due to a combination of observational uncertainties and a lack of a ``clumpy'' disc structure.
  \item Our results indicate that a majority of galaxies at high-$z$ may require such a clump disc structure if the lensed galaxy sample represent well the overall galaxy population.
  Star cluster mass fractions provide an additional constraint on the clumpiness of galaxies at high-$z$ and could indicate that present-day estimates for the clump fraction of galaxies in low-mass systems is underpredicted.
\end{itemize}

\begin{acknowledgements}
NH thanks A.~Claeyssens for granting access to their observational data sets and N.\ Neumayer, S.\ Bonoli, and S.\ Torniamenti for useful discussions.
NH acknowledges funding from the \textit{Centre national d'{\'{e}}tudes spatiales} (CNES) via their postdoctoral fellowship programme.
CL acknowledges funding from the European Research Council (ERC) under the European Union’s Horizon 2020 research and innovation programme (grant agreement No. 852839) as well as funding from the Agence Nationale de la Recherche (ANR project ANR-24-CPJ1-0160-01).
\end{acknowledgements}

% Bibliography
\bibliographystyle{aa}
\bibliography{references.bib}

@article{neumayer2020a,
  author = {N. Neumayer and A. C. Seth and T. B{\"{o}}ker},
  title = "{Nuclear star clusters}",
  journal = {\araa},
  year = {2020},
  month = jul,
  volume = {28},
  number = {1},
  pages = {75},
  doi = {10.1007/s00159-020-00125-0},
  archivePrefix = {arXiv},
  eprint = {2001.03626},
  primaryClass = {astro-ph},
  adsurl = {https://ui.adsabs.harvard.edu/abs/2020A\&ARv..28....4N},
  url = {https://link.springer.com/article/10.1007/s00159-020-00125-0}
}

@article{adamo2017a,
  author = {A. Adamo and J. E. Ryon and M. Messa and H. Kim and K. Grasha and D. O. Cook and D. Calzetti and J. C. Lee and B. C. Whitmore and B. G. Elmegreen and L. Ubeda and L. J. Smith and S. N. Bright and A. Runnholm and J. E. Andrews and M. Fumagalli and D. A. Gouliermis and L. Kahre and P. Nair and D. Thilker and R. Walterbos and A. Wofford and A. Aloisi and G. Ashworth and T. M. Brown and R. Chandar and C. Christian and M. Cignoni and G. C. Clayton and D. A. Dale and S. E. {de Mink} and C. Dobbs and D. M. Elmegreen and A. S. Evans and J. S. Gallagher and E. K. Grebel and A. Herrero and D. A. Hunter and K. E. Johnson and R. C. Kennicutt and M. R. Krumholz and D. Lennon and K. Levay and C. Martin and A. Nota and G. {\"{O}}stlin and A. Pellerin and J. Prieto and M. W. Regan and E. Sabbi and E. Sacchi and D. Schaerer and D. Schiminovich and F. Shabani and M. Tosi and S. D. {Van Dyk} and E. Zackrisson},
  title = "{Legacy ExtraGalactic UV Survey with The Hubble Space Telescope:  Stellar Cluster Catalogs and First Insights Into Cluster Formation and Evolution in NGC{\,}628}",
  journal = {\apj},
  year = {2017},
  month = jun,
  volume = {841},
  number = {2},
  pages = {131--156},
  doi = {10.3847/1538-4357/aa7132},
  archivePrefix = {arXiv},
  eprint = {1705.01588},
  primaryClass = {astro-ph.GA},
  adsurl = {https://ui.adsabs.harvard.edu/abs/2017ApJ...841..131A},
  url = {https://iopscience.iop.org/article/10.3847/1538-4357/aa7132}
}

@article{carlsten2022a,
  author = {S. G. Carlsten and J. E. Greene and R. L. Beaton and J. P. Greco},
  title = "{ELVES II: Globular Clusters and Nuclear Star Clusters of Dwarf Galaxies: the Importance of Environment}",
  journal = {\apj},
  year = {2022},
  month = mar,
  volume = {927},
  number = {1},
  pages = {44},
  doi = {10.3847/1538-4357/ac457e},
  archivePrefix = {arXiv},
  eprint = {2105.03440},
  primaryClass = {astro-ph.GA},
  adsurl = {https://ui.adsabs.harvard.edu/abs/2022ApJ...927...44C},
  url = {https://iopscience.iop.org/article/10.3847/1538-4357/ac457e}
}

@article{lahen2020a,
  author = {N. Lah{\'{e}}n and T. Naab and P. H. Johansson and B. Elmegreen and C.-Y. Hu and S. Walch and U. P. Steinwandel and B. P. Moster},
  title = "{The GRIFFIN Project---Formation of Star Clusters with Individual Massive Stars in a Simulated Dwarf Galaxy Starburst}",
  journal = {\apj},
  year = {2020},
  month = mar,
  volume = {891},
  number = {1},
  pages = {2},
  doi = {10.3847/1538-4357/ab7190},
  archivePrefix = {arXiv},
  eprint = {1911.05093},
  primaryClass = {astro-ph},
  adsurl = {https://ui.adsabs.harvard.edu/abs/2020ApJ...891....2L},
  url = {https://iopscience.iop.org/article/10.3847/1538-4357/ab7190}
}

@article{kruijssen2014c,
  author = {J. M. D. Kruijssen},
  title = "{Globular cluster formation in the context of galaxy formation and evolution}",
  journal = {Classical and Quantum Gravity},
  year = {2014},
  month = dec,
  volume = {31},
  number = {24},
  pages = {244006},
  doi = {10.1088/0264-9381/31/24/244006},
  archiveprefix = {arXiv},
  eprint = {1407.2953},
  primaryclass = {astro-ph.GA},
  adsurl = {https://ui.adsabs.harvard.edu/abs/2014CQGra..31x4006K},
  url = {https://iopscience.iop.org/article/10.1088/0264-9381/31/24/244006}
}

@article{pfeffer2018a,
  author = {J. Pfeffer and J. M. D. Kruijssen and R. A. Crain and N. Bastian},
  title = "{The E-MOSAICS project: simulating the formation and co-evolution of galaxies and their star cluster populations}",
  journal = {\mnras},
  year = {2018},
  month = apr,
  volume = {475},
  number = {4},
  pages = {4309--4346},
  doi = {10.1093/mnras/stx3124},
  archiveprefix = {arXiv},
  eprint = {1712.00019},
  primaryclass = {astro-ph.GA},
  adsurl = {https://ui.adsabs.harvard.edu/abs/2018MNRAS.475.4309P},
  url = {https://academic.oup.com/mnras/article/475/4/4309/4693863}
}

@article{pfeffer2019b,
  author = {J. Pfeffer and N. Bastian and J. M. D. Kruijssen and M. {Reina-Campos} and R. A. Crain and C. Usher},
  title = "{Young star cluster populations in the E-MOSAICS simulations}",
  journal = {\mnras},
  year = {2019},
  month = dec,
  volume = {490},
  number = {2},
  pages = {1714--1733},
  doi = {10.1093/mnras/stz2721},
  archiveprefix = {arXiv},
  eprint = {1907.10118},
  primaryclass = {astro-ph.GA},
  adsurl = {https://ui.adsabs.harvard.edu/abs/2019MNRAS.490.1714P},
  url = {https://academic.oup.com/mnras/article-abstract/490/2/1714/5580611}
}

@article{choksi2018a,
  author = {N. Choksi and O. Y. Gnedin and H. Li},
  title = "{Formation of globular cluster systems: from dwarf galaxies to giants}",
  journal = {\mnras},
  year = {2018},
  month = oct,
  volume = {480},
  number = {2},
  pages = {2343--2356},
  doi = {10.1093/mnras/sty1952},
  archiveprefix = {arXiv},
  eprint = {1801.03515},
  primaryclass = {astro-ph.GA},
  adsurl = {https://ui.adsabs.harvard.edu/abs/2018MNRAS.480.2343C},
  url = {https://academic.oup.com/mnras/article/480/2/2343/5057493}
}

@article{choksi2019b,
  author = {N. Choksi and O. Y. Gnedin},
  title = "{Formation of globular cluster systems - II.\ Impact of the cut-off of the cluster initial mass function}",
  journal = {\mnras},
  year = {2019},
  month = jun,
  volume = {486},
  number = {1},
  pages = {331--343},
  doi = {10.1093/mnras/stz811},
  archiveprefix = {arXiv},
  eprint = {1810.01888},
  primaryclass = {astro-ph.GA},
  adsurl = {https://ui.adsabs.harvard.edu/abs/2019MNRAS.486..331C},
  url = {https://academic.oup.com/mnras/article/486/1/331/5398541}
}

@article{choksi2019c,
  author = {N. Choksi and O. Y. Gnedin},
  title = "{Origins of scaling relations of globular cluster systems}",
  journal = {\mnras},
  year = {2019},
  month = oct,
  volume = {488},
  number = {4},
  pages = {5409--5419},
  doi = {10.1093/mnras/stz2097},
  archiveprefix = {arXiv},
  eprint = {1905.05199},
  primaryclass = {astro-ph.GA},
  adsurl = {https://ui.adsabs.harvard.edu/abs/2019MNRAS.488.5409C},
  url = {https://academic.oup.com/mnras/article/488/4/5409/5542239}
}

@article{elmegreen2010c,
  author = {B. G. Elmegreen},
  title = "{The Globular Cluster Mass Function as a Remnant of Violet Birth}",
  journal = {\apjl},
  year = {2010},
  month = apr,
  volume = {712},
  number = {2},
  pages = {L184--L188},
  doi = {10.1088/2041-8205/712/2/L184},
  archiveprefix = {arXiv},
  eprint = {1003.0798},
  primaryclass = {astro-ph.GA},
  adsurl = {https://ui.adsabs.harvard.edu/abs/2010ApJ...712L.184E},
  url = {https://iopscience.iop.org/article/10.1088/2041-8205/712/2/L184}
}

@article{bastian2008b,
  author = {N. Bastian},
  title = "{On the star formation rate - brightest cluster relation: estimating the peak star formation rate in post-merger galaxies}",
  journal = {\mnras},
  year = {2008},
  month = oct,
  volume = {390},
  number = {2},
  pages = {759--768},
  doi = {10.1111/j.1365-2966.2008.13775.x},
  archiveprefix = {arXiv},
  eprint = {0807.4687},
  primaryclass = {astro-ph.GA},
  adsurl = {https://ui.adsabs.harvard.edu/abs/2008MNRAS.390..759B},
  url = {https://academic.oup.com/mnras/article/390/2/759/1031528}
}

@article{peng2008a,
  author = {E. W. Peng and A. Jord{\'{a}}n and P. C{\^{o}}t{\'{e}} and M. Takamiya and M. J. West and J. P. Blakeslee and C.-W. Chen and L. Ferrarese and S. Mei and J. L. Tonry and A. A. West},
  title = "{The ACS Virgo Cluster Survey.\ XV.\ The Formation Efficiencies of Globular Clusters in Early-Type Galaxies: The Effects of Mass and Environment}",
  journal = {\apj},
  year = {2008},
  month = jul,
  volume = {681},
  number = {1},
  pages = {197--224},
  doi = {10.1086/587951},
  archiveprefix = {arXiv},
  eprint = {0803.0330},
  primaryclass = {astro-ph.GA},
  adsurl = {https://ui.adsabs.harvard.edu/abs/2008ApJ...681..197P},
  url = {https://iopscience.iop.org/article/10.1086/587951}
}

@article{kruijssen2012b,
  author = {J. M. D. Kruijssen and A. P. Cooper},
  title = "{The initial mass spectrum of old globular clusters in dwarf galaxies}",
  journal = {\mnras},
  year = {2012},
  month = feb,
  volume = {420},
  number = {1},
  pages = {340--345},
  doi = {10.1111/j.1365-2966.2011.20037.x},
  archiveprefix = {arXiv},
  eprint = {1110.4106},
  primaryclass = {astro-ph.GA},
  adsurl = {https://ui.adsabs.harvard.edu/abs/2012MNRAS.420..340K},
  url = {https://academic.oup.com/mnras/article/420/1/340/1045674}
}

@article{kruijssen2012d,
  author = {J. M. D. Kruijssen},
  title = "{On the fraction of star formation occurring in bound stellar clusters}",
  journal = {\mnras},
  year = {2012},
  month = nov,
  volume = {426},
  number = {4},
  pages = {3008--3040},
  doi = {10.1111/j.1365-2966.2012.21923.x},
  archiveprefix = {arXiv},
  eprint = {1208.2963},
  primaryclass = {astro-ph.GA},
  adsurl = {https://ui.adsabs.harvard.edu/abs/2012MNRAS.426.3008K},
  url = {https://academic.oup.com/mnras/article/426/4/3008/1014654}
}

@article{elmegreen2008a,
  author = {B. G. Elmegreen},
  title = "{Variations in Stellar Clustering with Environment: Dispersed Star Formation and the Origin of Faint Fuzzies}",
  journal = {\apj},
  year = {2008},
  month = jan,
  volume = {672},
  number = {2},
  pages = {1006--1012},
  doi = {10.1086/523791},
  archiveprefix = {arXiv},
  eprint = {0710.5788},
  primaryclass = {astro-ph.GA},
  adsurl = {https://ui.adsabs.harvard.edu/abs/2008ApJ...672.1006E},
  url = {https://iopscience.iop.org/article/10.1086/523791}
}

@article{henriques2020a,
  author = {B. M. B. Henriques and R. M. Yates and J. Fu and Q. Guo and G. Kauffmann and C. Srisawat and P. A. Thomas and S. D. M. White},
  title = "{L-GALAXIES 2020: Spatially resolved cold gas phases, star formation, and chemical enrichment in galactic discs}",
  journal = {\mnras},
  year = {2020},
  month = feb,
  volume = {491},
  number = {4},
  pages = {5795--5814},
  doi = {10.1093/mnras/stz3233},
  archiveprefix = {arXiv},
  eprint = {2003.05944},
  primaryclass = {astro-ph.GA},
  adsurl = {https://ui.adsabs.harvard.edu/abs/2020MNRAS.491.5795H},
  url = {https://academic.oup.com/mnras/article/491/4/5795/5645253}
}

@article{yates2021a,
  author = {R. M. Yates and B. M. B. Henriques and J. Fu and G. Kauffmann and P. A. Thomas and Q. Guo and S. D. M. White and P. Schady},
  title = "{L-GALAXIES 2020: The evolution of radial metallicity profiles and global metallicites in disc galaxies}",
  journal = {\mnras},
  year = {2021},
  month = may,
  volume = {503},
  number = {3},
  pages = {4474--4495},
  doi = {10.1093/mnras/stab741},
  archiveprefix = {arXiv},
  eprint = {2011.04670},
  primaryclass = {astro-ph.GA},
  adsurl = {https://ui.adsabs.harvard.edu/abs/2021MNRAS.503.4474Y},
  url = {https://academic.oup.com/mnras/article/503/3/4474/6169716}
}

@article{guo2011b,
  author = {Q. Guo and S. White and M. {Boylan-Kolchin} and G. {De Lucia} and G. Kauffmann and G. Lemson and C. Li and V. Springel and S. Weinmann},
  title = "{From dwarf spheroidals to cD galaxies: simulating the galaxy population in a {\ensuremath{\Lambda}}CDM cosmology}",
  journal = {\mnras},
  year = {2011},
  month = may,
  volume = {413},
  number = {1},
  pages = {101--131},
  doi = {10.1111/j.1365-2966.2010.18114.x},
  archiveprefix = {arXiv},
  eprint = {1006.0106},
  primaryclass = {astro-ph.GA},
  adsurl = {https://ui.adsabs.harvard.edu/abs/2011MNRAS.413..101G},
  url = {https://academic.oup.com/mnras/article/413/1/101/1060133}
}

@article{henriques2015a,
  author = {B. M. B. Henriques and S. D. M. White and P. A. Thomas and R. Angulo and Q. Guo and G. Lemson and V. Springel and R. Overzier},
  title = "{Galaxy formation in the Planck cosmology - I.\ Matching the observed evolution of star formation rates, colours and stellar masses}",
  journal = {\mnras},
  year = {2015},
  month = aug,
  volume = {451},
  number = {3},
  pages = {2663--2680},
  doi = {10.1093/mnras/stv705},
  archiveprefix = {arXiv},
  eprint = {1410.0365},
  primaryclass = {astro-ph.GA},
  adsurl = {https://ui.adsabs.harvard.edu/abs/2015MNRAS.451.2663H},
  url = {https://academic.oup.com/mnras/article/451/3/2663/1199296}
}

@article{springel2005c,
  author = {V. Springel and S. D. M. White and A. Jenkins and C. S. Frenk and N. Yoshida and L. Gao and J. Navarro and R. Thacker and D. Croton and J. Helly and J. A. Peacock and S. Cole and P. Thomas and H. Couchman and A. Evrard and J. Colberg and F. Pearce},
  title = "{Simulations of the formation, evolution and clustering of galaxies and quasars}",
  journal = {\nat},
  year = {2005},
  month = jun,
  volume = {435},
  number = {7042},
  pages = {629--636},
  doi = {10.1038/nature03597},
  archiveprefix = {arXiv},
  eprint = {0504097},
  primaryclass = {astro-ph.GA},
  adsurl = {https://ui.adsabs.harvard.edu/abs/2005Natur.435..629S},
  url = {https://www.nature.com/articles/nature03597}
}

@article{portegies-zwart2010b,
  author = {S. F. {Portegies Zwart} and S. L. W. {McMillan} and M. Gieles},
  title = "{Young Massive Star Clusters}",
  journal = {\araa},
  year = {2010},
  month = sep,
  volume = {48},
  number = {},
  pages = {431--493},
  doi = {10.1146/annurev-astro-081309-130834},
  archiveprefix = {arXiv},
  eprint = {1002.1961},
  primaryclass = {astro-ph.GA},
  adsurl = {https://ui.adsabs.harvard.edu/abs/2010ARA&A..48..431P},
  url = {https://www.annualreviews.org/doi/full/10.1146/annurev-astro-081309-130834}
}

@article{krumholz2009b,
  author = {M. R. Krumholz and C. F. {McKee} and J. Tumlinson},
  title = "{The Atomic-to-Molecular Transition in Galaxies.\\ II: H I and H\ensuremath{_{2}} Column Densities}",
  journal = {\apj},
  year = {2009},
  month = mar,
  volume = {693},
  number = {1},
  pages = {216--235},
  doi = {10.1088/0004-637X/693/1/216},
  archiveprefix = {arXiv},
  eprint = {0811.0004},
  primaryclass = {astro-ph.GA},
  adsurl = {https://ui.adsabs.harvard.edu/abs/2009ApJ...693..216K},
  url = {https://iopscience.iop.org/article/10.1088/0004-637X/693/1/216}
}

@article{walter2020d,
  author = {F. Walter and C. Carilli and M. Neeleman and R. Decarli and G. Popping and R. S. Somerville and M. Aravena and F. Bertoldi and L. Boogaard and P. Cox and E. {da Cunha} and B. Magnelli and D. Obreschkow and D. Riechers and H.-W. Rix and I. Smail and A. Weiss and R. J. Assef and F. Bauer and R. Bouwens and T. Contini and P. C. Cortes and E. Daddi and T. {Diaz-Santos} and J. {Gonz{\'{a}}lez-L{\'{o}}pez} and J. Hennawi and J. A. Hodge and H. Inami and R. Ivison and P. Oesch and M. Sargent and P. {van der Werf} and J. Wagg and L. Y. A. Yung},
  title = "{The Evolution of the Baryons Associated with Galaxies Averaged over Cosmic Time and Space}",
  journal = {\apj},
  year = {2020},
  month = oct,
  volume = {902},
  number = {2},
  pages = {111},
  doi = {10.3847/1538-4357/abb82e},
  archiveprefix = {arXiv},
  eprint = {2009.11126},
  primaryclass = {astro-ph.GA},
  adsurl = {https://ui.adsabs.harvard.edu/abs/2020ApJ...902..111W},
  url = {https://iopscience.iop.org/article/10.3847/1538-4357/abb82e}
}

@article{messa2018b,
  author = {M. Messa and A. Adamo and D. Calzetti and M. {Reina-Campos} and D. Colombo and E. Schinnerer and R. Chandar and D. A. Dale and D. A. Gouliermis and K. Grasha and E. K. Grebel and B. G. Elmegreen and M. Fumagalli and K. E. Johnsons and J. M. D. Kruijssen and G. {\"{O}}stlin and F. Shabani and L. J. Smith and B. C. Whitmore},
  title = "{The young star cluster population of M{\,}51 with LEGUS - II.\ Testing environmental dependences}",
  journal = {\mnras},
  year = {2018},
  month = jun,
  volume = {477},
  number = {2},
  pages = {1683--1707},
  doi = {10.1093/mnras/sty577},
  archiveprefix = {arXiv},
  eprint = {1803.08527},
  primaryclass = {astro-ph.GA},
  adsurl = {https://ui.adsabs.harvard.edu/abs/2018MNRAS.477.1683M},
  url = {https://academic.oup.com/mnras/article/477/2/1683/4952003}
}

@article{hislop2022a,
  author = {J. M. Hislop and T. Naab and U. P. Steinwandel and N. Lah{\'{e}}n and D. Irodotou and P. H. Johansson and S. Walch},
  title = "{The challenge of simulating the star cluster population of dwarf galaxies with resolved interstellar medium}",
  journal = {\mnras},
  year = {2022},
  month = feb,
  volume = {509},
  number = {4},
  pages = {5938--5954},
  doi = {10.1093/mnras/stab3347},
  archiveprefix = {arXiv},
  eprint = {2109.08160},
  primaryclass = {astro-ph.GA},
  adsurl = {https://ui.adsabs.harvard.edu/abs/2022MNRAS.509.5938H},
  url = {https://academic.oup.com/mnras/article/509/4/5938/6433641}
}

@article{trujillo-gomez2019a,
  author = {S. {Trujillo-Gomez} and M. {Reina-Campos} and J. M. D. Kruijssen},
  title = "{A model for the minimum mass of bound stellar clusters and its dependence on the galactic environment}",
  journal = {\mnras},
  year = {2019},
  month = sep,
  volume = {488},
  number = {3},
  pages = {3972--3994},
  doi = {10.1093/mnras/stz1932},
  archiveprefix = {arXiv},
  eprint = {1907.04861},
  primaryclass = {astro-ph.GA},
  adsurl = {https://ui.adsabs.harvard.edu/abs/2019MNRAS.488.3972T},
  url = {https://academic.oup.com/mnras/article/488/3/3972/5531335}
}

@article{elmegreen2011a,
  author = {B. G. Elmegreen},
  title = "{On the Initial Conditions for Star Formation and the Initial Mass Function}",
  journal = {\apj},
  year = {2011},
  month = apr,
  volume = {731},
  number = {1},
  pages = {61},
  doi = {10.1088/004-637X/731/1/61},
  archiveprefix = {arXiv},
  eprint = {1102.5232},
  primaryclass = {astro-ph.GA},
  adsurl = {https://ui.adsabs.harvard.edu/abs/2011ApJ...731...61E},
  url = {https://iopscience.iop.org/article/10.1088/0004-637X/731/1/61}
}

@article{rosolowsky2021a,
  author = {E. Rosolowsky and A. Hughes and A. K. Leroy and J. Sun and M. Querejeta and A. Schruba and A. Usero and C. N. Herrera and D. Liu and J. Pety and T. Saito and I. Be{\v{s}}li{\'{c}} and F. Bigiel and G. Blanc and M. CHevance and D. A. Dale and S. Deger and C. M. Faesi and S. C. O. Glover and J. D. Henshaw and R. S. Klessen and J. M. D. Kruijssen and K. Larson and J. Lee and S. Meidt and A. Mok and E. Schinnerer and D. A. Thilker and T. G. Williams},
  title = "{Giant molecular cloud catalogues for PHANGS-ALMA: methods and initial results}",
  journal = {\mnras},
  year = {2021},
  month = mar,
  volume = {502},
  number = {1},
  pages = {1218--1245},
  doi = {10.1093/mnras/stab085},
  archiveprefix = {arXiv},
  eprint = {2101.04697},
  primaryclass = {astro-ph.GA},
  adsurl = {https://ui.adsabs.harvard.edu/abs/2021MNRAS.502.1218R},
  url = {https://academic.oup.com/mnras/article/502/1/1218/6101227}
}

@article{moster2018a,
  author = {B. P. Moster and T. Naab and S. D. M. White},
  title = "{EMERGE - an empirical model for the formation of galaxies since \ensuremath{z \sim 10}}",
  journal = {\mnras},
  year = {2018},
  month = jun,
  volume = {477},
  number = {2},
  pages = {1822--1852},
  doi = {10.1093/mnras/sty65510.48550/arXiv.1705.05373},
  archiveprefix = {arXiv},
  eprint = {1705.05373},
  primaryclass = {astro-ph.GA},
  adsurl = {https://ui.adsabs.harvard.edu/abs/2018MNRAS.477.1822M},
  url = {https://academic.oup.com/mnras/article/477/2/1822/4939290}
}

@article{efstathiou1982a,
  author = {G. Efstathiou and G. Lake and J. Negroponte},
  title = "{The stability and masses of disc galaxies}",
  journal = {\mnras},
  year = {1982},
  month = jun,
  volume = {199},
  number = {},
  pages = {1069--1088},
  doi = {10.1093/mnras/199.4.1069},
  archiveprefix = {},
  eprint = {},
  primaryclass = {},
  adsurl = {https://ui.adsabs.harvard.edu/abs/1982MNRAS.199.1069E},
  url = {https://academic.oup.com/mnras/article/199/4/1069/2893642}
}

@article{hoyer2023a,
  author = {N. Hoyer and N. Neumayer and A. C. Seth and I. Y. Georgiev and J. E. Greene},
  title = "{Photometric and Structural Parameters of Newly Discovered Nuclear Star Clusters in Local Volume Galaxies}",
  journal = {\mnras},
  year = {2023},
  month = jan,
  volume = {520},
  number = {3},
  pages = {4664--4682},
  doi = {10.1093/mnras/stad220},
  archiveprefix = {arXiv},
  eprint = {2212.04151},
  primaryclass = {astro-ph.GA},
  adsurl = {https://ui.adsabs.harvard.edu/abs/2023MNRAS.tmp..236H},
  url = {https://academic.oup.com/mnras/advance-article/doi/10.1093/mnras/stad220/6994541}
}

@article{kennicutt1998a,
  author = {R. C. Kennicutt},
  title = "{Star Formation in Galaxies Along the Hubble Sequence}",
  journal = {\araa},
  year = {1998},
  month = jan,
  volume = {36},
  number = {},
  pages = {189--232},
  doi = {10.1146/annurev.astro.36.1.189},
  archiveprefix = {arXiv},
  eprint = {9807187},
  primaryclass = {astro-ph},
  adsurl = {https://ui.adsabs.harvard.edu/abs/1998ARA&A..36..189K},
  url = {https://www.annualreviews.org/doi/full/10.1146/annurev.astro.36.1.189},
}

@article{romeo2011a,
  author = {A. B. Romeo and J. Wiegert},
  title = "{The effective stability parameter for two-component galactic discs: is \ensuremath{Q^{-1} \approx Q^{-1}_{stars} + Q^{-1}_{gas}}?}",
  journal = {\mnras},
  year = {2011},
  month = sep,
  volume = {416},
  number = {2},
  pages = {1191--1196},
  doi = {10.1111/j.1365-2966.2011.19120.x},
  archiveprefix = {arXiv},
  eprint = {1101.4519},
  primaryclass = {astro-ph},
  adsurl = {https://ui.adsabs.harvard.edu/abs/2011MNRAS.416.1191R},
  url = {https://academic.oup.com/mnras/article/416/2/1191/1059217},
}

@article{lada2003a,
  author = {C. J. Lada and E. A. Lada},
  title = "{Embedded Clusters in Molecular Clouds}",
  journal = {\araa},
  year = {2003},
  month = jan,
  volume = {41},
  number = {},
  pages = {57--115},
  doi = {10.1146/annurev.astro.41.011802.094844},
  archiveprefix = {arXiv},
  eprint = {0301540},
  primaryclass = {astro-ph.GA},
  adsurl = {https://ui.adsabs.harvard.edu/abs/2003ARA%26A..41...57L},
  url = {https://www.annualreviews.org/doi/full/10.1146/annurev.astro.41.011802.094844},
}

@article{greene2020a,
  author = {J. E. Greene and J. Strader and L. C. Ho},
  title = "{Intermediate-Mass Black Holes}",
  journal = {\araa},
  year = {2020},
  month = aug,
  volume = {58},
  number = {},
  pages = {257--312},
  doi = {10.1146/annurev-astro-032620-021835},
  archiveprefix = {arXiv},
  eprint = {1911.09678},
  primaryclass = {astro-ph.GA},
  adsurl = {https://ui.adsabs.harvard.edu/abs/2020ARA&A..58..257G},
  url = {https://www.annualreviews.org/doi/full/10.1146/annurev-astro-032620-021835},
}

@article{bastian2012a,
  author = {N. Bastian and A. Adamo and M. Gieles and E. {Silva-Villa} and H. J. G. L. M. Lamers and S. S. Larsen and L. J. Smith and I. S. Konstantopoulos and E. Zackrisson},
  title = "{Stellar clusters in M{\,}83: formation, evolution, disruption and the influence of the environment}",
  journal = {\mnras},
  year = {2012},
  month = jan,
  volume = {419},
  number = {3},
  pages = {2606--2622},
  doi = {10.1111/j.1365-2966.2011.19909.x},
  archiveprefix = {arXiv},
  eprint = {1109.6015},
  primaryclass = {astro-ph.GA},
  adsurl = {https://ui.adsabs.harvard.edu/abs/2012MNRAS.419.2606B},
  url = {https://academic.oup.com/mnras/article/419/3/2606/1069815}
}

@article{gnedin2000c,
  author = {N. Y. Gnedin},
  title = "{Cosmological Reionization by Stellar Sources}",
  journal = {\apj},
  year = {2000},
  month = jun,
  volume = {535},
  number = {2},
  pages = {530--554},
  doi = {10.106/308876},
  archiveprefix = {arXiv},
  eprint = {9909383},
  primaryclass = {astro-ph.GA},
  adsurl = {https://ui.adsabs.harvard.edu/abs/2000ApJ...535..530G},
  url = {https://iopscience.iop.org/article/10.1086/308876}
}

@article{adamo2015b,
  author = {A. Adamo and J. M. D. Kruijssen and N. Bastian and E. {Silva-Villa} and J. Ryon},
  title = "{Probing the role of the galactic environment in the formation of stellar clusters, using M{\,}83 as a test bench}",
  journal = {\mnras},
  year = {2015},
  month = sep,
  volume = {452},
  number = {1},
  pages = {246--260},
  doi = {10.1093/mnras/stv1203},
  archiveprefix = {arXiv},
  eprint = {1505.07475},
  primaryclass = {astro-ph.GA},
  adsurl = {https://ui.adsabs.harvard.edu/abs/2015MNRAS.452..246A},
  url = {https://academic.oup.com/mnras/article/452/1/246/1747844}
}

@article{gieles2009a,
  author = {M. Gieles},
  title = "{The early evolution of the star cluster mass function}",
  journal = {\mnras},
  year = {2009},
  month = apr,
  volume = {394},
  number = {4},
  pages = {2113--2126},
  doi = {10.1111/j.1365-2966.200914473.x},
  archiveprefix = {arXiv},
  eprint = {0901.0830},
  primaryclass = {astro-ph.GA},
  adsurl = {https://ui.adsabs.harvard.edu/abs/2009MNRAS.394.2113G},
  url = {https://academic.oup.com/mnras/article/394/4/2113/1205414}
}

@article{planck2014a,
  author = {{Planck Collaboration}},
  collaboration = "{Planck Collaboration}",
  title = "{Planck 2013 results.\ XVI.\ Cosmological parameters}",
  journal = {\aap},
  year = {2014},
  month = nov,
  volume = {571},
  number = {},
  pages = {A16},
  doi = {10.1051/0004-6361/201321591},
  archiveprefix = {arXiv},
  eprint = {1303.5076},
  primaryclass = {astro-ph.CO},
  adsurl = {https://ui.adsabs.harvard.edu/abs/2014A&A...571A..16P},
  url = {https://www.aanda.org/articles/aa/full_html/2014/11/aa21591-13/aa21591-13.html}
}

@article{boylan-kolchin2009a,
  author = {M. {Boylan-Kolchin} and V. Springel and S. D. M. White and A. Jenkins and G. Lemson},
  title = "{Resolving cosmic structure formation with the Millennium-II Simulation}",
  journal = {\mnras},
  year = {2009},
  month = sep,
  volume = {398},
  number = {3},
  pages = {1150--1164},
  doi = {10.1111/j.1365-2966.2009.15191.x},
  archiveprefix = {arXiv},
  eprint = {0903.3041},
  primaryclass = {astro-ph.CO},
  adsurl = {https://ui.adsabs.harvard.edu/abs/2009MNRAS.398.1150B},
  url = {https://academic.oup.com/mnras/article/398/3/1150/1261296}
}

@article{zhang1999a,
  author = {Q. Zhang and S. M. Fall},
  title = "{The Mass Function of Young Star Clusters in the ``Antennae'' Galaxies}",
  journal = {\apjl},
  year = {1999},
  month = dec,
  volume = {527},
  number = {2},
  pages = {L81--L84},
  doi = {10.1086/312412},
  archiveprefix = {arXiv},
  eprint = {9911229},
  primaryclass = {astro-ph.GA},
  adsurl = {https://ui.adsabs.harvard.edu/abs/1999ApJ...527L..81Z},
  url = {https://iopscience.iop.org/article/10.1086/312412}
}

@article{krumholz2019c,
  author = {M. R. Krumholz and C. F. {McKee} and J. {Bland-Hawthorn}},
  title = "{Star Clusters Across Cosmic Time}",
  journal = {\araa},
  year = {2019},
  month = aug,
  volume = {57},
  number = {},
  pages = {227--303},
  doi = {10.1146/annurev-astro-091918-104430},
  archiveprefix = {arXiv},
  eprint = {1812.01615},
  primaryclass = {astro-ph.GA},
  adsurl = {https://ui.adsabs.harvard.edu/abs/2019ARA&A..57..227K},
  url = {https://www.annualreviews.org/doi/full/10.1146/annurev-astro-091918-104430}
}

@article{johnson2017a,
  author = {L. C. Johnson and A. C. Seth and J. J. Dalcanton and L. C. Beerman and M. Fouesneau and D. R. Weisz and T. A. Bell and A. E. Dolphin and K. Sandstrom and B. F. Williams},
  title = "{Panchromatic Hubble Andromeda Treasury.\ XVIII.\ The High-mass Truncation of the Star Cluster Mass Function}",
  journal = {\apj},
  year = {2017},
  month = apr,
  volume = {839},
  number = {2},
  pages = {78},
  doi = {10.3847/1538-4357/aa6a1f},
  archiveprefix = {arXiv},
  eprint = {1703.10312},
  primaryclass = {astro-ph.GA},
  adsurl = {https://ui.adsabs.harvard.edu/abs/2017ApJ...839...78J},
  url = {https://iopscience.iop.org/article/10.3847/1538-4357/aa6a1f}
}

@article{larsen2009a,
  author = {S. S. Larsen},
  title = "{The mass function of young star clusters in spiral galaxies}",
  journal = {\aap},
  year = {2009},
  month = feb,
  volume = {494},
  number = {2},
  pages = {539--551},
  doi = {10.1051/0004-6361:200811212},
  archiveprefix = {arXiv},
  eprint = {0812.1400},
  primaryclass = {astro-ph.GA},
  adsurl = {https://ui.adsabs.harvard.edu/abs/2009A&A...494..539L},
  url = {https://www.aanda.org/component/article?access=bibcode&bibcode=&bibcode=2009A%2526A...494..539LFUL}
}

@article{plummer1911a,
  author = {H. C. Plummer},
  title = "{On the problem of distribution in globular star clusters}",
  journal = {\mnras},
  year = {1911},
  month = mar,
  volume = {71},
  number = {5},
  pages = {460--470},
  doi = {10.1093/mnras/71.5.460},
  archiveprefix = {},
  eprint = {},
  primaryclass = {},
  adsurl = {https://ui.adsabs.harvard.edu/abs/1911MNRAS..71..460P},
  url = {https://academic.oup.com/mnras/article/71/5/460/972150}
}

@article{goddard2010a,
  author = {Q. E. Goddard and N. Bastian and R. C. Kennicutt},
  title = "{On the fraction of star clusters surviving the embedded phase}",
  journal = {\mnras},
  year = {2010},
  month = jun,
  volume = {405},
  number = {2},
  pages = {857--869},
  doi = {10.1111/j.1365-2966.2010.16511.x},
  archiveprefix = {arXiv},
  eprint = {1002.2894},
  primaryclass = {astro-ph.GA},
  adsurl = {https://ui.adsabs.harvard.edu/abs/2010MNRAS.405..857G},
  url = {https://academic.oup.com/mnras/article/405/2/857/1178076}
}

@article{claeyssens2023a,
  author = {A. Claeyssens and A. Adamo and J. Richard and G. Mahler and M. Messa and M. {Dessauges-Zavadsky}},
  title = {Star formation at the smallest scales: a JWST study of the clump populations in SMACS0723},
  journal = {\mnras},
  year = {2023},
  month = apr,
  volume = {520},
  number = {2},
  pages = {2180--2203},
  doi = {10.1093/mnras/stac3791},
  archiveprefix = {arXiv},
  eprint = {2208.10450},
  primaryclass = {astro-ph.GA},
  adsurl = {https://ui.adsabs.harvard.edu/abs/2023MNRAS.520.2180C},
  url = {https://academic.oup.com/mnras/article/520/2/2180/6972385}
}

@article{vanzella2023a,
  author = {E. Vanzella and A. Claeyssens and B. Welch and A. Adamo and D. Coe and J. M. Diego and G. Mahler and G. Khullar and V. Kokorev and M. Oguri and S. Ravindranath and L. J. Furtak and T. Y.-Y. Hsiao and Abdurro'uf and N. Mandelker and G. Brammer and L. D. Bradley and M. Brada{\v{c}} and C. J. Conselice and P. Dayal and M. Nonino and F. {Andrade-Santos} and R. A. Windhorst and N. Pirzkal and K. Sharon and S. E. {de Mink} and S. Fujimoto and A. Zitrin and J. J. Eldridge and C. Norman},
  title = {JWST/NIRCam Probes Young Star Clusters in the Reionization Era Sunrise Arc},
  journal = {\apj},
  year = {2023},
  month = mar,
  volume = {945},
  number = {1},
  pages = {53},
  doi = {10.3847/1538-4357/acb59a},
  archiveprefix = {arXiv},
  eprint = {2211.09839},
  primaryclass = {astro-ph.GA},
  adsurl = {https://ui.adsabs.harvard.edu/abs/2023ApJ...945...53V},
  url = {https://iopscience.iop.org/article/10.3847/1538-4357/acb59a}
}

@article{mowla2022b,
  author = {L. Mowla and K. G. Iyer and G. Desprez and V. {Estrada-Carpenter} and N. S. Martis and G. Noirot and G. T. Sarrouh and V. Strait and Y. Asada and R. G. Abraham and G. Brammer and M. Sawicki and C. J. Willott and M. Bradac and R. Doyon and A. Muzzin and C. Pacifici and S. Ravinranath and J. Zabl},
  title = {The Sparkler: Evolved High-redshift Globular Cluster Candidates Captured by JWST},
  journal = {\apjl},
  year = {2022},
  month = oct,
  volume = {937},
  number = {2},
  pages = {L35},
  doi = {10.3847/2041-8213/ac90ca},
  archiveprefix = {arXiv},
  eprint = {2208.02233},
  primaryclass = {astro-ph.GA},
  adsurl = {https://ui.adsabs.harvard.edu/abs/2022ApJ...937L..35M},
  url = {https://iopscience.iop.org/article/10.3847/2041-8213/ac90ca}
}

@article{gieles2011a,
  author = {M. Gieles and S. F. {Portegies Zwart}},
  title = "{The distinction between star clusters and associations}",
  journal = {\mnras},
  year = {2011},
  month = jan,
  volume = {410},
  number = {1},
  pages = {L6--L7},
  doi = {10.1111/j.1745-3933.2010.00967.x},
  archiveprefix = {arXiv},
  eprint = {1010.1720},
  primaryclass = {astro-ph.GA},
  adsurl = {https://ui.adsabs.harvard.edu/abs/2011MNRAS.410L...6G},
  url = {https://academic.oup.com/mnrasl/article/410/1/L6/989254},
}

@article{renaud2018b,
  author = {F. Renaud},
  title = "{Star clusters in evolving galaxies}",
  journal = {New Astronomy Reviews},
  year = {2018},
  month = apr,
  volume = {81},
  number = {},
  pages = {1--38},
  doi = {10.1016/j.newar.2018.03.001},
  archiveprefix = {arXiv},
  eprint = {1801.04278},
  primaryclass = {astro-ph.GA},
  adsurl = {https://ui.adsabs.harvard.edu/abs/2018NewAR..81....1R},
  url = {https://ui.adsabs.harvard.edu/abs/2018NewAR..81....1R},
}

@article{bik2003a,
  author = {A. Bik and H. J. G. L. M. Lamers and N. Bastian and N. Panagia and M. Romaniello},
  title = "{Clusters in the inner spiral arms of M{\,}51: The cluster IMF and the formation history}",
  journal = {\aap},
  year = {2003},
  month = jan,
  volume = {397},
  number = {},
  pages = {473--486},
  doi = {10.1051/0004-6361:20021384},
  archiveprefix = {arXiv},
  eprint = {0210594},
  primaryclass = {astro-ph.GA},
  adsurl = {https://ui.adsabs.harvard.edu/abs/2003A&A...397..473B},
  url = {https://www.aanda.org/component/article?access=bibcode&bibcode=&bibcode=2003A%2526A...397..473BFUL},
}

@article{peng2006a,
  author = {E. W. Peng and A. Jord{\'{a}}n and P. C{\^{o}}t{\'{e}} and J. P. Blakeslee and L. Ferrarese and S. Mei and M. J. West and D. Merritt and M. Milosavljevi{\'{c}} and J. L. Tonry},
  title = "{The ACS Virgo Cluster Survey.\ IX.\ The Color Distribution of Globular Cluster Systems in Early-Type Galaxies}",
  journal = {\apj},
  year = {2006},
  month = mar,
  volume = {639},
  number = {1},
  pages = {95--119},
  doi = {10.1086/498210},
  archiveprefix = {arXiv},
  eprint = {0509654},
  primaryclass = {astro-ph.GA},
  adsurl = {https://ui.adsabs.harvard.edu/abs/2006ApJ...639...95P},
  url = {https://iopscience.iop.org/article/10.1086/498210},
}

@article{adamo2024a,
  author = {A. Adamo and L. D. Bradley and E. Vanzella and A. Claeyssens and B. Welch and J. M. Diego and G. Mahler and M. Oguri and K. Sharon and Abdurro'uf and T. Y.-Y. Hsiao and X. Xu and M. Messa and A. E. Lassen and E. Zackrisson and G. Brammer and D. Coe and V. Kokorev and M. Ricotti and A. Zitrin and S. Fujimoto and A. K. Inoue and T. Resseguier and J. R. Rigby and Y. {Jim{\'{e}}nez-Teja} and R. A. Windhorst and T. Hashimoto and Y. Tamura},
  title = "{Bound star clusters observed in a lensed galaxy 460 Myr after the Big Bang}",
  journal = {\nat},
  year = {2024},
  month = aug,
  volume = {632},
  number = {8025},
  pages = {513--516},
  doi = {10.1038/s41586-024-07703-7},
  archiveprefix = {arXiv},
  eprint = {2401.03224},
  primaryclass = {astro-ph.GA},
  adsurl = {https://ui.adsabs.harvard.edu/abs/2024Natur.632..513A},
  url = {https://www.nature.com/articles/s41586-024-07703-7},
}

@article{angulo2010b,
  author = {R. E. Angulo and S. D. M. White},
  title = "{One simulation to fit them all - changing the background parameters of a cosmological N-body simulation}",
  journal = {\mnras},
  year = {2010},
  month = jun,
  volume = {405},
  number = {1},
  pages = {143--154},
  doi = {10.1111/j.1365-2966.2010.16459.x},
  archiveprefix = {arXiv},
  eprint = {0912.4277},
  primaryclass = {astro-ph.CO},
  adsurl = {https://ui.adsabs.harvard.edu/abs/2010MNRAS.405..143A},
  url = {https://academic.oup.com/mnras/article/405/1/143/1020967}
}

@article{henriques2013a,
  author = {B. M. B. Henriques and S. D. M. White and P. A. Thomas and R. E. Angulo and Q. Guo and G. Lemson and V. Springel},
  title = "{Simulations of the galaxy population constrained by observations from \ensuremath{z = 3} to the present day: implications for galactic winds and the fate of their ejecta}",
  journal = {\mnras},
  year = {2013},
  month = jun,
  volume = {431},
  number = {4},
  pages = {3373--3395},
  doi = {10.1093/mnras/stt415},
  archiveprefix = {arXiv},
  eprint = {1212.1717},
  primaryclass = {astro-ph.CO},
  adsurl = {https://ui.adsabs.harvard.edu/abs/2013MNRAS.431.3373H},
  url = {https://academic.oup.com/mnras/article/431/4/3373/1149793}
}

@article{lahen2023a,
  author = {N. Lah{\'{e}}n and T. Naab and G. Kauffmann and D. Sz{\'{e}}csi and J. M. Hislop and A. Rantala and A. Kozyreva and S. Walch and C.-Y. Hu},
  title = "{Formation of star clusters and enrichment by massive stars in simulations of low-metallicity galaxies with a fully sampled initial stellar mass function}",
  journal = {\mnras},
  year = {2023},
  month = jun,
  volume = {522},
  number = {2},
  pages = {3092--3116},
  doi = {10.1093/mnras/stad1147},
  archiveprefix = {arXiv},
  eprint = {2211.15705},
  primaryclass = {astro-ph.GA},
  adsurl = {https://ui.adsabs.harvard.edu/abs/2023MNRAS.522.3092L},
  url = {https://academic.oup.com/mnras/article/522/2/3092/7129019}
}

@article{reina-campos2017a,
  author = {M. {Reina-Campos} and J. M. D. Kruijssen},
  title = "{A unified model for the maximum mass scales of molecular clouds, stellar clusters and high-redshift clumps}",
  journal = {\mnras},
  year = {2017},
  month = aug,
  volume = {469},
  number = {2},
  pages = {1282--1298},
  doi = {10.1093/mnras/stx790},
  archiveprefix = {arXiv},
  eprint = {1704.00732},
  primaryclass = {astro-ph.GA},
  adsurl = {https://ui.adsabs.harvard.edu/abs/2017MNRAS.469.1282R},
  url = {https://academic.oup.com/mnras/article/469/2/1282/3096000}
}

@article{somerville2001b,
  author = {R. S. Somerville and J. R. Primack and S. M. Faber},
  title = "{The nature of high-redshift galaxies}",
  journal = {\mnras},
  year = {2001},
  month = feb,
  volume = {320},
  number = {4},
  pages = {504--528},
  doi = {10.1046/j.1365-8711.2001.03975.x},
  archiveprefix = {arXiv},
  eprint = {9806228},
  primaryclass = {astro-ph.GA},
  adsurl = {https://ui.adsabs.harvard.edu/abs/2001MNRAS.320..504S},
  url = {https://academic.oup.com/mnras/article/320/4/504/977116}
}

@article{bradley2025a,
  author = {L. D. Bradley and A. Adamo and E. Vanzella and K. Sharon and G. Brammer and D. Coe and J. M. Diego and V. Kokorev and G. Mahler and M. Oguri and {Abdurro'uf} and R. Bhatawdekar and L. Christensen and S. Fujimoto and T. Hasimoto and T. Y.-Y. Hsiao and A. K. Inoue and Y. {Jim{\'{e}}nez-Teja} and M. Messa and C. Norman and M. Ricotti and Y. Tamura and R. A. Windhorst and X. Xu and A. Zitrin},
  title = "{Unveiling the Cosmic Gems Arc at \ensuremath{z \sim 10} with JWST NIRCam}",
  journal = {\apj},
  year = {2025},
  month = sep,
  volume = {991},
  number = {1},
  pages = {32},
  doi = {10.3847/1538-4357/adf638},
  archiveprefix = {arXiv},
  eprint = {2404.10770},
  primaryclass = {astro-ph.GA},
  adsurl = {https://ui.adsabs.harvard.edu/abs/2025ApJ...991...32B},
  url = {https://iopscience.iop.org/article/10.3847/1538-4357/adf638},
}

@article{vanzella2017c,
  author = {E. Vanzella and F. Calura and M. Meneghetti and A. Mercurio and M. Castellano and G. B. Caminha and I. Balestra and P. Rosati and P. Tozzi and S. {De Barros} and A. Grazian and A. {D'Ercole} and L. Ciotti and K. Caputi and C. Grillo and E. Merlin and L. Pentericci and A. Fontana and S. Cristiani and D. Coe},
  title = "{Paving the way for the JWST: witnessing globular cluster formation at \ensuremath{z > 3}}",
  journal = {\mnras},
  year = {2017},
  month = jun,
  volume = {467},
  number = {4},
  pages = {4303--4321},
  doi = {10.1093/mnras/stx351},
  archiveprefix = {arXiv},
  eprint = {1612.01526},
  primaryclass = {astro-ph.GA},
  adsurl = {https://ui.adsabs.harvard.edu/abs/2017MNRAS.467.4304V},
  url = {https://academic.oup.com/mnras/article/467/4/4304/2980622},
}

@article{vanzella2019a,
  author = {E. Vanzella and F. Calura and M. Meneghetti and M. Castellano and G. B. Caminha and A. Mercurio and G. Cupani and P. Rosati and C. Grillo and R. Gilli and M. Mignoli and G. Fiorentino and C. Arcidiacono and M. Lombini and F. Cortecchia},
  title = "{Massive star cluster formation under the microscope at \ensuremath{z = 6}}",
  journal = {\mnras},
  year = {2019},
  month = mar,
  volume = {483},
  number = {3},
  pages = {3618--3635},
  doi = {10.1093/mnras/sty3311},
  archiveprefix = {arXiv},
  eprint = {1809.02617},
  primaryclass = {astro-ph.GA},
  adsurl = {https://ui.adsabs.harvard.edu/abs/2019MNRAS.483.3618V},
  url = {https://academic.oup.com/mnras/article/483/3/3618/5232387},
}

@article{bastian2020c,
  author = {N. Bastian and J. Pfeffer and J. M. D. Kruijssen and R. A. Crain and S. {Trujillo-Gomez} and M. {Reina-Campos}},
  title = "{The globular cluster system mass-halo mass relation in the E-MOSAICS simulations}",
  journal = {\mnras},
  year = {2020},
  month = oct,
  volume = {498},
  number = {1},
  pages = {1050--1061},
  doi = {10.1093/mnras/staa2453},
  archiveprefix = {arXiv},
  eprint = {2005.05991},
  primaryclass = {astro-ph.GA},
  adsurl = {https://ui.adsabs.harvard.edu/abs/2020MNRAS.498.1050B},
  url = {https://academic.oup.com/mnras/article/498/1/1050/5894383},
}

@article{springel2001c,
  author = {V. Springel and S. D. M. White and G. Tormen and G. Kauffmann},
  title = "{Populating a cluster of galaxies - I.\ Results at \ensuremath{z=0}}",
  journal = {\mnras},
  year = {2001},
  month = dec,
  volume = {328},
  number = {3},
  pages = {726--750},
  doi = {10.1046/j.1365-8711.2001.04912.x},
  archiveprefix = {arXiv},
  eprint = {0012055},
  primaryclass = {astro-ph.GA},
  adsurl = {https://ui.adsabs.harvard.edu/abs/2001MNRAS.328..726S},
  url = {https://academic.oup.com/mnras/article/328/3/726/1241140},
}

@article{hughes2022a,
  author = {M. E. Hughes and J. L. Pfeffer and N. Bastian and M. Martig and J. M. D. Kruijssen and R. A. Crain and M. {Reina-Campos} and S. {Trujillo-Gomez}},
  title = "{The physics governing the upper truncation mass of the globular cluster mass function}",
  journal = {\mnras},
  year = {2022},
  month = mar,
  volume = {510},
  number = {4},
  pages = {6190--6200},
  doi = {10.1093/mnras/stab3597},
  archiveprefix = {arXiv},
  eprint = {2112.02050},
  primaryclass = {astro-ph.GA},
  adsurl = {https://ui.adsabs.harvard.edu/abs/2022MNRAS.510.6190H},
  url = {https://academic.oup.com/mnras/article/510/4/6190/6515979},
}

@article{portegies-zwart2002a,
  author = {S. F. {Portegies Zwart} and J. Makino and S. L. W. {McMillan} and P. Hut},
  title = "{The Lives and Deaths of Star Clusters near the Galactic Center}",
  journal = {\apj},
  year = {2002},
  month = jan,
  volume = {565},
  number = {1},
  pages = {265--279},
  doi = {10.1086/324141},
  archiveprefix = {arXiv},
  eprint = {0102259},
  primaryclass = {astro-ph.GA},
  adsurl = {https://ui.adsabs.harvard.edu/abs/2002ApJ...565..265P},
  url = {https://iopscience.iop.org/article/10.1086/324141},
}

@article{de-lucia2007b,
  author = {G. {De Lucia} and J. Blaizot},
  title = "{The hierarchical formation of the brightest cluster galaxies}",
  journal = {\mnras},
  year = {2007},
  month = feb,
  volume = {375},
  number = {1},
  pages = {2--14},
  doi = {10.1111/j.1365-2966.2006.11287.x},
  archiveprefix = {arXiv},
  eprint = {0606519},
  primaryclass = {astro-ph.CO},
  adsurl = {https://ui.adsabs.harvard.edu/abs/2007MNRAS.375....2D},
  url = {https://academic.oup.com/mnras/article/375/1/2/986117},
}

@article{croton2006a,
  author = {D. J. Croton and V. Springel and S. D. M. White and G. {De Lucia} and C. S. Frenk and L. Gao and A. Jenkins and G. Kauffmann and J. F. Navarro and N. Yoshida},
  title = "{The many lives of active galactic nuclei: cooling flows, black holes and the luminosities and colours of galaxies}",
  journal = {\mnras},
  year = {2006},
  month = jan,
  volume = {365},
  number = {1},
  pages = {11--28},
  doi = {10.1111/j.1365-2966.2005.09675.x},
  archiveprefix = {arXiv},
  eprint = {0508046},
  primaryclass = {astro-ph.CO},
  adsurl = {https://ui.adsabs.harvard.edu/abs/2006MNRAS.365...11C},
  url = {https://academic.oup.com/mnras/article/365/1/11/1077668},
}

@article{li2017a,
  author = {H. Li and O. Y. Gnedin and N. Y. Gnedin and X. Meng and V. A. Semenov and A. V. Kravtsov},
  title = "{Star Cluster Formation in Cosmological Simulations.\ I.\ Properties of Young Clusters}",
  journal = {\apj},
  year = {2017},
  month = jan,
  volume = {834},
  number = {1},
  pages = {69},
  doi = {10.3847/1538-4357/834/1/69},
  archiveprefix = {arXiv},
  eprint = {1608.03244},
  primaryclass = {astro-ph.GA},
  adsurl = {https://ui.adsabs.harvard.edu/abs/2017ApJ...834...69L},
  url = {https://iopscience.iop.org/article/10.3847/1538-4357/834/1/69},
}

@article{hudson2014a,
  author = {M. J. Hudson and G. L. Harris and W. E. Harris},
  title = "{Dark Matter Halos in Galaxies and Globular Cluster Populations}",
  journal = {\apjl},
  year = {2014},
  month = may,
  volume = {787},
  number = {1},
  pages = {L5},
  doi = {10.1088/2041-8205/787/1/L5},
  archiveprefix = {arXiv},
  eprint = {1404.1920},
  primaryclass = {astro-ph.GA},
  adsurl = {https://ui.adsabs.harvard.edu/abs/2014ApJ...787L...5H},
  url = {https://iopscience.iop.org/article/10.1088/2041-8205/787/1/L5},
}

@article{fu2013a,
  author = {J. Fu and G. Kauffmann and M.-L. Huang and R. M. yates and S. Moran and T. M. Heckman and R. Dav{\'{e}} and Q. Guo and B. M. B. Henriques},
  title = "{Star formation and emtallicity gradients in semi-analytic models of disc galaxy formation}",
  journal = {\mnras},
  year = {2013},
  month = sep,
  volume = {434},
  number = {2},
  pages = {1531--1548},
  doi = {10.1093/mnras/stt1117},
  archiveprefix = {arXiv},
  eprint = {1303.5586},
  primaryclass = {astro-ph.CO},
  adsurl = {https://ui.adsabs.harvard.edu/abs/2013MNRAS.434.1531F},
  url = {https://academic.oup.com/mnras/article/434/2/1531/1072684},
}

@article{devecchi2009a,
  author = {B. Devecchi and M. Volonteri},
  title = "{Formation of the First Nuclear Star Clusters and Massive Black Holes at High Redshift}",
  journal = {\apj},
  year = {2009},
  month = mar,
  volume ={694},
  number = {1},
  pages = {302--313},
  doi = {10.1088/0004-637X/694/1/302},
  archiveprefix = {arXiv},
  eprint = {0810.1057},
  primaryclass = {astro-ph.GA},
  adsurl = {https://ui.adsabs.harvard.edu/abs/2009ApJ...694..302D},
  url = {https://iopscience.iop.org/article/10.1088/0004-637X/694/1/302},
}

@article{heyer2009a,
  author = {M. Heyer and C. Krawczyk and J. Duval and J. M. Jackson},
  title = "{Re-Examining Larson's Scaling Relationships in Galactic Molecular Clouds}",
  journal = {\apj},
  year = {2009},
  month = jul,
  volume = {699},
  number = {2},
  pages = {1092--1103},
  doi = {10.1088/0004-637X/699/2/1092},
  archiveprefix = {arXiv},
  eprint = {0809.1397},
  primaryclass = {astro-ph.GA},
  adsurl = {https://ui.adsabs.harvard.edu/abs/2009ApJ...699.1092H},
  url = {https://iopscience.iop.org/article/10.1088/0004-637X/699/2/1092}
}

@article{mowla2024a,
  author = {L. Mowla and K. Iyer and Y. Asada and G. Desprez and V. Y. Y. Tan and N. Martis and G. Sarrouh and V. Strait and R. Abraham and M. Brada{\v{c}} and G. Brammer and A. Muzzin and C. Pacifici and S. Ravindranath and M. Sawicki and C. Willott and V. {Estrada-Carpenter} and N. Jahan and G. Noirot and J. Matharu and G. Rihtar{\v{s}}i{\v{c}} and J. Zabl},
  title = "{The Firefly Sparkle: The Earliest Stages of the Assembly of A Milky Way-type Galaxy in a 600{\,}Myr Old Universe}",
  journal = {\nat},
  year = {2024},
  month = dec,
  volume = {636},
  number = {8042},
  pages = {332--336},
  doi = {10.1038/s41586-024-08293-0},
  archiveprefix = {arXiv},
  eprint = {2402.08696},
  primaryclass = {astro-ph.GA},
  adsurl = {https://ui.adsabs.harvard.edu/abs/2024Natur.636..332M},
  url = {https://www.nature.com/articles/s41586-024-08293-0}
}

@article{andersson2024a,
  author = {E. P. Andersson and M.-M. {Mac Low} and O. Agertz and F. Renaud and H. Li},
  title = "{Pre-supernova feedback sets the star cluster mass function to a power law and reduces the cluster formation efficiency}",
  journal = {\aap},
  year = {2024},
  month = jan,
  volume = {681},
  number = {},
  pages = {A28},
  doi = {10.1051/0004-6361/202347792},
  archiveprefix = {arXiv},
  eprint = {2308.12363},
  primaryclass = {astro-ph.GA},
  adsurl = {https://ui.adsabs.harvard.edu/abs/2024A&A...681A..28A},
  url = {https://www.aanda.org/articles/aa/full_html/2024/01/aa47792-23/aa47792-23.html}
}

@article{hoyer2026a,
  author = {N. Hoyer and S. Bonoli and N. Bastian and D. {Herrero Carri{\'{o}}n} and N. Neumayer and D. {Izquierdo-Villalba} and D. Spinoso and R. Yates and M. Polkas and M. C. Artale},
  title = "{Massive Star Clusters in the Semi-Analytical Galaxy Formation Model L-Galaxies 2020}",
  journal = {A\&A},
  year = {2026},
  month = may,
  volume = {709},
  number = {},
  pages = {A109},
  doi = {10.1051/0004-6361/202554325},
  archiveprefix = {arXiv},
  eprint = {2504.12079},
  primaryclass = {astro-ph.GA},
  adsurl = {https://ui.adsabs.harvard.edu/abs/2025arXiv250412079H},
  url = {https://www.aanda.org/articles/aa/full_html/2026/05/aa54325-25/aa54325-25.html}
}

@article{cote2004a,
  author = {P. C{\^{o}}t{\'{e}} and J. P. Blakeslee and L. Ferrarese and A. Jord{\'{a}}n and S. Mei and D. Merritt and M. Milosavljevi{\'{c}} and E. W. Peng and J. L. Tonry and M. J. West},
  title = "{The ACS Virgo Cluster Survey.\ I.\ Introduction to the Survey}",
  journal = {\apjs},
  year = {2004},
  month = jul,
  volume = {153},
  number = {1},
  pages = {223--242},
  doi = {10.1086/421490},
  archiveprefix = {arXiv},
  eprint = {0404138},
  primaryclass = {astro-ph.GA},
  adsurl = {https://ui.adsabs.harvard.edu/abs/2004ApJS..153..223C},
  url = {https://iopscience.iop.org/article/10.1086/421490}
}

@article{jordan2005a,
  author = {A. Jord{\'{a}}n and P. C{\^{o}}t{\'{e}} and J. P. Blakeslee and L. Ferrarese and D. E. {McLaughlin} and S. Mei and E. W. Peng and J. L. Tonry and D. Merritt and M. Milosavljevi{\'{c}} and C. L. Sarazin and G. R. Sivakoff and M. J. West},
  title = "{The ACS Virgo Cluster Survey.\ X.\ Half-Light Radii of Globular Clusters in Early-Type Galaxies: Environmental Dependencies and a Standard Ruler for Distance Estimation}",
  journal = {\apj},
  year = {2005},
  month = dec,
  volume = {634},
  number = {2},
  pages = {1002--1019},
  doi = {10.1086/497092},
  archiveprefix = {arXiv},
  eprint = {0508219},
  primaryclass = {astro-ph.GA},
  adsurl = {https://ui.adsabs.harvard.edu/abs/2005ApJ...634.1002J},
  url = {https://iopscience.iop.org/article/10.1086/497092}
}

@article{calura2025a,
  author = {F. Calura and R. Pascale and O. Agertz and E. Andersson and E. Lacchin and A. Lupi and M. Meneghetti and C. Nipoti and A. Ragagnin and J. Rosdahl and E. Vanzella and E. Vesperini and A. Zanella},
  title = "{SIEGE III.\ The formation of dense stellar clusters in sub-parsec resolution cosmological simulations with individual star feedback}",
  journal = {\aap},
  year = {2025},
  month = jun,
  volume = {698},
  number = {},
  pages = {A207},
  doi = {10.1051/0004-6361/202452876},
  archiveprefix = {arXiv},
  eprint = {2411.02502},
  primaryclass = {astro-ph.GA},
  adsurl = {https://ui.adsabs.harvard.edu/abs/2025A&A...698A.207C},
  url = {https://arxiv.org/abs/2411.02502}
}

@article{pascale2025a,
  author = {R. Pascale and F. Calura and E. Vesperini and J. Rosdahl and C. Nipoti and E. Giunchi and E. Lacchin and A. Lupi and M. Messa and M. Meneghetti and A. Ragagnin and E. Vanzella and A. Zanella},
  title = "{SIEGE: IV.\ Compact star clusters in cosmological simulations with a high star formation efficiency and subparsec resolution}",
  journal = {\aap},
  year = {2025},
  month = jun,
  volume = {699},
  number = {},
  pages = {A31},
  doi = {10.1051/0004-6361/202453252},
  archiveprefix = {arXiv},
  eprint = {2505.06346},
  primaryclass = {astro-ph.GA},
  adsurl = {https://ui.adsabs.harvard.edu/abs/2025A&A...699A..31P},
  url = {https://www.aanda.org/articles/aa/full_html/2025/07/aa53252-24/aa53252-24.html}
}

@article{chisholm2026a,
  author = {J. Chisholm and D. A. Berg and M. {Boylan-Kolchin} and A. {de Graaff} and L. J. Furtak and V. Kokorev and J. Matthee and J. B. Mu{\~{n}}oz and R. P. Naidu and A. A. C. Sander},
  title = "{Little Red Dots as Globular Clusters in Formation}",
  journal = {\apjl},
  year = {2026},
  month = jun,
  volume = {1004},
  number = {1},
  pages = {L4},
  doi = {10.3847/2041-8213/ae6dae},
  archiveprefix = {arXiv},
  eprint = {2602.15935},
  primaryclass = {astro-ph.GA},
  adsurl = {https://scixplorer.org/abs/2026ApJ..1004L...4C},
  url = {https://iopscience.iop.org/article/10.3847/2041-8213/ae6dae}
}

@article{claeyssens2026a,
  author = {A. Claeyssens and A. Adamo and V. Kokorev and L. Furtak and J. Richard and B. Beauchesne and M. {Dessauges-Zavadsky} and H. Atek and J. Chisholm and R. Endsley and S. Fujimoto and D. Korber and R. Pan and A. {Saldana-Lopez} and D. Schaerer},
  title = "{A first GLIMPSE into star cluster populations across cosmic time}",
  journal = {\aap},
  year = {2026},
  month = oct,
  volume = {714},
  number = {},
  pages = {A148},
  doi = {10.1051/0004-6361/202659135},
  archiveprefix = {arXiv},
  eprint = {2601.16281},
  primaryclass = {astro-ph.GA},
  adsurl = {https://scixplorer.org/abs/2026A%26A...714A.148C/abstract},
  url = {https://www.aanda.org/articles/aa/full_html/2026/10/aa59135-26/aa59135-26.html}
}

@article{fujimoto2025a,
  author = {S. Fujimoto and M. Ouchi and K. Kohno and F. Valentino and C. {Gim{\'{e}}nez-Artega} and G. B. Brammer and L. J. Furtak and M. Kohandel and M. Oguri and A. Pallottini and J. Richard and A. Zitrin and F. E. Bauer and M. {Boylan-Kolchin} and M. {Dessauges-Zavadsky} and E. Egami and S. L. Finkelstein and Z. Ma and I. Smail and D. Watson and T. A. Hutchison and J. R. Rigby and B. D. Welch and Y. Ao and L. D. Bradley and G. B. Caminha and K. I. Caputi and D. Espada and R. Endsley and Y. Fudamoto and J. {Gonz{\'{a}}lez-L{\'{o}}pez} and B. Hatsukade and A. M. Koekemoer and V. Kokorev and N. Laporte and M. Lee and G. E. Magdis and Y. Ono and F. Rizzo and T. Shibuya and K. Shimasaku and F. Sun and S. Toft and H. Umehata and T. Wang and H. Yajima},
  title = "{Primordial rotating disk composed of at least 15 dense star-forming clumps at cosmic dawn}",
  journal = {\natas},
  year = {2025},
  month = aug,
  volume = {9},
  number = {},
  pages = {1553--1567},
  doi = {10.1038/s41550-025-02592-w},
  archiveprefix = {arXiv},
  eprint = {2402.18543},
  primaryclass = {astro-ph.GA},
  adsurl = {https://ui.adsabs.harvard.edu/abs/2025NatAs...9.1553F},
  url = {https://arxiv.org/abs/2402.18543}
}

@article{nakane2026a,
  author = {M. Nakane and V. Kokorev and S. Fujimoto and M. Ouchi and D. J. McLeod and M. Golubchik and M. Oguri and A. Zitrin and C. Bondestam and C. T. Donnan and G. Brammer and S. L. Finkelstein and C. Willott and G. Rihtarsic and G. Desprez and A. Adamo and E. Vanzello and M. Brada{\v{c}} and M. Messa and H. Yanagisawa and F. Sun and H. C. Ferguson and R. A. Lucas and D. Coe and J. Richard and {Abdurro'uf} and H. B. Akins and J. F. V. Allingham and R. O. Amor{\'{i}}n and Y. Asada and H. Atek and R. Bezansin and L. D. Bradley and J. Chisholm and C. J. Conselice and P. Dayal and M. {Dessauges-Zavadsky} and J. M. Diego and A. L. Faisst and Q. Fei and B. L. Frye and Y. Fudamoto and L. J. Furtak and Y. Harijane and T. Y.-Y. Hsiao and Y. {Jim{\'{e}}nez-Teja} and J. S. Kartaltepe and T. Kiyota and A. M. Koekemoer and C. {del P.\ Lagos} and G. E. Magdis and A. K. Meena and L. Mowla and G. Noirot and P. A. Oesch and Y. Ono and R. Ortiz and R. Pan and C. Papovich and J. D. Pierel and M. Ricotti and L. Robbins and D. Schaerer and R. Schneider and T. Treu and F. Valentino and R. A. Windhorst and F. E. Bauer and V. Bromm and E. Egami and M. {Gonz{\'{a}}lez-Otero} and K. Kohno and I. Labbe and J. Matthee and M. Mun and R. P. Naidu and R. Triodi},
  title = "{VENUS: A Strngly Lense Clumpy Galaxy at \ensuremath{z \sim 11}-12 behind the Galaxy Cluster MACS{\,}J0257.1-2325}",
  journal = {\apj},
  year = {2026},
  month = oct,
  volume = {1010},
  number = {2},
  pages = {237},
  doi = {10.3847/1538-4357/ae8d09},
  archiveprefix = {arXiv},
  eprint = {2511.14483},
  primaryclass = {astro-ph.GA},
  adsurl = {https://scixplorer.org/abs/2026ApJ..1010..237N},
  url = {https://iopscience.iop.org/article/10.3847/1538-4357/ae8d09}
}

@article{foreman-mackey2013a,
  author = {D. {Foreman-Mackey} and D. W. Hogg and D. Lang and J. Goodman},
  title = "{emcee: The MCMC Hammer}",
  journal = {\pasp},
  year = {2013},
  month = mar,
  volume = {125},
  number = {925},
  pages = {306},
  doi = {10.1086/670067},
  archiveprefix = {arXiv},
  eprint = {1202.3665},
  primaryclass = {astro-ph.IM},
  adsurl = {https://ui.adsabs.harvard.edu/abs/2013PASP..125..306F},
  url = {https://iopscience.iop.org/article/10.1086/670067}
}

@article{foreman-mackey2019a,
  author = {D. {Foreman-Mackey} and W. Farr and M. Sinha and A. Archibald and D. Hogg and J. Sanders and J. Zuntz and P. Williams and A. Nelson and M. {de Val-Borro} and T. Erhardt and I. Pashchenko and O. Pla},
  title = "{emcee v3: A Pzthon ensemble toolkit for affine-invariant MCMC}",
  journal = {\joss},
  year = {2019},
  month = nov,
  volume = {4},
  number = {43},
  pages = {1864},
  doi = {10.21105/joss.01864},
  archiveprefix = {arXiv},
  eprint = {1911.07688},
  primaryclass = {astro-ph.IM},
  adsurl = {https://ui.adsabs.harvard.edu/abs/2019JOSS....4.1864F},
  url = {https://joss.theoj.org/papers/10.21105/joss.01864}
}

@article{moura2026a,
  author = {M. T. Moura and A. L. {Chies-Santos} and C. Furlanetto and Y. Chen and O. Y. Gnedin and M. A. Beasley and A. {Ferr{\'{e}}-Mateu} and L. Zhu and J. P. Caso},
  title = "{Tracing the relic nature of compact galaxies through their globular cluster systems}",
  journal = {\apj},
  year = {2026},
  month = may,
  volume = {1002},
  number = {2},
  pages = {119},
  doi = {10.3847/1538-4357/ae5b62},
  archiveprefix = {arXiv},
  eprint = {2604.02993},
  primaryclass = {astro-ph.GA},
  adsurl = {https://scixplorer.org/abs/2026ApJ..1002..119M},
  url = {https://iopscience.iop.org/article/10.3847/1538-4357/ae5b62}
}

@article{delavega2026a,
  author = {A. {\noopsort{Vega}}{de la Vega} and B. Mobasher and Z. Sattari and N. Chartab adn F. Manesh and N. Sharei},
  title = "{The Fraction of Clumpy Galaxies in JADES over \ensuremath{2 < z < 9}}",
  journal = {\apj},
  year = {2026},
  month = jul,
  volume = {1005},
  number = {2},
  pages = {169},
  doi = {10.3847/1538-4357/ae7b26},
  archiveprefix = {arXiv},
  eprint = {2508.14972},
  primaryclass = {astro-ph.GA},
  adsurl = {https://ui.adsabs.harvard.edu/abs/2026ApJ..1005..169D},
  url = {https://iopscience.iop.org/article/10.3847/1538-4357/ae7b26}
}

@article{sok2026a,
  author = {V. Sok and A. Muzzin and V. Y. Y. Tan and Y. Asada and M. Brada{\v{c}} and V. {Estrada-Carpenter} and K. Iyer and N. S. Martis and G. Noirot and G. T. E. Sarrouh and M. Sawicki and C. J. Willott and S. Withers and S. C. Berek and K. Myers},
  title = "{The Stellar Mass and Age Distributions of Star-Forming Clumps at \ensuremath{0.5 < z < 5} in JWST CANUCS: Implications for Clump Formation and Destruction}",
  journal = {\apj},
  year = {2026},
  month = aug,
  volume = {1006},
  number = {2},
  pages = {176},
  doi = {10.3847/1538-4357/ae80a5},
  archiveprefix = {arXiv},
  eprint = {2509.25363},
  primaryclass = {astro-ph.GA},
  adsurl = {https://scixplorer.org/abs/2026ApJ..1006..176S},
  url = {https://iopscience.iop.org/article/10.3847/1538-4357/ae80a5}
}

@article{adamo2023a,
  author = {A. Adamo and C. Usher and J. Peffer and A. Claeyssens},
  title = "{The ages and metallicites of the globular clusters in the Sparkler}",
  journal = {\mnras},
  year = {2023},
  month = oct,
  volume = {525},
  number = {1},
  pages = {L6--L10},
  doi = {10.1093/mnrasl/slad084},
  archiveprefix = {arXiv},
  eprint = {2306.11814},
  primaryclass = {astro-ph.GA},
  adsurl = {https://ui.adsabs.harvard.edu/abs/2023MNRAS.525L...6A},
  url = {https://academic.oup.com/mnrasl/article/525/1/L6/7205505}
}

@article{messa2025a,
  author = {M. Messa and E. Vanzella and F. Loiacono and P. Bergamini and M. Castellano and B. Sun and C. Willott and R. A. Windhorst and H. Yan and G. Angora and P. Rosati and A. Adamo and F. Annibali and A. Bolamperti and M. Brada{\v{c}} and L. D. Bradley and F. Calura and A. Claeyssens and A. Comastri and C. J. Conselice and J. C. J. {D'Silva} and M. Dickinson and B. L. Frye and C. Grillo and N. A. Grogin and C. Gruppioni and A. M. Koekemoer and M. Meneghetti and U. Me{\v{s}}tri{\'{c}} and R. Pascale and S. Ravindranath and M. Ricotti and J. Summers and A. Zanella},
  title = "{Anatomy of a \ensuremath{z = 6} Lyman-\ensuremath{\alpha} emitter down to parsec scales: Extreme UV slopes, metal-poor regions, and possibly leaking star clusters}",
  journal = {\aap},
  year = {2025},
  month = feb,
  volume = {694},
  number = {},
  pages = {A59},
  doi = {10.1051/0004-6361/202451695},
  archiveprefix = {arXiv},
  eprint = {2407.20331},
  primaryclass = {astro-ph.GA},
  adsurl = {https://ui.adsabs.harvard.edu/abs/2025A&A...694A..59M},
  url = {https://www.aanda.org/articles/aa/full_html/2025/02/aa51695-24/aa51695-24.html}
}

@article{vanzella2022b,
  author = {E. Vanzella and M. Castellano and P. Bergamini and T. Treu and A. Mercurio and C. Scarlata and P. Rosati and C. Grillo and A. Acebron and G. B. Caminha and M. Nonino and T. Nanayakkara and G. {Roberts-Borsani} and M. Bradac and X. Wang and G. Brammer and V. Strait and B. Vulcani and U. Me{\v{s}}tri{\'{c}} and M. Meneghetti and F. Calura and A. Henry and A. Zanella and M. Trenti and K. Boyett and T. Mirishita and A. Calabr{\'{o}} and K. Glazebrook and D. Marchesini and S. Birrer and L. Yang and T. Jones},
  title = "{Early Results from GLASS-JWST.\ VII.\ Evidence for Lensed, Gravitationally Bound Protoglobular Clusters at \ensuremath{z = 4} in the Hubble Frontier Field A2744}",
  journal = {\apjl},
  year = {2022},
  month = dec,
  volume = {940},
  number = {2},
  pages = {L53},
  doi = {10.3847/2041-8213/ac8c2d},
  archiveprefix = {arXiv},
  eprint = {2208.00520},
  primaryclass = {astro-ph.GA},
  adsurl = {https://ui.adsabs.harvard.edu/abs/2022ApJ...940L..53V},
  url = {https://iopscience.iop.org/article/10.3847/2041-8213/ac8c2d}
}

@article{mestric2022a,
  author = {U. Me{\v{s}}tri{\'{c}} and E. Vanzella and A. Zanella and M. Castellano and F. Calura and P. Rosati and P. Bergamini and A. Mercurio and M. Meneghetti and C. Grillo and G. B. Caminha and M. Nonino and E. Merlin and G. Cupani and E. Sani},
  title = "{Exploring the physical properties of lensed star-forming clumps at \ensuremath{2 \lesssim z \lesssim 6}}",
  journal = {\mnras},
  year = {2022},
  month = nov,
  volume = {516},
  number = {3},
  pages = {3532--3555},
  doi = {10.1093/mnras/stac2309},
  archiveprefix = {arXiv},
  eprint = {2202.09377},
  primaryclass = {astro-ph.GA},
  adsurl = {https://ui.adsabs.harvard.edu/abs/2022MNRAS.516.3532M},
  url = {https://academic.oup.com/mnras/article/516/3/3532/6671553}
}

@article{welch2023a,
  author = {B. Welch and D. Coe and A. Zitrin and J. M. Diego and R. Windhorst and N. Mandelker and E. Vanzella and S. Ravindranath and E. Zackrisson and M. Florian and L. Bradley and K. Sharon and M. Brada{\v{c}} and J. Rigby and B. Frye and S. Fujimoto},
  title = "{RELICS: Small-scale Star Formation in Lensed Galaxies at \ensuremath{z = 6-10}}",
  journal = {\apj},
  year = {2023},
  month = jan,
  volume = {943},
  number = {1},
  pages = {2},
  doi = {10.3847/1538-4357/aca8a8},
  archiveprefix = {arXiv},
  eprint = {2207.03532},
  primaryclass = {astro-ph.GA},
  adsurl = {https://ui.adsabs.harvard.edu/abs/2023ApJ...943....2W},
  url = {https://iopscience.iop.org/article/10.3847/1538-4357/aca8a8}
}

@article{vanzella2026a,
  author = {E. Vanzella and M. Messa and A. Adamo and F. Loiacono and M. Oguri and K. Sharon and L. D. Bradley and P. Bergamini and M. Meneghetti and A. Claeyssens and B. Welch and M. Breada{\v{c}} and A. Zanella and A. Bolamperti and F. Calura and T. Y. Y. Hsiao and E. Zackrisson and M. Ricotti and L. Christensen and J. M. Diego and F. E. Bauer and X. Xu and S. Fujimoto and C. Grillo and M. Lombardi and P. Rosati and T. Resseguier and A. Zitrin and A. Bik and J. Richard and {Abdurro'uf} and R. Bhatawdekar and D. Coe and B. Frye and A. K. Inoue and Y. {Jimenez-Teja} and C. Norman J. R. Rigby and M. Trenti and T. Hashimoto},
  title = "{The \ensuremath{z = 9.625} Cosmic Gems galaxy was a compact ``blue monster'' propelled by massive star clusters}",
  journal = {\aap},
  year = {2026},
  month = jan,
  volume = {705},
  number = {},
  pages = {A171},
  doi = {10.1051/0004-6361/202556570},
  archiveprefix = {arXiv},
  eprint = {2507.18699},
  primaryclass = {astro-ph.GA},
  adsurl = {https://ui.adsabs.harvard.edu/abs/2026A&A...705A.171V},
  url = {https://www.aanda.org/articles/aa/full_html/2026/01/aa56570-25/aa56570-25.html}
}

@article{bradac2025a,
  author = {M. Brada{\v{c}} and J. Jude{\v{z}} and C. Willott and G. Rihtar{\v{s}}ic and N. S. Martis and A. Harshan and G. Felicioni and Y. Asada and G. Desprez and D. Clowe and A. H. Gonzalez and C. Jones and B. C. Lemaux and M. Markevitch and V. Markov and L. Mowla and G. Noirot and A. H. G. Peter and A. Robertson and G. T. E. Sarrouh and M. Sawicki and T. Schrabback and R. Tripodi},
  title = "{Star Formation under a Cosmic Microscope: Highly Magnified \ensuremath{z=11} Galaxy behind the Bullet Cluster}",
  journal = {\apjl},
  year = {2025},
  month = dec,
  volume = {995},
  number = {2},
  pages = {L74},
  doi = {10.3847/2041-8213/ae27d2},
  archiveprefix = {arXiv},
  eprint = {2509.20446},
  primaryclass = {astro-ph.GA},
  adsurl = {https://ui.adsabs.harvard.edu/abs/2025ApJ...995L..74B},
  url = {https://iopscience.iop.org/article/10.3847/2041-8213/ae27d2}
}

@article{georgiev2010a,
  author = {I. Y. Georgiev and T. H. Puzia and P. Goudfrooij and M. Hilker},
  title = "{Globular cluster systems in nearby dwarf galaxies - III.\ Formation efficiencies of old globular clusters}",
  journal = {\mnras},
  year = {2010},
  month = aug,
  volume = {406},
  number = {3},
  pages = {1967--1984},
  doi = {10.1111/j.1365-2966.2010.16802.x},
  archiveprefix = {arXiv},
  eprint = {1004.2039},
  primaryclass = {astro-ph.CO},
  adsurl = {https://ui.adsabs.harvard.edu/abs/2010MNRAS.406.1967G},
  url = {https://academic.oup.com/mnras/article/406/3/1967/978426}
}

@article{dessauges-zavadsky2018a,
  author = {M. {Dessauges-Zavadsky} and A. Adamo},
  title = "{First constraints on the stellar mass function of star-forming clumps at the peak of cosmic star formation}",
  journal = {\mnras},
  year = {2018},
  month = sep,
  volume = {479},
  number = {1},
  pages = {L118-L122},
  doi = {10.1093/mnrasl/sly112},
  archiveprefix = {arXiv},
  eprint = {1806.07922},
  primaryclass = {astro-ph.GA},
  adsurl = {https://ui.adsabs.harvard.edu/abs/2018MNRAS.479L.118D},
  url = {https://academic.oup.com/mnrasl/article/479/1/L118/5040241}
}

@article{mok2020a,
  author = {A. Mok and R. Chandar and S. M. Fall},
  title = "{Mass Functions of Giant Molecular Clouds and Young Star Clusters in Six Nearby Galaxies}",
  journal = {\apj},
  year = {2020},
  month = apr,
  volume = {893},
  number = {2},
  pages = {135},
  doi = {10.3847/1538-4357/ab7a14},
  archiveprefix = {arXiv},
  eprint = {2004.02698},
  primaryclass = {astro-ph.GA},
  adsurl = {https://ui.adsabs.harvard.edu/abs/2020ApJ...893..135M},
  url = {https://iopscience.iop.org/article/10.3847/1538-4357/ab7a14}
}

@article{abdurrouf2026a,
  author = {{Abdurro'uf} and D. Coe and T. Resseguier and C. Murphy and X. Xu and A. Adamo and N. Roy and A. Henry and V. Kokorev and G. Brammer and S. Fujimoto and H. C. Ferguson and A. Pagul and R. A. Windhorst and T. Heckman and J. M. Diego and H. B. Akins and J. Allingham and R. O. Amor{\'{i}}n and D. A. Berg and M. Brada{\v{c}} and L. D. Bradley and W. Chen and J. Chisholm and C. J. Conselice and P. Dayal and M. {Dessauges-Zavadsky} and A. L. Faisst and S. L. Finkelstein and Y. Fudamoto and L. J. Furtak and Y. Harikane and T. Y.-Y. Hsiao and Y. {Jimenez-Teja} and A. M. Koekemoer and R. L. Larson and R. A. Lucas and M. Messa and L. Mowla and M. Nakane and G. Noirot and R. Pan and M. Pascale and J. Richard and M. Ricotti and L. Robbins and D. Schaerer and F. Sun and E. Vanzella and B. Welch and C. Willott and A. Zitrin},
  title = "{Spatially Resolved Physical Properties of Young Star Clusters and Star-forming Clumps in the Brightest \ensuremath{z > 6} Galaxy, the Strongly Lensed Cosmic Spear at \ensuremath{z = 6.2}}",
  journal = {\apj},
  year = {2026},
  month = nov,
  volume = {1011},
  number = {2},
  pages = {167},
  doi = {10.3847/1538-4357/aeab99},
  archiveprefix = {arXiv},
  eprint = {2512.08054},
  primaryclass = {astro-ph.GA},
  adsurl = {https://scixplorer.org/abs/2026ApJ..1011..167A/abstract},
  url = {https://iopscience.iop.org/article/10.3847/1538-4357/aeab99}
}

@article{fukushima2021a,
  author = {H. Fukushima and H. Yajima},
  title = "{Radiation hydrodynamics simulations of massive star cluster formation in giant molecular clouds}",
  journal = {\mnras},
  year = {2021},
  month = oct,
  volume = {506},
  number = {4},
  pages = {5512--5539},
  doi = {10.1093/mnras/stab2099},
  archiveprefix = {arXiv},
  eprint = {2104.10892},
  primaryclass = {astro-ph.GA},
  adsurl = {https://ui.adsabs.harvard.edu/abs/2021MNRAS.506.5512F},
  url = {https://academic.oup.com/mnras/article/506/4/5512/6325559}
}

@article{bonnell2011a,
  author = {I. A. Bonnell and R. J. Smith and P. C. Clark and M. R. Bate},
  title = "{The efficiency of star formation in clustered and distributed regions}",
  journal = {\mnras},
  year = {2011},
  month = feb,
  volume = {410},
  number = {4},
  pages = {2339--2346},
  doi = {10.1111/j.1365-2966.2010.17603.x},
  archiveprefix = {arXiv},
  eprint = {1009.1152},
  primaryclass = {astro-ph.GA},
  adsurl = {https://ui.adsabs.harvard.edu/abs/2011MNRAS.410.2339B},
  url = {https://academic.oup.com/mnras/article/410/4/2339/1005973}
}

@article{gimenez-arteaga2024a,
  author = {C. {Gim{\'{e}}nez-Arteaga} and S. Fujimoto and F. Valentino and G. B. Brammer and C. A. Mason and F. Rizzo and V. Rusakov and L. Colina and G. {Prieto-Lyon} and P. A. Oesch and D. Espada and K. E. Heintz and K. K. Knudsen and M. {Dessauges-Zavadsky} and N. Laporte and M. Lee and G. E. Magdis and Y. Ono and Y. Ao and M. Ouchi and K. Kohno and A. M. Koekemoer},
  title = "{Outshining in the spatially resolved analysis of a strongly lensed galaxy at \ensuremath{z = 6.072} with JWST NIRCam}",
  journal = {\aap},
  year = {2024},
  month = jun,
  volume = {686},
  number = {},
  pages = {A63},
  doi = {10.1051/0004-6361/202349135},
  archiveprefix = {arXiv},
  eprint = {2402.17875},
  primaryclass = {astro-ph.GA},
  adsurl = {https://ui.adsabs.harvard.edu/abs/2024A&A...686A..63G},
  url = {https://www.aanda.org/articles/aa/full_html/2024/06/aa49135-23/aa49135-23.html}
}

@article{vanzella2022a,
  author = {E. Vanzella and M. Castellano and P. Bergamini and M. Meneghetti and A. Zanella and F. Calura and G. B. Caminha and P. Rosati and G. Cupani and U. Me{\v{s}}tri{\'{c}} and G. Brammer and P. Tozzi and A. Mercurio and C. Grillo and E. Sani and S. Cristiani and M. Nonino and E. Merlin and G. V. Pignataro},
  title = "{High star cluster formation efficiency in the strongly lensed Sunburst Lyman-continuum galaxy at \ensuremath{z = 2.37}}",
  journal = {\aap},
  year = {2022},
  month = mar,
  volume = {659},
  number = {},
  pages = {A2},
  doi = {10.1051/0004-6361/202141590},
  archiveprefix = {arXiv},
  eprint = {2106.10280},
  primaryclass = {astro-ph.GA},
  adsurl = {https://ui.adsabs.harvard.edu/abs/2022A&A...659A...2V},
  url = {https://www.aanda.org/articles/aa/full_html/2022/03/aa41590-21/aa41590-21.html}
}

@article{rivera-thorsen2019a,
  author = {T. {Rivera-Thorsen} and T. Emil and H. Dahle and J. Chisholm and M. K. Florian and M. Gronke and J. R. Rigby and M. D. Gladders and G. Mahler and K. Sharon and M. Bayliss},
  title = "{Gravitational lensing reveals ionizing ultraviolet photons escaping from a distant galaxy}",
  journal = {Science},
  year = {2019},
  month = nov,
  volume = {366},
  number = {6466},
  pages = {738--741},
  doi = {10.1126/science.aaw0978},
  archiveprefix = {arXiv},
  eprint = {1904.08186},
  primaryclass = {astro-ph.GA},
  adsurl = {https://ui.adsabs.harvard.edu/abs/2019Sci...366..738R},
  url = {https://www.science.org/doi/10.1126/science.aaw0978}
}

@article{williams2025a,
  author = {C. E. Williams and S. Noaz and W. Lake and B. Burkhart and F. Marinacci and M. Vogelsberger and N. Yoshida and S. H. Menon and A. Chen and A. Adamo},
  title = "{\ensuremath{\Lambda}CDM Star Clusters at Cosmic Dawn: Stellar Densities, Environment, and Equilibrium}",
  journal = {\apj},
  year = {2025},
  month = sep,
  volume = {990},
  number = {2},
  pages = {135},
  doi = {10.3847/1538-4357/adf19d},
  archiveprefix = {arXiv},
  eprint = {2502.17561},
  primaryclass = {astro-ph.GA},
  adsurl = {https://ui.adsabs.harvard.edu/abs/2025ApJ...990..135W},
  url = {https://iopscience.iop.org/article/10.3847/1538-4357/adf19d}
}

@article{mayer2025a,
  author = {L. Mayer and F. {van Donkelaar} and M. Messa and P. R. Capelo and A. Adamo},
  title = "{In Situ Formation of Star Clusters at \ensuremath{z > 7} via Galactic Disk Fragmentation: Shedding Light on Ultracompact Clusters and Overmassive Black Holes Seen by JWST}",
  journal = {\apjl},
  year = {2025},
  month = mar,
  volume = {981},
  number = {2},
  pages = {L28},
  doi = {10.3847/2041-8213/adadfe},
  archiveprefix = {arXiv},
  eprint = {2411.00670},
  primaryclass = {astro-ph.GA},
  adsurl = {https://ui.adsabs.harvard.edu/abs/2025ApJ...981L..28M},
  url = {https://iopscience.iop.org/article/10.3847/2041-8213/adadfe}
}

@article{fujii2015a,
  author = {M. S. Fujii and S. {Portegies-Zwart}},
  title = "{The initial mass function of star clusters that form in turbulent molecular clouds}",
  journal = {\mnras},
  year = {2015},
  month = may,
  volume = {449},
  number = {1},
  pages = {726--740},
  doi = {10.1093/mnras/stv293},
  archiveprefix = {arXiv},
  eprint = {1309.1223},
  primaryclass = {astro-ph.GA},
  adsurl = {https://ui.adsabs.harvard.edu/abs/2015MNRAS.449..726F},
  url = {https://academic.oup.com/mnras/article/449/1/726/1315493}
}

@article{adamo2020b,
  author = {A. Adamo and K. Hollyhead and M. Messa and J. E. Ryon and V. Bajaj and A. Runnholm and S. Aalto and D. Calzetti and J. S. Gallagher and M. J. Hayes and J. M. D. Kruijssen and S. K{\"{o}}nig and S. S. Larsen and J. Melinder and E. Sabbi and L. J. Smith and G. {\"{O}}stlin},
  title = "{Star cluster formation in the most extreme environments: insights from the HiPEEC survey}",
  journal = {\mnras},
  year = {2020},
  month = dec,
  volume = {499},
  number = {3},
  pages = {3267--3294},
  doi = {10.1093/mnras/staa2380},
  archiveprefix = {arXiv},
  eprint = {2008.12794},
  primaryclass = {astro-ph.GA},
  adsurl = {https://ui.adsabs.harvard.edu/abs/2020MNRAS.499.3267A},
  url = {https://academic.oup.com/mnras/article/499/3/3267/5900984}
}

@article{elmegreen2006e,
  author = {B. G. Elmegreen},
  title = "{On the Similarity between Cluster and Galactic Stellar Initial Mass Functions}",
  journal = {\apj},
  year = {2006},
  month = sep,
  volume = {648},
  number = {1},
  pages = {572--579},
  doi = {10.1086/505785},
  archiveprefix = {arXiv},
  eprint = {0605520},
  primaryclass = {astro-ph},
  adsurl = {https://ui.adsabs.harvard.edu/abs/2006ApJ...648..572E},
  url = {https://iopscience.iop.org/article/10.1086/505785}
}

@article{vansevicius2009a,
  author = {V. Vansevi{\v{c}}ius and K. Kodaira and D. narbutis and R. Stonkut{\.{e}} and A. Brid{\'{z}}ius and V. Deveikus and D. Semionov},
  title = "{Compact Star Clusters in the M31 Disk}",
  journal = {\apj},
  year = {2009},
  month = oct,
  volume = {703},
  number = {2},
  pages = {1872--1883},
  doi = {10.1088/0004-637X/703/2/1872},
  archiveprefix = {arXiv},
  eprint = {0909.1912},
  primaryclass = {astro-ph},
  adsurl = {https://ui.adsabs.harvard.edu/abs/2009ApJ...703.1872V},
  url = {https://iopscience.iop.org/article/10.1088/0004-637X/703/2/1872}
}

@article{pei2024a,
  author = {W. Pei and Q. Guo and S. Shao and Y. He and Q. Gu},
  title = "{Effectiveness of halo and galaxy properties in reducing the scatter in the stellar-to-halo mass relation}",
  journal = {\mnras},
  year = {2024},
  month = jun,
  volume = {531},
  number = {2},
  pages = {2262--2284},
  doi = {10.1093/mnras/stae1319},
  archiveprefix = {arXiv},
  eprint = {2405.15191},
  primaryclass = {astro-ph.GA},
  adsurl = {https://ui.adsabs.harvard.edu/abs/2024MNRAS.531.2262P},
  url = {https://academic.oup.com/mnras/article/531/2/2262/7680595}
}

@article{behroozi2013d,
  author = {P. S. Behroozi and R. H. Wechsler and C. Conroy},
  title = "{The Average Star Formation Histories of Galaxies in Dark Matter Halos from \ensuremath{z = 0}-\ensuremath{8}}",
  journal = {\apj},
  year = {2013},
  month = jun,
  volume = {770},
  number = {1},
  pages = {7},
  doi = {10.1088/0004-637X/770/1/57},
  archiveprefix = {arXiv},
  eprint = {1207.6105},
  primaryclass = {astro-ph.CO},
  adsurl = {https://ui.adsabs.harvard.edu/abs/2013ApJ...770...57B},
  url = {https://iopscience.iop.org/article/10.1088/0004-637X/770/1/57}
}

@article{reddick2013a,
  author = {R. M. Reddick and R. H. Wechsler and J. L. Tinker and P. S. Behroozi},
  title = "{The Connection between Galaxies and Dark Matter Structures in the Local Universe}",
  journal = {\apj},
  year = {2013},
  month = jul,
  volume = {771},
  number = {1},
  pages = {30},
  doi = {10.1088/0004-637X/771/1/30},
  archiveprefix = {arXiv},
  eprint = {1207.2160},
  primaryclass = {astro-ph.CO},
  adsurl = {https://ui.adsabs.harvard.edu/abs/2013ApJ...771...30R},
  url = {https://iopscience.iop.org/article/10.1088/0004-637X/771/1/30}
}

@article{behroozi2010a,
  author = {P. S. Behroozi and C. Conroy and R. H. Wechsler},
  title = "{A Comprehensive Analysis of Uncertainties Affecting the Stellar Mass-Halo Mass Relation for \ensuremath{0 < z < 4}}",
  journal = {\apj},
  year = {2010},
  month = jul,
  volume = {717},
  number = {1},
  pages = {379--403},
  doi = {10.1088/0004-637X/717/1/379},
  archiveprefix = {arXiv},
  eprint = {1001.0015},
  primaryclass = {astro-ph.CO},
  adsurl = {https://ui.adsabs.harvard.edu/abs/2010ApJ...717..379B},
  url = {https://iopscience.iop.org/article/10.1088/0004-637X/717/1/379}
}

@article{volonteri2010b,
  author = {M. Volonteri},
  title = "{Formation of supermassive black holes}",
  journal = {\aapr},
  year = {2010},
  month = jul,
  volume = {18},
  number = {3},
  pages = {279--315},
  doi = {10.1007/s00159-010-0029-x},
  archiveprefix = {arXiv},
  eprint = {1003.4404},
  primaryclass = {astro-ph.CO},
  adsurl = {https://ui.adsabs.harvard.edu/abs/2010A&ARv..18..279V},
  url = {https://link.springer.com/article/10.1007/s00159-010-0029-x}
}

@article{fujii2013a,
  author = {M. S. Fujii and S. {Portegies Zwart}},
  title = "{The growth of massive stars via stellar collisions in ensemble star clusters}",
  journal = {\mnras},
  year = {2013},
  month = apr,
  volume = {430},
  number = {2},
  pages = {1018--1029},
  doi = {10.1093/mnras/sts673},
  archiveprefix = {arXiv},
  eprint = {1210.3732},
  primaryclass = {astro-ph.GA},
  adsurl = {https://ui.adsabs.harvard.edu/abs/2013MNRAS.430.1018F},
  url = {https://academic.oup.com/mnras/article/430/2/1018/2891971}
}

@article{senchyna2024a,
  author = {P. Senchyna and A. Plat and D. P. Stark and G. C. Rudie and D. Berg and S. Charlot and B. L. James and M. Mingozzi},
  title = "{GN-z11 in Context: Possible Signatures of Globular Cluster Precursors at Redshift 10}",
  journal = {\apj},
  year = {2024},
  month = may,
  volume = {966},
  number = {1},
  pages = {92},
  doi = {10.3847/1538-4357/ad235e},
  archiveprefix = {arXiv},
  eprint = {2303.04179},
  primaryclass = {astro-ph.GA},
  adsurl = {https://ui.adsabs.harvard.edu/abs/2024ApJ...966...92S},
  url = {https://iopscience.iop.org/article/10.3847/1538-4357/ad235e}
}

@article{cataldi2026a,
  author = {E. Cataldi and F. Belfiore and M. Curti and B. Moreschini and A. Marconi and R. Maiolino and A. Feltre and M. Ginolfi and F. Mannucci and G. Cresci and X. Hi and A. Amiri and M. Arnaboldi and E. Bertolda and C. Bracci and M. Ceci and A. Chakraborty and F. Cullen and Q. {D'Amato} and C. Kobayashi and I. Lamperti and C. Marconcini and M. Scialpi and L. Ulivi and M. V. Zanchettin},
  title = "{Tracing nitrogen enrichment across cosmic time with JWST}",
  journal = {\aap},
  year = {2026},
  month = may,
  volume = {709},
  number = {},
  pages = {A199},
  doi = {10.1051/0004-6361/202558415},
  archiveprefix = {arXiv},
  eprint = {2512.07955},
  primaryclass = {astro-ph.GA},
  adsurl = {https://ui.adsabs.harvard.edu/abs/2026A&A...709A.199C},
  url = {https://www.aanda.org/articles/aa/full_html/2026/05/aa58415-25/aa58415-25.html}
}

@article{tang2026a,
  author = {J. Tang and K. Grasha and M. R. Krumholz and T. R{\'{o}}{\.{z}}a{\'{n}}ski},
  title = "{The Environmental Dependence of Star Cluster Demographics}",
  journal = {\arxiv},
  year = {2026},
  month = aug,
  volume = {},
  number = {},
  pages = {arXiv:2608.09439},
  doi = {10.48550/arXiv.2608.09439},
  archiveprefix = {arXiv},
  eprint = {2608.09439},
  primaryclass = {astro-ph.GA},
  adsurl = {https://scixplorer.org/abs/2026arXiv260809439T},
  url = {https://arxiv.org/abs/2608.09439},
}

@article{wainer2022a,
  author = {T. M. Wainer and L. C. Johnson and A. C. Seth and E. E. Torresvillanueva and J. J. Dalcanton and M. J. Durbin and A. Dolphin and D. R. Weisz and B. F. Williams},
  title = "{The Panchromatic Hubble Andromeda Treasury: Triangulum Extended Region (PHATTER).\ III.\ The Mass Function of Young Stellar Clusters in M33}",
  journal = {\apj},
  year = {2022},
  month = mar,
  volume = {928},
  number = {1},
  pages = {15},
  doi = {10.3847/1538-4357/ac51cf},
  archiveprefix = {arXiv},
  eprint = {2201.04161},
  primaryclass = {astro-ph.GA},
  adsurl = {https://ui.adsabs.harvard.edu/abs/2022ApJ...928...15W},
  url = {https://iopscience.iop.org/article/10.3847/1538-4357/ac51cf},
}

@article{legrand2019a,
  author = {L. Legrand and H. J. {McCracken} and I. Davidzon and O. Olbert and J. Coupon and N. Aghanim and M. Douspis and P. L. Capak and O. {Le F{\'{e}}vre} and B. {Milvang-Jensen}},
  title = "{The COSMOS-UltraVISTA stellar-to-halo mass relationship: new insights on galaxy formation efficiency out to \ensuremath{z \sim 5}}",
  journal = {\mnras},
  year = {2019},
  month = jul,
  volume = {486},
  number = {4},
  pages = {5468--5481},
  doi = {10.1093/mnras/stz1198},
  archiveprefix = {arXiv},
  eprint = {1810.10557},
  primaryclass = {astro-ph.GA},
  adsurl = {https://ui.adsabs.harvard.edu/abs/2019MNRAS.486.5468L},
  url = {https://academic.oup.com/mnras/article/486/4/5468/5484890},
}

@article{shuntov2025a,
  author = {M. Shuntov and O. Ilbert and S. Toft and R. C. {Arango-Toro} and H. B. Akins and C. M. Casey and M. Franco and S. Harish and J. S. Kartaltepe and A. M. Koekemoer and H. J. {McCracken} and L. Paquereau and C. Laigle and M. Bethermin and Y. Dubois and N. E. Drakos and A. Faisst and G. Gozaliasl and S. Gillman and C. C. Hayward and M. Hirschmann and M. {Huertas-Company} and C. K. Jespersen and S. Jin and V. Kokorev and E. Lambrides and D. {Le Borgne} and D. Liu and G. Magdis and R. Massey and C. J. R. {McPartland} and W. Mercier and J. E. {McCleary} and J. {McKinney} and P. A. Oesch and A. Renzini and J. D. Rhodes and R. M. Rich and B. E. Robertson and D. Sanders and M. Trebitsch and L. Tresse and F. Valentino and A. P. Vijayan and J. R. Weaver and A. Weibel and S. M. Wilkins and L. Yang},
  title = "{COSMOS-Web: Stellar mass assembly in relation to dark matter halos across \ensuremath{0.2 < z < 12} of cosmic history}",
  journal = {\aap},
  year = {2025},
  month = mar,
  volume = {695},
  number = {},
  pages = {A20},
  doi = {10.1051/0004-6361/202452570},
  archiveprefix = {arXiv},
  eprint = {2410.08290},
  primaryclass = {astro-ph.GA},
  adsurl = {https://ui.adsabs.harvard.edu/abs/2025A&A...695A..20S},
  url = {https://www.aanda.org/articles/aa/full_html/2025/03/aa52570-24/aa52570-24.html},
}

@article{parmentier2012a,
  author = {G. Parmentier and H. Baumgardt},
  title = "{The mass function and dynamical mass of young star clusters: why their initial crossing-time matters crucially}",
  journal = {\mnras},
  year = {2012},
  month = dec,
  volume = {427},
  number = {3},
  pages = {1940--1952},
  doi = {10.1111/j.1365-2966.2012.22004.x},
  archiveprefix = {arXiv},
  eprint = {1209.0766},
  primaryclass = {astro-ph.GA},
  adsurl = {https://ui.adsabs.harvard.edu/abs/2012MNRAS.427.1940P},
  url = {https://academic.oup.com/mnras/article/427/3/1940/1095317},
}

@article{guszejnov2018b,
  author = {D. Guszejnov and P. F. Hopkins and M. Y. Grudi{\'{c}}},
  title = "{Universal scaling relations in scale-free structure formation}",
  journal = {\mnras},
  year = {2018},
  month = jul,
  volume = {477},
  number = {4},
  pages = {5139--5149},
  doi = {10.1093/mnras/sty920},
  archiveprefix = {arXiv},
  eprint = {1707.05799},
  primaryclass = {astro-ph.GA},
  adsurl = {https://ui.adsabs.harvard.edu/abs/2018MNRAS.477.5139G},
  url = {https://academic.oup.com/mnras/article/477/4/5139/4970780},
}

@article{vandonkelaar2026a,
  author = {F. {\noopsort{Donkelaar}}{van Donkelaar} and L. Mayer and P. R. Capelo and D. Sijacki and A. Adamo},
  title = "{Cosmic wallflowers: the circumgalactic origins of isolated ultra-compact star clusters at \ensuremath{z > 7}}",
  journal = {\mnras},
  year = {2026},
  month = jun,
  volume = {548},
  number = {4},
  pages = {stag792},
  doi = {10.1093/mnras/stag792},
  archiveprefix = {arXiv},
  eprint = {2601.05333},
  primaryclass = {astro-ph.GA},
  adsurl = {https://ui.adsabs.harvard.edu/abs/2026MNRAS.548ag792V},
  url = {https://academic.oup.com/mnras/article/548/4/stag792/8665139}
}

@article{pflamm-altenburg2013a,
  author = {J. {Pflamm-Altenburg} and R. A. {Gonz{\'{a}}lez-L{\'{o}}pezlira} and P. Kroupa},
  title = "{The galactocentric radius dependent upper mass limit of young star clusters: stochastic star formation ruled out}",
  journal = {\mnras},
  year = {2013},
  month = nov,
  volume = {435},
  number = {3},
  pages = {2604--2609},
  doi = {10.1093/mnras/stt1474},
  archiveprefix = {arXiv},
  eprint = {1310.0012},
  primaryclass = {astro-ph.GA},
  adsurl = {https://ui.adsabs.harvard.edu/abs/2013MNRAS.435.2604P},
  url = {https://academic.oup.com/mnras/article/435/3/2604/1031752}
}

@article{randriamanakoto2019a,
  author = {Z. Randriamanakoto and P. V{\"{a}}is{\"{a}}nen and S. D. Ryder and P. Ranaivomanana},
  title = "{Young massive clusters in the interacting LIRG Arp{\,}299: evidence for the dependence of star cluster formation and evolution on environment}",
  journal = {\mnras},
  year = {2019},
  month = jan,
  volume = {482},
  number = {2},
  pages = {2530--2554},
  doi = {10.1093/mnras/sty2837},
  archiveprefix = {arXiv},
  eprint = {1810.09897},
  primaryclass = {astro-ph.GA},
  adsurl = {https://ui.adsabs.harvard.edu/abs/2019MNRAS.482.2530R},
  url = {https://academic.oup.com/mnras/article/482/2/2530/5142322}
}

@article{lieberz2017a,
  author = {P. Lieberz and P. Kroupa},
  title = "{On the origin of the Schechter-like mass function of young star clusters in disc galaxies}",
  journal = {\mnras},
  year = {2017},
  month = mar,
  volume = {465},
  number = {4},
  pages = {3775--3783},
  doi = {10.1093/mnras/stw2953},
  archiveprefix = {arXiv},
  eprint = {1611.07990},
  primaryclass = {astro-ph.GA},
  adsurl = {https://ui.adsabs.harvard.edu/abs/2017MNRAS.465.3775L},
  url = {https://academic.oup.com/mnras/article/465/4/3775/2544361},
}

@article{de-grijs2003d,
  author = {R. {\noopsort{Grijs}}{de Grijs} and P. Anders and N. Bastian and R. Lynds and H. J. G. L. M. Lamers and E. J. {O'Neil}},
  title = "{Star cluster formation and evolution in nearby starburst galaxies - II.\ Initial conditions}",
  journal = {\mnras},
  year = {2003},
  month = aug,
  volume = {343},
  number = {4},
  pages = {1285--1300},
  doi = {10.1046/j.1365-8711.2003.06777.x},
  archiveprefix = {arXiv},
  eprint = {0305184},
  primaryclass = {astro-ph},
  adsurl = {https://ui.adsabs.harvard.edu/abs/2003MNRAS.343.1285D},
  url = {https://academic.oup.com/mnras/article/343/4/1285/1068213},
}

@article{longmore2012a,
  author = {S. N. Longmore and J. Rathborne and N. Bastian and J. Alves and J. Ascenso and J. Bally and L. Testi and A. Longmore and C. Battersby and E. Bressert and C. Purcell and A. Walsh and J. Jackson and J. Foster and S. Molinari and S. Meingast and A. Amorim and J. Lima and R. Marques and A. Moitinho and J. Pinhao and J. Rebordao and F. D. Santos},
  title = "{G0.253+0.016: A Molecular Cloud Progenitor of an Arches-like Cluster}",
  journal = {\apj},
  year = {2012},
  month = feb,
  volume = {746},
  number = {2},
  pages = {117},
  doi = {10.1088/0004-637X/746/2/117},
  archiveprefix = {arXiv},
  eprint = {1111.3199},
  primaryclass = {astro-ph},
  adsurl = {https://ui.adsabs.harvard.edu/abs/2012ApJ...746..117L},
  url = {https://iopscience.iop.org/article/10.1088/0004-637X/746/2/117},
}

@article{livermore2015a,
  author = {R. C. Livermore and T. A. Jones and J. Richard and R. G. Bower and A. M. Swinbank and T.-T. Yuan and A. C. Edge and R. S. Ellis and L. J. Kewley and I. Smail and K. E. K. Coppin and H. Ebeling},
  title = "{Resolved spectroscopy of gravitationally lensed galaxies: global dynamics and star-forming clumps on {\ensuremath{\sim}100} pc scales at \ensuremath{1 < z < 4}}",
  journal = {\mnras},
  year = {2015},
  month = jun,
  volume = {450},
  number = {2},
  pages = {1812--1835},
  doi = {10.1093/mnras/stv686},
  archiveprefix = {arXiv},
  eprint = {1503.07873},
  primaryclass = {astro-ph.GA},
  adsurl = {https://ui.adsabs.harvard.edu/abs/2015MNRAS.450.1812L},
  url = {https://academic.oup.com/mnras/article/450/2/1812/982124},
}

@article{sike2026a,
  author = {B. Sike and M. Ruszkowski and O. Y. Gnedin and Y. Chen and M. Weber and T. Thomas and C. Pfrommer},
  title = "{Resolving Star Cluster Formation in Galaxy Simulations with Cosmic Ray Feedback}",
  journal = {\apj},
  year = {2026},
  month = jun,
  volume = {1004},
  number = {2},
  pages = {236},
  doi = {10.3847/1538-4357/ae70ff},
  archiveprefix = {arXiv},
  eprint = {2510.06134},
  primaryclass = {astro-ph.GA},
  adsurl = {https://ui.adsabs.harvard.edu/abs/2026ApJ..1004..236S},
  url = {https://iopscience.iop.org/article/10.3847/1538-4357/ae70ff},
}

% APPENDIX
\appendix
\clearpage

\section{Convergence tests}
\label{sec:convergence_tests}

Here we compare the annuli parameters of \Cref{fig:annuli_disc_properties_regions,fig:annuli_cluster_formation_regions}, which are relevant for star cluster formation, when running the model on tree-files from the Millennium ({\msi}) and Millennium-II ({\msii}) simulations.
The latter has five-times better mass- and spatial resolution, making it suitable for the study of star clusters in the dwarf galaxies.
We focus on a galaxy stellar mass range $\num{e9} \leq M_{\star} \,/\, \unit{\Msun} < \num{e10}$ whose respective halo masses are well resolved in both simulations.

\Cref{fig:annuli_comparison} shows an overall decent agreement between the two simulations.
The greatest disagreement occurs for the cold gas mass in the outer regions of galaxies (at distances between approximately \num{1} and \qty{4}{\kilo\pc}), which directly translates into differences in e.g.\ the bound fraction of star formation or the total mass in star clusters.
These systematic differences are, however, smaller than the statistical ones on the galaxy samples of each simulation in this galaxy mass range (\textit{c.f.} \Cref{fig:annuli_disc_properties_regions}).
We, therefore, conclude that both simulation yield comparable results.
\begin{figure*}
  \centering
  \includegraphics[width=\textwidth]{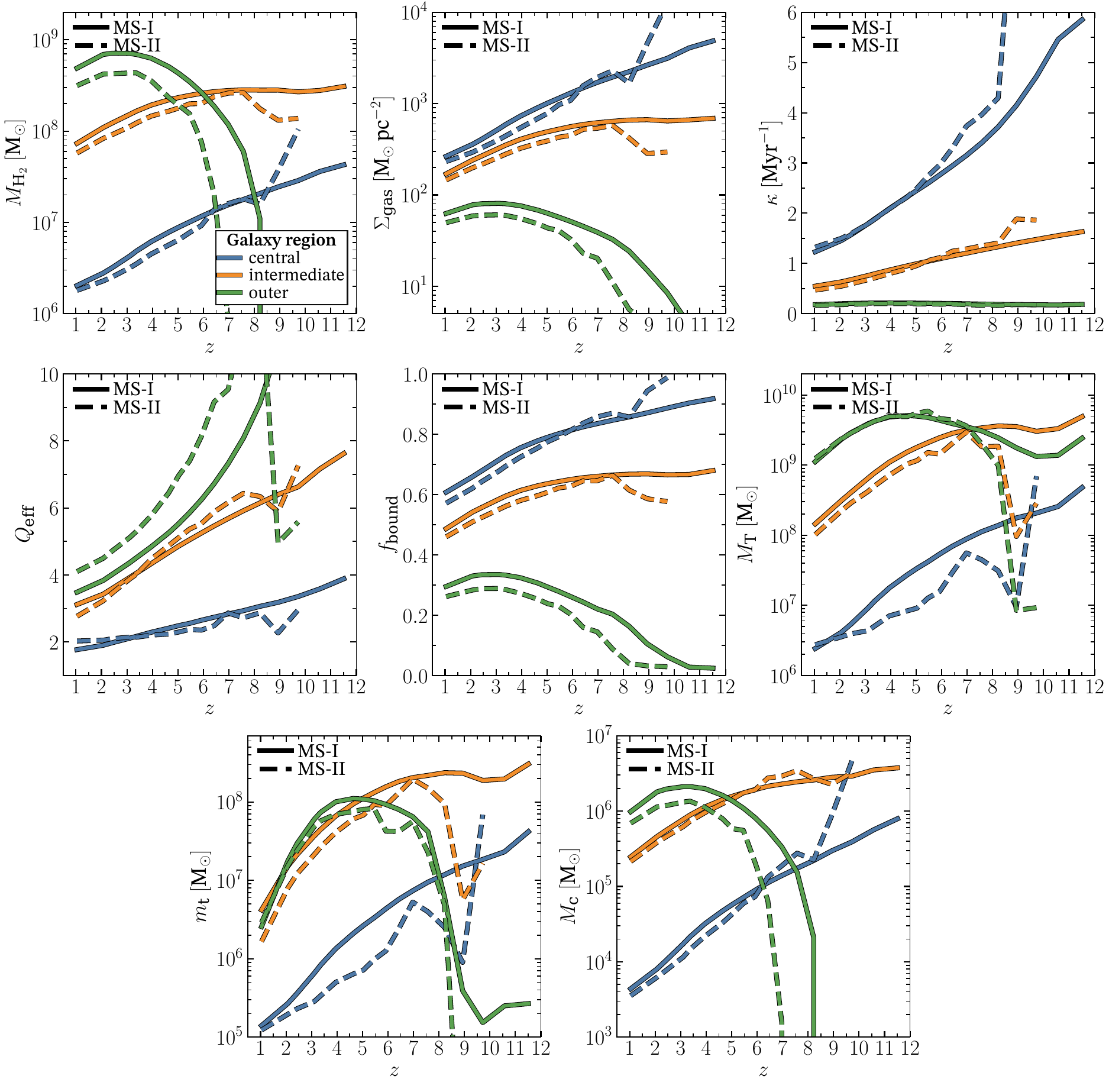}
  \caption[]{%
    Comparison between annuli properties from running the {\lgalaxies} model on the tree files from the Millennium ({\msi}; solid lines) and Millennium-II ({\msii}; dashed lines) simulations.
    For $\num{e9} \leq M_{\star} \,/\, \unit{\Msun} < \num{e10}$, dark matter halos are well-resolved in both simulations.
    See \Cref{fig:annuli_disc_properties_regions} for details.
  }
  \label{fig:annuli_comparison}
\end{figure*}

\section{Interpolation to lower cluster masses}
\label{sec:interpolation_to_lower_cluster_masses}

Following the implementation of \citet[][]{hoyer2026a}, {\lgalaxies} only tracks the full evolution of the most massive clusters.
For technical reasons, we limit this number to \num{512} clusters in a galaxy's disc and halo each, totaling \num{1024} per galaxy.
This choice introduces a bias by neglecting the evolution of low-mass clusters down to the mass limit of \qty{e2}{\Msun}.
Furthermore, because the number of clusters that {\lgalaxies} tracks is static, this issue is more severe in massive galaxies.

To account for this bias, we restrict the prior on the upper truncation mass of the CIMF to an interval between the lowest cluster mass that {\lgalaxies} tracks and the maximum cluster mass that can form (\qty{e8}{\Msun}).
This approach results in unbiased fit parameters if the upper truncation mass of the CIMF is much greater than the lowest cluster mass in a galaxy.
In our model, this is the case since both the lowest cluster mass that {\lgalaxies} tracks and the upper truncation mass from the ISM increase with galaxy mass at all redshifts.

In contrast, for the analysis of the total mass contained in clusters, we need to account for the missing mass fraction.
This fraction is computed via
\begin{equation}
  f_{\mathrm{mf}} = \frac{\int_{m_{1}}^{m_{2}} \mathrm{d}m \; m \, \xi(m)}{\int_{m_{\mathrm{min}}}^{m_{\mathrm{max}}} \mathrm{d}m \; m \, \xi(m)} \;,
  \label{equ:mass_fraction}
\end{equation}
where $m_{1}$ and $m_{2}$ are the completeness limits of the simulation, and $m_{\mathrm{min}} = \qty{e4}{\Msun}$ and $m_{\mathrm{max}} = \qty{e8}{\Msun}$ as the minimum and maximum cluster masses that may form in {\lgalaxies}.
We simplify the calculation by assuming that the CIMF in the low-mass regime is well-represented by a pure power-law distribution, $\xi(m) \propto m^{\alpha_{\xi}}$.
On average, this assumption is justified as, in low-mass galaxies, the upper truncation mass of the CIMF is about a factor \num{e2}-\num{e3} larger than the lower cluster mass limit, which is realised in galaxies below $M_{\star} \sim \qty{2e9}{\Msun}$.
For more massive galaxies, the both the lowest cluster mass and the upper truncation mass scale accordingly.
For instance, at $M_{\star} \approx \qty{e10}{\Msun}$, we have $m_{\mathrm{c} ,\, \mathrm{min}} \approx \qty{3e5}{\Msun}$ and $m_{\mathrm{t}} \approx \qty{2e8}{\Msun}$.

Following this assumption, \Cref{equ:mass_fraction} simplifies to
\begin{equation}
  f_{\mathrm{mf}} = \frac{\ln(m_{\mathrm{max}} / m_{1})}{\ln(m_{\mathrm{max}} / m_{\mathrm{min}})} = \num{2} - \frac{m}{\num{4} \ln (\num{10})} \;.
\end{equation}
Therefore, we add a fraction $\num{1} - f_{\mathrm{mf}}$ to the total mass in clusters that {\lgalaxies} tracks per galaxy.
Note that, in post-processing, we can only roughly approximate $f_{\mathrm{mf}}$ because of the time- and position-dependent mass-loss rates of star clusters.
The lowest-mass clusters are the least dense systems and are most susceptible to disruption, especially when located in dense galaxy centres.
Unless frequently replenished, $f_{\mathrm{mf}}$ as calculated above represents a high estimate of the total cluster mass per galaxy.

\section{Observational data}
\label{sec:observational_data}

\subsection{Re-analysis of \citet{claeyssens2026a}}
\label{subsec:re-analysis_of_claeyssens2026a}

We investigate potential biases due to various sample selection effects by repeating the CIMF analysis with the star cluster candidate sample of \citet[][]{claeyssens2026a}.
We vary various selection criteria and present the fitting results in \Cref{tab:claeyssens_cimf_fits}.
In all fits, the upper truncation mass remains unconstrained.
Increasing the low-mass limit (V1-V3) over the base fit (B) causes $\alpha_{\xi}$ to become shallower, which agrees with the results of \citet[][]{hughes2022a} in the dwarf galaxy regime.
Restricting the sample to dense, cluster-like systems (V8) significantly steepens $\alpha_{\xi}$ indicating a lack of low-mass dense star clusters in the observational sample.
On the other hand, loosening the selection cut on the compactness (V7) results in a shallower $\alpha_{\xi} \sim \num{-2.2}$ but may better reflect the initial clump mass function.
\begin{table}
  \caption{%
    Overview of fitting results when taking the data sample of \citet[][]{claeyssens2026a} and applying different selection cuts.
    From left to right, we have the name of the data set, the number of star cluster candidates, the low- and high-mass boundaries, the age cut, the half-mass radius cut and the two fit parameters.
    Underlined values are modifications with respect to the base fit.
  }
  \begin{center}
    \begin{threeparttable}
      \setlength{\tabcolsep}{3pt}
      \begin{tabular}{llllllll}
        \toprule
        \multicolumn{1}{c}{Name} & \multicolumn{1}{c}{$N$} & \multicolumn{1}{c}{$m_{\mathrm{low}}$} & \multicolumn{1}{c}{$m_{\mathrm{high}}$} & \multicolumn{1}{c}{$\tau$} & \multicolumn{1}{c}{$r_{\mathrm{h}}$} & \multicolumn{1}{c}{$\alpha_{\xi}$} & \multicolumn{1}{c}{$\log_{10} \, m_{\mathrm{t}}$} \\
         & & \multicolumn{1}{c}{[\unit{\Msun}]} & \multicolumn{1}{c}{[\unit{\Msun}]} & \multicolumn{1}{c}{[\unit{\mega\yr}]} & \multicolumn{1}{c}{[\unit{\pc}]} && \multicolumn{1}{c}{[\unit{\Msun}]} \\
        \midrule
        Base          & \num{170} & \num{2e6} & \num{e9} & \num{100} & \num{30} & {$\num{-3.31}_{\num{-0.18}}^{\num{+0.17}}$} & {$\num{9.59}_{\num{-0.41}}^{\num{+0.29}}$} \\[5pt]
        V1            & \num{130} & \underline{\num{3e6}} & \num{e9} & \num{100} & \num{30} & {$\num{-2.15}_{\num{-0.13}}^{\num{+0.12}}$} & {$\num{9.51}_{\num{-0.46}}^{\num{+0.35}}$} \\[5pt]
        V2            & \num{104} & \underline{\num{4e6}} & \num{e9} & \num{100} & \num{30} & {$\num{-1.64}_{\num{-0.12}}^{\num{+0.12}}$} & {$\num{9.41}_{\num{-0.52}}^{\num{+0.41}}$} \\[5pt]
        V3            & \num{89}  & \underline{\num{5e6}} & \num{e9} & \num{100} & \num{30} & {$\num{-1.36}_{\num{-0.13}}^{\num{+0.13}}$} & {$\num{9.36}_{\num{-0.57}}^{\num{+0.44}}$} \\[5pt]
        V4\tnote{(a)} & \num{167} & \num{2e6} & \underline{\num{e8}} & \num{100} & \num{30} & {$\num{-3.65}_{\num{-0.19}}^{\num{+0.20}}$} & {$\num{9.50}_{\num{-0.47}}^{\num{+0.35}}$} \\[5pt]
        V5            & \num{170} & \num{2e6} & \num{e9} & \underline{\num{200}} & \num{30} & {$\num{-3.13}_{\num{-0.18}}^{\num{+0.18}}$} & {$\num{9.59}_{\num{-0.40}}^{\num{+0.29}}$} \\[5pt]
        V6            & \num{170} & \num{2e6} & \num{e9} & \underline{\num{50}}  & \num{30} & {$\num{-3.33}_{\num{-0.18}}^{\num{+0.17}}$} & {$\num{9.59}_{\num{-0.41}}^{\num{+0.29}}$} \\[5pt]
        V7            & \num{429} & \num{2e6} & \num{e9} & \num{100} & \underline{\num{50}} & {$\num{-2.16}_{\num{-0.07}}^{\num{+0.07}}$} & {$\num{9.79}_{\num{-0.24}}^{\num{+0.15}}$} \\[5pt]
        V8            & \num{34}  & \num{2e6} & \num{e9} & \num{100} & \underline{\num{10}} & {$\num{-3.91}_{\num{-0.07}}^{\num{+0.14}}$} & {$\num{8.57}_{\num{-0.95}}^{\num{+0.96}}$} \\
        \bottomrule
      \end{tabular}
      \begin{tablenotes}
        \small
        \item[(a)] The particular choice of \qty{e8}{\Msun} for the upper limit is to exclude one star cluster candidate that satisfies all other conditions.
      \end{tablenotes}
    \end{threeparttable}
  \end{center}
  \label{tab:claeyssens_cimf_fits}
\end{table}

\subsection{Mass fractions}

For the total mass contained in clusters, we draw a comparison between our simulation results and several data sets from the literature.
All galaxies have substancial redshifts and often only contain upper limits on their compactness, which is why all sources should be considered ``clumps'' or ``star cluster candidates''.
We select such star cluster candidates by imposing a generous upper size limit of $r_{\mathrm{t}} = \qty{30}{\pc}$, which is approximately ten-times the half-mass radius of globular clusters in the local universe \citep[see, for example, results from the \textit{ACSVCS} survey;][]{cote2004a,jordan2005a,peng2006a}.

For clumps, we assume that they will eventually fragment and form one or more clusters.
To obtain a more realistic estimate of the mass in star clusters, we take this assumption into account and convert the clump mass to an estimated star cluster mass with a star formation efficiency $\epsilon_{\mathrm{cl}}$ and the bound fraction $f_{\mathrm{bound}}$.
For simplicity and following our results, we take $f_{\mathrm{bound}} = \num{0.3}$ and $\epsilon_{\mathrm{cl}} = \num{0.2}$, which is in the range of estimated star formation efficiencies in the literature \citep[$\num{0.1} \lesssim \epsilon_{\mathrm{cl}} \lesssim 0.5$; e.g.][]{bonnell2011a,fukushima2021a}.
We then combine this mass estimate with the summed masses of all star cluster candidates that satisfy the cut on half-mass size.

For all galaxies, we collect all relevant parameters in \Cref{sec:full_set_of_mass_fractions} and add uncertainties to the galaxy mass, where available.
For the star cluster mass fraction, we provide both a fiducial value, calculated as mentioned above, and a ``lower limit'' where we take the same total cluster mass estimate and the upper $\num{1}\sigma$ value of the galaxy mass.
No uncertainty on the galaxy mass is available for the ``Sunburst'' and the ``D1'' part of the``Cosmic Archipelago'' systems.\looseness=-1

Note that we disregard here any consideration related to the dynamical stability of clumps, as defined in \citet[][]{gieles2011a,adamo2024a}, due to the lack of half-mass radii in some systems.
Furthermore, for estimating fiducial values, we neglect any uncertainty introduced by model assumptions or systematics from fits to e.g.\ the lensing models or spectral energy distributions of clumps/star cluster candidates.
Finally, note that the lower limits of the total cluster masses may significantly shift when taking deviating from the fiducial values of $f_{\mathrm{bound}}$ and $\epsilon_{\mathrm{cl}}$.
\begin{table*}
  \caption{%
    Overview of recent literature data of dense ``clumps'' at high-$z$.
    From left to right, we present the galaxy name, the redshift of clumps, the number of clumps, the stellar mass estimate of the galaxy, the cumulative mass of star clusters, the specific mass of star clusters in per cent, a lower limit of the specific mass given the available uncertainties, and the literature references.
  }
  \begin{center}
    \begin{threeparttable}
      \renewcommand{\arraystretch}{1.5}
      \begin{tabular}{llllllll}
        \toprule
        \multicolumn{1}{c}{System name} & \multicolumn{1}{c}{$z$} & \multicolumn{1}{c}{$N_{\mathrm{Clumps}}$} & \multicolumn{1}{c}{$M_{\star}$} & \multicolumn{1}{c}{$M_{\mathrm{c}}$\tnote{(a)}} & \multicolumn{1}{c}{$S_{\mathrm{M}}$\tnote{(b)}} & \multicolumn{1}{c}{$S_{M ,\, \mathrm{ll}}$\tnote{(c)}} & \multicolumn{1}{c}{References} \\
         & & & \multicolumn{1}{c}{[\unit{\Msun}]} & \multicolumn{1}{c}{[\unit{\Msun}]} & & \\
        \midrule
        Sparkler                      & \num{1.378} & \num{5} & \num{\sim 100e7} & \num{\sim 3e7} & \num{3.0} & \num{1.9} & 1,2,3 \\
        Sunburst                      & \num{2.37} & \num{11} & \num{\sim 110e7} & \num{\sim 8.0e7} & \num{7.3} & {-{-}} & 4 \\
        Sunrise Arc                   & \num{\sim 6.0} & \num{6} & \num{2.2(3.0:1.2)e9} & \num{\sim 2.86e7} & \num{1.3} & \num{0.38} & 5,6 \\ % WHL{\,}0137
        Cosmic Grapes                 & \num{6.072} & $15$   & \num{4.5(2.7:1.1)e8} & \num{\sim 1.9e8} & \num{42} & \num{26.4} & 7,8 \\
        Cosmic Archipelago\tnote{(d)} & \num{6.14} & $1$ & \num{\sim 2.5e7} & \num{\sim 4.8e6} & \num{1.4} & {-{-}} & 9,10 \\
        Cosmic Spear                  & \num{6.2} & \num{5} & \num{28(11:7)e7} & \num{\sim 2.1e7} & \num{7.5} & \num{5.4} & 11 \\
        Firefly Sparkle               & \num{8.296} & \num{10} & \num{10(100:5)e6} & \num{\sim 5.1e6} & \num{51.5} & \num{1.7} & 12 \\ % MACS{\,}J{\,}1423
        Cosmic Gems Arc               & \num{\sim 10.2} & \num{5} & \num{\sim 3e7} & \num{\sim 8.37e6} & \num{28} & \num{12.7} & 13,14,15 \\ % SPT-CL 0615

        Bullet Arc-z11                & \num{11.1} & \num{3} & \num{7.6(8.4:2.6)e7} & \num{\sim 6.4e7} & \num{84.2} & \num{20.6} & 16 \\
        Misty Moons                   & \num{\sim 11.5} & \num{4} & \num{3.7(3.0:1.7)e7} & \num{\sim 2.3e6} & \num{6.2} & \num{1.8} & 17 \\
        \bottomrule
      \end{tabular}
      \begin{tablenotes}
        \small
        \item[] \hspace{-5pt}References: (1) \citealp{mowla2022b}, (2) \citealp{claeyssens2023a}, (3) \citealp{adamo2023a}, (4) \citealp{vanzella2022a}, (5) \citealp{vanzella2023a}, (6) \citealp{welch2023a}, (7) \citealp{fujimoto2025a}, (8) \citealp{gimenez-arteaga2024a}, (9) \citealp{vanzella2019a}, (10) \citealp{messa2025a}, (11) \citealp{abdurrouf2026a}, (12) \citealp{mowla2024a}, (13) \citealp{adamo2024a}, (14) \citealp{bradley2025a}, (15) \citealp{vanzella2026a}, (16) \citealp{bradac2025a}, (17) \citealp{nakane2026a}
        \item[(a)] We consider ``clumps'' to be star clusters if their intrinsic effective or half-light radius is below \qty{30}{\pc}. Otherwise, we consider them to be giant molecular clouds and take a star formation efficiency of \num{0.2} and bound fraction of star formation of \num{0.3}. See the main text for details.
        \item[(b)] Star cluster mass fraction in per cent, $S_{\mathrm{M}} = \num{100} M_{\mathrm{c}} / M_{\star}$.
        \item[(c)] Lower limit of $S_{\mathrm{M}}$ by taking the lower limits of clump masses and upper limits of galaxy stellar masses. No uncertainty estimates are available for the ``Sunburst Arc'' and the ``D1'' system of the ``Cosmic Archipelago''.
        \item[(d)] The data represent the ``D1'' system of the ``Cosmic Archipelago''.
      \end{tablenotes}
    \end{threeparttable}
  \end{center}
  \label{tab:literature_data}
\end{table*}

We investigate potential biases due to various sample selection effects by repeating the CIMF analysis with the star cluster candidate sample of \citet[][]{claeyssens2026a}.
We vary various selection criteria and present the fitting results in \Cref{tab:claeyssens_cimf_fits}.
In all fits, the upper truncation mass remains unconstrained.
Increasing the low-mass limit (V1-V3) over the base fit (B) causes $\alpha_{\xi}$ to become shallower, which agrees with the results of \citet[][]{hughes2022a} in the dwarf galaxy regime.
Restricting the sample to dense, cluster-like systems (V8) significantly steepens $\alpha_{\xi}$ indicating a lack of low-mass dense star clusters in the observational sample.
On the other hand, loosening the selection cut on the compactness (V7) results in a shallower $\alpha_{\xi} \sim \num{-2.2}$ but may better reflect the initial clump mass function.
\begin{table}
  \caption{%
    Overview of fitting results when taking the data sample of \citet[][]{claeyssens2026a} and applying different selection cuts.
    From left to right, we have the name of the data set, the number of star cluster candidates, the low- and high-mass boundaries, the age cut, the half-mass radius cut and the two fit parameters.
    Underlined values are modifications with respect to the base fit.
  }
  \begin{center}
    \begin{threeparttable}
      \setlength{\tabcolsep}{3pt}
      \begin{tabular}{llllllll}
        \toprule
        \multicolumn{1}{c}{Name} & \multicolumn{1}{c}{$N$} & \multicolumn{1}{c}{$m_{\mathrm{low}}$} & \multicolumn{1}{c}{$m_{\mathrm{high}}$} & \multicolumn{1}{c}{$\tau$} & \multicolumn{1}{c}{$r_{\mathrm{h}}$} & \multicolumn{1}{c}{$\alpha_{\xi}$} & \multicolumn{1}{c}{$\log_{10} \, m_{\mathrm{t}}$} \\
         & & \multicolumn{1}{c}{[\unit{\Msun}]} & \multicolumn{1}{c}{[\unit{\Msun}]} & \multicolumn{1}{c}{[\unit{\mega\yr}]} & \multicolumn{1}{c}{[\unit{\pc}]} && \multicolumn{1}{c}{[\unit{\Msun}]} \\
        \midrule
        Base          & \num{170} & \num{2e6} & \num{e9} & \num{100} & \num{30} & {$\num{-3.31}_{\num{-0.18}}^{\num{+0.17}}$} & {$\num{9.59}_{\num{-0.41}}^{\num{+0.29}}$} \\[5pt]
        V1            & \num{130} & \underline{\num{3e6}} & \num{e9} & \num{100} & \num{30} & {$\num{-2.15}_{\num{-0.13}}^{\num{+0.12}}$} & {$\num{9.51}_{\num{-0.46}}^{\num{+0.35}}$} \\[5pt]
        V2            & \num{104} & \underline{\num{4e6}} & \num{e9} & \num{100} & \num{30} & {$\num{-1.64}_{\num{-0.12}}^{\num{+0.12}}$} & {$\num{9.41}_{\num{-0.52}}^{\num{+0.41}}$} \\[5pt]
        V3            & \num{89}  & \underline{\num{5e6}} & \num{e9} & \num{100} & \num{30} & {$\num{-1.36}_{\num{-0.13}}^{\num{+0.13}}$} & {$\num{9.36}_{\num{-0.57}}^{\num{+0.44}}$} \\[5pt]
        V4\tnote{(a)} & \num{167} & \num{2e6} & \underline{\num{e8}} & \num{100} & \num{30} & {$\num{-3.65}_{\num{-0.19}}^{\num{+0.20}}$} & {$\num{9.50}_{\num{-0.47}}^{\num{+0.35}}$} \\[5pt]
        V5            & \num{170} & \num{2e6} & \num{e9} & \underline{\num{200}} & \num{30} & {$\num{-3.13}_{\num{-0.18}}^{\num{+0.18}}$} & {$\num{9.59}_{\num{-0.40}}^{\num{+0.29}}$} \\[5pt]
        V6            & \num{170} & \num{2e6} & \num{e9} & \underline{\num{50}}  & \num{30} & {$\num{-3.33}_{\num{-0.18}}^{\num{+0.17}}$} & {$\num{9.59}_{\num{-0.41}}^{\num{+0.29}}$} \\[5pt]
        V7            & \num{429} & \num{2e6} & \num{e9} & \num{100} & \underline{\num{50}} & {$\num{-2.16}_{\num{-0.07}}^{\num{+0.07}}$} & {$\num{9.79}_{\num{-0.24}}^{\num{+0.15}}$} \\[5pt]
        V8            & \num{34}  & \num{2e6} & \num{e9} & \num{100} & \underline{\num{10}} & {$\num{-3.91}_{\num{-0.07}}^{\num{+0.14}}$} & {$\num{8.57}_{\num{-0.95}}^{\num{+0.96}}$} \\
        \bottomrule
      \end{tabular}
      \begin{tablenotes}
        \small
        \item[(a)] The particular choice of \qty{e8}{\Msun} for the upper limit is to exclude one star cluster candidate that satisfies all other conditions.
      \end{tablenotes}
    \end{threeparttable}
  \end{center}
  \label{tab:claeyssens_cimf_fits}
\end{table}

\section{Full set of mass fractions}
\label{sec:full_set_of_mass_fractions}

For convenience, we show in \Cref{fig:full_set_mass_fractions} the full redshift sample of star cluster mass fractions from running the {\lgalaxies} model on {\msi} and {\msii}, separated at $M_{\mathrm{vir}} = \qty{e12}{\Msun}$ and $M_{\star} = \qty{e10}{\Msun}$.
\begin{figure*}
  \centering
  \includegraphics[width=\textwidth]{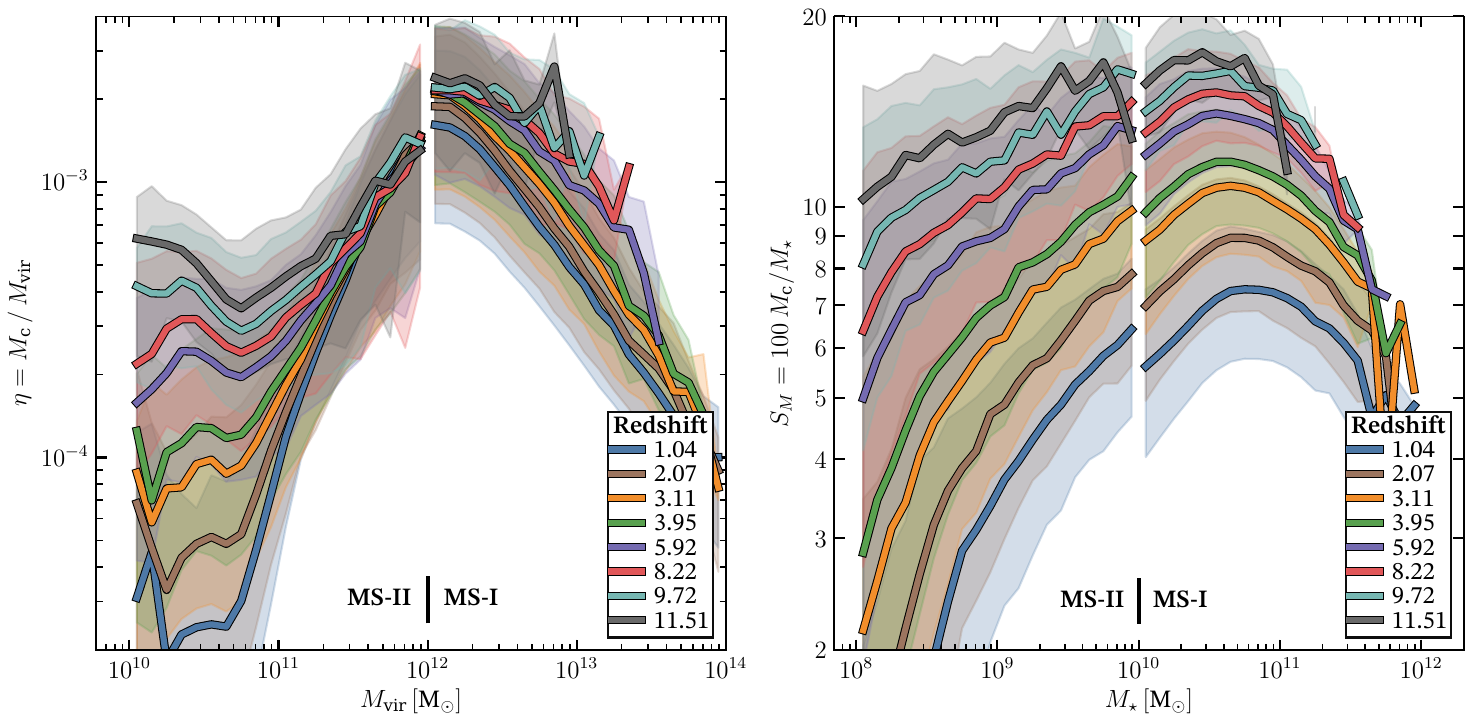}
  \caption[]{%
    Full sample of star cluster mass fractions from {\lgalaxies}.
    See \Cref{fig:mass_fractions_comparison} for details.
  }
  \label{fig:full_set_mass_fractions}
\end{figure*}

\section{Lack of nuclear clusters}
\label{sec:lack_of_nuclear_clusters}

Our current implementation of star clusters in {\lgalaxies} lacks central nuclear clusters (NCs).
They are the most massive clusters in a galaxy \citep[e.g.][]{neumayer2020a} and their inclusion in star cluster mass fits may affect the results.
We test this possibility by adding a NC to each galaxy, assuming a redshift-independent scaling relation between the nuclear cluster and galaxy stellar mass of the form \citep[][but see also \citealp{carlsten2022a,hoyer2023a}]{neumayer2020a}
\begin{equation}
  \log_{10} \, (M_{\mathrm{NC}} / \unit{\Msun}) = \num{0.49} \log_{10} \bigg( \frac{M_{\star}}{\qty{e9}{\Msun}} \bigg) + \num{6.51} \;.
  \label{equ:nc_mass_relation}
\end{equation}

We present the resulting redshift-dependent fit parameters in \Cref{fig:cimf_fit_redshift_nsc}.
When compared to \Cref{fig:cimf_fit_redshift}, we find steeper values of $\alpha_{\xi}$ at high-$z$ and similar values at low-$z$, highlighting that (1) at high-$z$ few star clusters populate galaxies whereby the NC gains relative importance for the fitting results, and (2) the low-mass end of the star cluster mass distribution is well sampled at low-$z$ such that the presence of a NC loses importance.
For the upper truncation mass, we find that the presence of the NC increases its value as it is one of the most massive clusters in the galaxy.
This effect remains at low-$z$ albeit with lessened impact.

Overall, though, the conclusions in \Cref{subsec:mass_functions} remain unaffected by the presence of the nuclear cluster.
If NCs are over-massive with respect to \Cref{equ:nc_mass_relation} at high-$z$, then the fit parameters may behave similar to the results presented in \Cref{tab:claeyssens_cimf_fits} in that the low-mass slope steepens and the upper truncation mass becomes unconstrained.
Regardless, given the complex formation scenarios of NCs, which may not align with the formation of off-centre star clusters at any redshift \citep[see][for a discussion]{neumayer2020a}, and given the uncertain NC occupation fraction at high-$z$, including them in star cluster mass fits for all galaxies through the above scaling relations is dubious and may affect the interpretation of values of the fit parameters.
\begin{figure}
  \centering
  \includegraphics[width=\columnwidth]{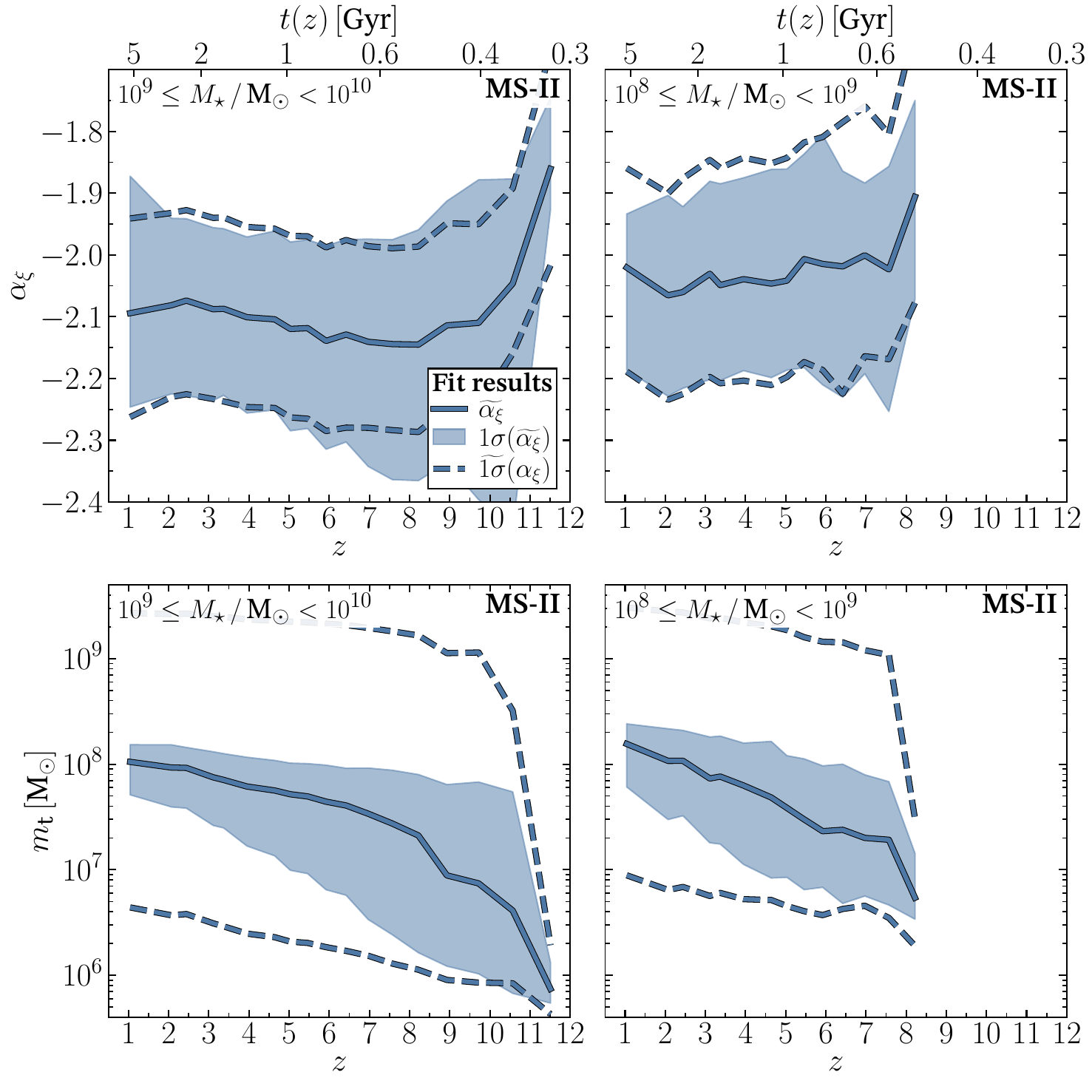}
  \caption{%
    Redshift evolution of $\alpha_{\xi}$ and $m_{\mathrm{t}}$ with the addition of a fiducial nuclear cluster, as estimated through the low-mass scaling relationship in \citet{neumayer2020a}.
    See \Cref{fig:cimf_fit_redshift} for details.
  }
  \label{fig:cimf_fit_redshift_nsc}
\end{figure}

\section{Relationship between $\Sigma_{\mathrm{SFR}}$ and $m_{\mathrm{t}}$}
\label{sec:relationship_between_sigma_sfr_and_mt}

Several works identified a relationship between the upper truncation mass and the surface density of star formation.
This relationship is usually characterised by $m_{\mathrm{t}} \propto \Sigma_{\mathrm{SFR}}^{n}$ where $n \approx \num{1}$ albeit with some scatter \citep[e.g.][]{li2017a,johnson2017a,wainer2022a}.
Similarly, \citet[][]{adamo2015b} find a decrease of $m_{\mathrm{t}}$ with distance as $\Sigma_{\mathrm{SFR}}$ decreases (their Table~\num{2}).
In our setup, we expect to find a (mild) correlation between both parameters since $m_{\mathrm{t}} \propto M_{\mathrm{T}} \propto \Sigma_{\mathrm{gas}}^{3}$.
Assuming the Kennicutt-Schmidt relationship \citep[$\Sigma_{\mathrm{SFR}} \propto \Sigma_{\mathrm{gas}}^{\num{1.4}}$;][]{kennicutt1998a}, we obtain $m_{\mathrm{t}} \propto \Sigma_{\mathrm{SFR}}^{\num{2.14}}$.
This na{\"{i}}ve calculation neglects the impact of $Q_{\mathrm{eff}}$, $\kappa$, and $f_{\mathrm{bound}}$, which all vary (indirectly) with $\Sigma_{\mathrm{gas}}$.

We show the correlation between $m_{\mathrm{t}}$ and $\Sigma_{\mathrm{SFR}}$ explicitly for the three separate galaxy regions in different galaxy masses and at four redshift values in \Cref{fig:annuli_mt_sfr}.
The galaxy-mass dependence is clearly apparent in that both $\Sigma_{\mathrm{SFR}}$ and $m_{\mathrm{t}}$ decrease with decreasing galaxy mass.
With decreasing redshift, both $\Sigma_{\mathrm{SFR}}$ and $m_{\mathrm{t}}$ decrease, as expected.
Intergalactic variations exist as well, which we show with different colour, similar to \Cref{fig:annuli_disc_properties_regions}:
generally speaking, the central regions of galaxies have higher star formation rates but lower upper truncation masses compared to outer galaxy regions.
This dependence naturally follows from \Cref{fig:annuli_disc_properties_regions} where $\Sigma_{\mathrm{gas}}$ is largest in galaxy centres and $\kappa$ the smallest in galaxy outskirts.
The dependence on the epicyclic frequency becomes especially apparent in the outskirts of dwarves where the simple relationship between $\Sigma_{\mathrm{SFR}}$ and $m_{\mathrm{t}}$ does not hold anymore.
Therefore, different properties contribute to the correlation between $m_{\mathrm{t}}$ and $\Sigma_{\mathrm{SFR}}$ and strong deviations from the na{\"{i}}ve power-law index of $\num{2.14}$ are expected in low gas density regimes.
\begin{figure*}
  \centering
  \includegraphics[width=0.9\textwidth]{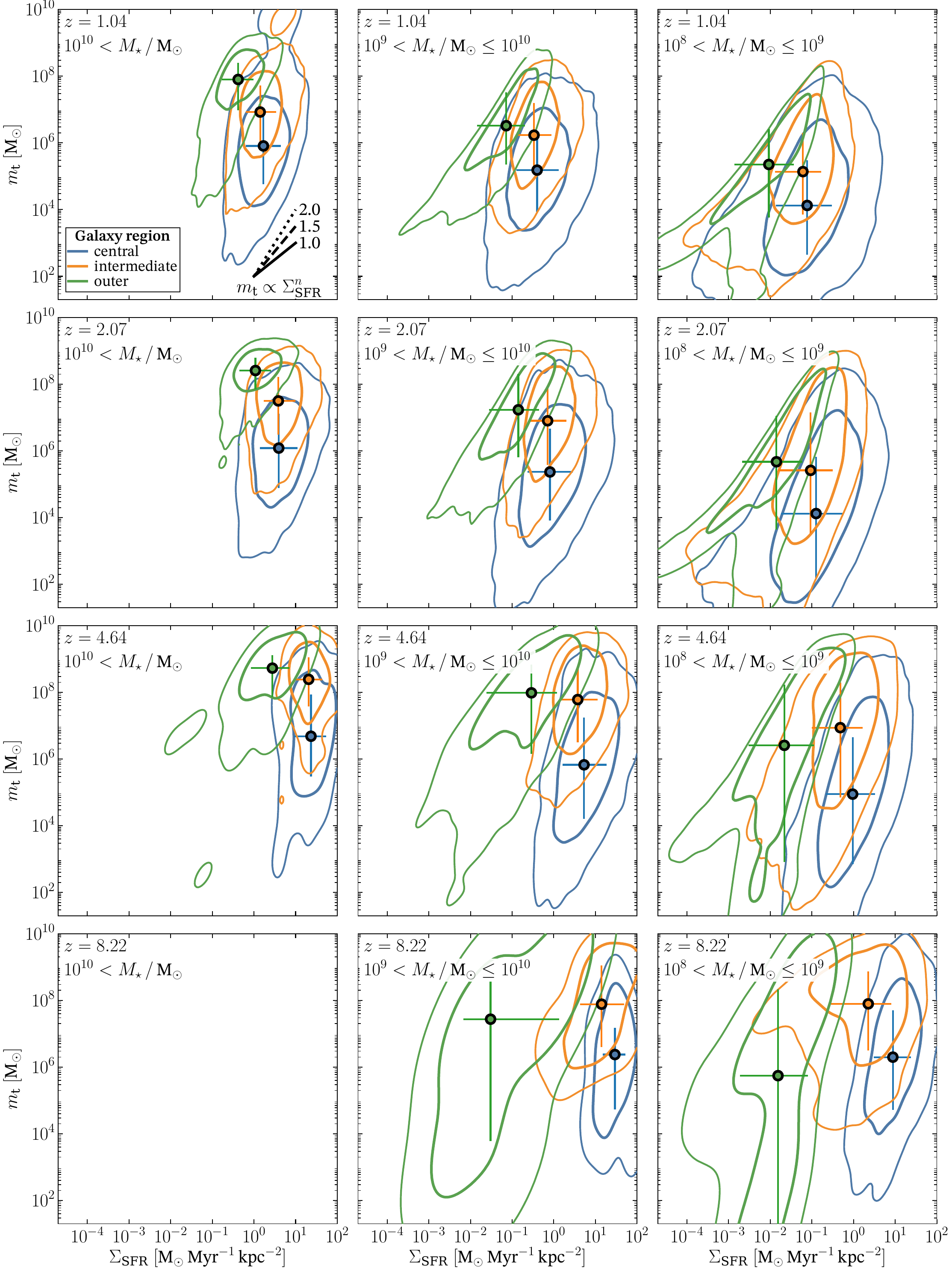}
  \caption[]{%
    Upper truncation mass versus star formation rate of distinct regions in galaxies of different mass (columns) at four redshifts (rows).
    Galaxy regions follow the definition outlined in \Cref{fig:annuli_disc_properties_regions}.
    Colour-coded dots and errorbars give the median and $\num{1}\sigma$ interval.
    Colour-coded lines give the overall $\num{1}$- and $\num{2}$-$\sigma$ intervals.
    The lines in the bottom right corner of the upper left panel give potential scaling relations.
  }
  \label{fig:annuli_mt_sfr}
\end{figure*}

\end{document}